\documentclass[twocolumn]{aastex631}

\usepackage{amsmath}
\usepackage{graphicx}
\usepackage{booktabs}
\usepackage{bm}
\usepackage{xspace}
\xspaceaddexceptions{\%}
\usepackage{enumitem}
\usepackage{needspace}
\usepackage{etoolbox}
\usepackage{placeins}

\newcommand{\muv}{\ensuremath{M_{\mathrm{UV}}}\xspace}
\newcommand{\buv}{\ensuremath{\beta_{\mathrm{UV}}}\xspace}
\newcommand{\zphot}{\ensuremath{z_{\mathrm{phot}}}\xspace}
\newcommand{\lya}{\ensuremath{\mathrm{Ly}\alpha}\xspace}
\newcommand{\oiii}{[\ion{O}{3}]~$\lambda 5007$\xspace}
\newcommand{\ha}{\ensuremath{\mathrm{H}\alpha}\xspace}
\newcommand{\msun}{\ensuremath{M_\odot}\xspace}
\newcommand{\re}{\ensuremath{r_e}\xspace}
\newcommand{\dchi}{\ensuremath{\Delta\chi^2}\xspace}

\newcommand{\fpair}{\ensuremath{f_{\mathrm{pair}}}\xspace}
\newcommand{\bg}{\ensuremath{b_{g}}\xspace}
\newcommand{\twoline}[2]{\begin{tabular}[c]{@{}c@{}}#1\\#2\end{tabular}}

\shorttitle{A Pathfinder Study of High-$z$ Galaxies with Roman
}
\hypersetup{pdftitle={
A Pathfinder Study of High-$z$ Galaxies with Roman
}}
\shortauthors{Liang et al.}

\pretocmd{\subsection}{\Needspace*{5\baselineskip}}{}{}

\begin{document}
\raggedbottom

\title{
A Pathfinder Study of High-$z$ Galaxies with Roman:\\
Candidate GN-z11 Analogs at $z\sim10$ and Luminosity Functions, Pairs, and Clustering at $z\sim5-10$
}

\author[0000-0002-2725-302X]{Yongming Liang}
\affiliation{National Astronomical Observatory of Japan, 2-21-1 Osawa, Mitaka, Tokyo 181-8588, Japan}
\affiliation{Institute for Cosmic Ray Research, The University of Tokyo, 5-1-5 Kashiwanoha, Kashiwa, Chiba 277-8582, Japan}
\email{yongming.liang@nao.ac.jp}

\author[0009-0004-0381-7216]{Yuta Kageura}
\affiliation{Institute for Cosmic Ray Research, The University of Tokyo, 5-1-5 Kashiwanoha, Kashiwa, Chiba 277-8582, Japan}
\affiliation{Department of Physics, Graduate School of Science, The University of Tokyo, 7-3-1 Hongo, Bunkyo, Tokyo 113-0033, Japan}

\author[0000-0002-1049-6658]{Masami Ouchi}
\affiliation{National Astronomical Observatory of Japan, 2-21-1 Osawa, Mitaka, Tokyo 181-8588, Japan}
\affiliation{Institute for Cosmic Ray Research, The University of Tokyo, 5-1-5 Kashiwanoha, Kashiwa, Chiba 277-8582, Japan}
\affiliation{Astronomical Science Program, Graduate Institute for Advanced Studies, SOKENDAI, 2-21-1 Osawa, Mitaka, Tokyo 181-8588, Japan}
\affiliation{Kavli IPMU (WPI), The University of Tokyo, 5-1-5 Kashiwanoha, Kashiwa, Chiba 277-8583, Japan}

\author[0000-0001-9011-7605]{Yoshiaki Ono}
\affiliation{Institute for Cosmic Ray Research, The University of Tokyo, 5-1-5 Kashiwanoha, Kashiwa, Chiba 277-8582, Japan}

\author[0009-0004-4332-9225]{Tomokazu Kiyota}
\affiliation{Astronomical Science Program, Graduate Institute for Advanced Studies, SOKENDAI, 2-21-1 Osawa, Mitaka, Tokyo 181-8588, Japan}
\affiliation{National Astronomical Observatory of Japan, 2-21-1 Osawa, Mitaka, Tokyo 181-8588, Japan}

\author[0000-0003-3307-7525]{Yongda Zhu}
\affiliation{Steward Observatory, University of Arizona, 933 N. Cherry Avenue, Tucson, AZ 85721, USA}

\author[0000-0001-7457-8487]{Kentaro Nagamine}
\affiliation{Department of Earth and Space Science, Osaka University, 1-1 Machikaneyama, Toyonaka, Osaka 560-0043, Japan}

\author[0000-0002-1319-3433]{Hidenobu Yajima}
\affiliation{Center for Computational Sciences, University of Tsukuba, 1-1-1 Tennodai, Tsukuba, Ibaraki 305-8577, Japan}

\author[0009-0005-1273-0742]{Yuto Kuwayama}
\affiliation{Department of Earth and Space Science, Osaka University, 1-1 Machikaneyama, Toyonaka, Osaka 560-0043, Japan}

\author[0000-0003-4070-497X]{Guochao Sun}
\affiliation{Center for Interdisciplinary Exploration and Research in Astrophysics (CIERA), Northwestern University, 1800 Sherman Avenue, Evanston, IL 60201, USA}

\author[0000-0003-0111-8249]{Yunjing Wu}
\affiliation{Kavli IPMU (WPI), The University of Tokyo, 5-1-5 Kashiwanoha, Kashiwa, Chiba 277-8583, Japan}

\author[0000-0003-3310-0131]{Xiaohui Fan}
\affiliation{Steward Observatory, University of Arizona, 933 N. Cherry Avenue, Tucson, AZ 85721, USA}

\author[0000-0001-6251-649X]{Mingyu Li}
\affiliation{Department of Astronomy, Tsinghua University, Beijing 100084, China}

\author[0000-0001-5804-1428]{Sebastiano Cantalupo}
\affiliation{Department of Physics, University of Milan Bicocca, Piazza della Scienza 3, I-20126 Milano, Italy}
\affiliation{INAF--Osservatorio Astronomico di Trieste, Via G. B. Tiepolo 11, 34143 Trieste, Italy}

\author[0009-0000-1999-5472]{Minami Nakane}
\affiliation{Institute for Cosmic Ray Research, The University of Tokyo, 5-1-5 Kashiwanoha, Kashiwa, Chiba 277-8582, Japan}
\affiliation{Department of Physics, Graduate School of Science, The University of Tokyo, 7-3-1 Hongo, Bunkyo, Tokyo 113-0033, Japan}

\begin{abstract}

We present a study of high-$z$ galaxies using commissioning imaging and grism spectroscopy from the Nancy Grace Roman Space Telescope in the Abell 3128, EDF-N, and COSMOS fields, covering 1.156 deg$^2$, supplemented by Euclid DR1 and other ancillary data. 
We select galaxies at $z\sim5$--$10$ using F062 to F158 dropouts and photometric-redshift fits, evaluating the preference for high-$z$ over low-$z$ solutions with $\Delta\chi^2\equiv\chi^2_{\rm low-z}-\chi^2_{\rm high-z}$, including tests against low-$z$ strong emission-line galaxies. 
We carefully remove dwarf stars using a combination of morphology, spectral energy distributions, and proper motions ($>0.024$ arcsec yr$^{-1}$) measured between the Roman and Euclid epochs, with the brightest dwarf candidate in Abell 3128 spectroscopically confirmed as a $\sim1200$ K T dwarf by its Euclid grism spectrum. 
After visual inspection, we obtain 561 Lyman-break galaxy candidates at $z=4.8$--$10.2$. 
We identify two UV-luminous ($M_{\rm UV}\sim-21.5$), resolved sources with high-$z$ solutions statistically favored over standard low-$z$ templates ($\Delta\chi^2=8$--$10$) at $z_{\rm phot}=9.96$--$10.17$ as candidate analogs of GN-z11 found in Hubble and JWST observations. 
Using this sample, we constrain UV luminosity functions at $z\sim6$--$10$ and angular correlation functions at $z\sim6$. Our luminosity functions are broadly consistent with earlier measurements at $z\sim6$--7 near $M_{\rm UV}=-22$ and at $z\sim10$. 
Exploiting Roman's resolution, we find no increase in the close-pair fraction at 2.2--5.6~kpc from UV-faint ($11.7\pm4.1\%$) to UV-bright ($3.0\pm1.8\%$) galaxies, whereas an increase is expected if mergers commonly drive high UV luminosities while both galaxies are resolved. Over the same fields, we find six megaparsec-scale density peaks of galaxies at $z\sim6$ above the local $3\sigma$ level.

\end{abstract}


\section{Introduction} \label{sec:intro}

The James Webb Space Telescope (JWST) finds more galaxies of high ultraviolet (UV) luminosity at $z > 10$ than most models had predicted \citep{Harikane2023, Finkelstein2024}.
Explaining this excess may require changes to the processes that regulate star formation at these redshifts \citep{Finkelstein2024}.
A luminous example is GN-z11 \citep{Oesch2016}, whose NIRSpec spectrum gives $z = 10.60$ and an absolute UV magnitude of $\muv = -21.50$ \citep{Bunker2023}.
GN-z11 is brighter than the characteristic magnitude of the UV luminosity function at $z \sim 6$, $M^{*} = -21.03$ \citep{Bouwens2021}.
Galaxies this luminous are rare at $z \sim 10$, and current luminosity functions differ most at this bright end (Section~\ref{sec:z10_abundance}).
Imaging over square degrees at the resolution of a space telescope can therefore add to the census that JWST surveys have built.
The main question of this paper is how common galaxies as luminous as GN-z11 are at $z \sim 10$.

The Nancy Grace Roman Space Telescope combines a wide field with the resolution of a space telescope.
Its Wide Field Instrument covers 0.28~deg$^2$ in one pointing \citep{RDoxWFI2025}, the area of a square 76 comoving Mpc on a side at $z = 6$.
Its point-spread function (PSF) of $0.2''$ corresponds to 1.1~kpc at this redshift.
Ultracool dwarfs of the Milky Way have near-infrared colors like those of high-redshift galaxies, and our screen rejects most of the dropouts brighter than $\muv = -22$ in two of our fields as dwarfs (Section~\ref{sec:dwarfs}).
Dwarfs are point sources, so the sizes measured at this resolution help to separate them from galaxies.
The public commissioning images of Roman allow a science validation of these capabilities for high-redshift galaxies before its wide surveys begin.

The same resolution resolves close companions of luminous galaxies at $z \sim 6$, where the sample is large.
Most known luminous galaxies at $z \sim 6$--7 come from ground-based surveys \citep{Harikane2022}, whose seeing of 0.6--$0.8''$ \citep{Aihara2022} corresponds to 3--5~kpc, so a galaxy and a close companion can blend into one source.
At higher resolution, 40\%--70\% of such galaxies show irregular or multiple morphologies, and whether mergers make them luminous remains open \citep{Bowler2017, Shibuya2022, Harikane2025}.
Companions and clustering also bear on how closely UV luminosity follows halo mass \citep{Munoz2023, Sun2025}, the coupling in which the proposed explanations of the excess at $z > 10$ differ \citep{Dekel2023, Shen2023}.
We therefore establish an exploratory commissioning baseline for the close companions, clustering, and megaparsec-scale environment of the luminous galaxies at $z \sim 6$.

These observations include several extragalactic fields in independent directions.
We validate the images for high-redshift galaxy science and use three of the fields for early science.
The validation tracks the zero points across a flat-field update, measures the correlated noise, checks single exposures for hot pixels, and screens out ultracool dwarfs (Section~\ref{sec:data}).
The catalog of the three fields holds 561 Lyman-break galaxies at $z = 4.8$--10.2 over 1.156~deg$^2$, and it is available on Zenodo (\href{https://doi.org/10.5281/zenodo.25297675}{doi:10.5281/zenodo.25297675}; Appendix~\ref{app:catalogue}).
The two deep fields are Abell~3128, imaged by Roman in five bands, and the Euclid Deep Field North (EDF-N), imaged in three.
Roman imaged COSMOS in two bands.
Section~\ref{sec:z10} presents two candidates at $z \sim 10$ as luminous as GN-z11 and compares their number with existing luminosity functions.
Section~\ref{sec:z6} measures the bright end of the luminosity function at $z \sim 6$ and 7 after the removal of ultracool dwarfs, compares the Abell~3128 counts at $z \sim 8$--10 with luminosity functions from the literature, and shows how ground-based seeing blends close galaxies.
Section~\ref{sec:companions} looks at the companions, clustering, and density peaks of the luminous galaxies at $z \sim 6$.
Section~\ref{sec:discussion} discusses the two analogs, then the companions and environment, and draws lessons from the validation for Roman's wide surveys, and Section~\ref{sec:summary} summarizes the results.

We adopt AB magnitudes and a flat cosmology with $H_0 = 70~\mathrm{km~s^{-1}~Mpc^{-1}}$, $\Omega_m = 0.3$, $\Omega_\Lambda = 0.7$, and $\sigma_8 = 0.81$.
Galaxy bias (Section~\ref{sec:neighbor_function} and Appendix~\ref{app:clustering}) is measured and compared with simulations on the linear power spectrum of the Planck~2018 cosmology \citep{Planck2020}.
Separations in kpc are proper, and separations in Mpc are comoving unless stated otherwise.
\section{Data and Catalog} \label{sec:data}

This section builds the catalog of Lyman-break galaxies from the Roman commissioning images.
We give full descriptions of the steps that commissioning data require, such as the flux scale and the single-exposure checks.
Appendices~\ref{app:catalogue} to \ref{app:calibration} give the standard steps and further tests.

\subsection{Roman Commissioning Images} \label{sec:images}

Our science sample covers 1.156~deg$^2$ of unmasked sky in three commissioning fields (Table~\ref{tab:fields}).
Roman observed Abell~3128 in five bands, EDF-N in three, and COSMOS in two.
In COSMOS we distinguish the area with JWST COSMOS-Web NIRCam imaging \citep{Casey2023} from the outer area covered by COSMOS2020, and the field also has imaging from HSC, HST ACS, UltraVISTA, and IRAC \citep{McCracken2012, Weaver2022}.
Euclid~DR1 imaging covers all three fields \citep{EuclidDR1Overview2026, EuclidDR1VIS2026}.
Abell~3128 also has DECam imaging \citep{Dey2019} and unWISE imaging \citep{Lang2014, Meisner2019}.
EDF-N has imaging from Subaru Hyper Suprime-Cam (HSC) \citep{Zalesky2025, Corcho-Caballero2026} and Spitzer IRAC \citep{Moneti2022}.
A fourth field, the deep field of the Payload Focus and Alignment Campaign (PFAC Deep), lacks deep optical imaging.
This field therefore serves only to validate the images, and its candidates (Table~\ref{tab:counts}) enter no measurement.

\begin{deluxetable*}{lcccccccc}[!t]
\tabletypesize{\footnotesize}
\tablecaption{Commissioning Fields and Empirical Image Depths \label{tab:fields}}
\tablehead{\colhead{Field} & \colhead{Program} & \multicolumn{2}{c}{Skycells} & \multicolumn{2}{c}{Area (arcmin$^2$)} & \multicolumn{3}{c}{Dates (2026)}}
\startdata
Abell 3128 & 1061 & \multicolumn{2}{c}{118} & \multicolumn{2}{c}{947.5} & \multicolumn{3}{c}{Oct 26--27} \\
EDF-N & 1042 & \multicolumn{2}{c}{95} & \multicolumn{2}{c}{1{,}149.2} & \multicolumn{3}{c}{Nov 30--Dec 1} \\
COSMOS (full) & 1049 & \multicolumn{2}{c}{192} & \multicolumn{2}{c}{2{,}064.8} & \multicolumn{3}{c}{Oct 24, Nov 12} \\
\quad COSMOS-Web overlap & 1049 & \multicolumn{2}{c}{127} & \multicolumn{2}{c}{1{,}376.5} & \multicolumn{3}{c}{Oct 24, Nov 12} \\
\quad COSMOS outer & 1049 & \multicolumn{2}{c}{148} & \multicolumn{2}{c}{688.3} & \multicolumn{3}{c}{Oct 24, Nov 12} \\
Core three-field total & \nodata & \multicolumn{2}{c}{405} & \multicolumn{2}{c}{4{,}161.6} & \multicolumn{3}{c}{Oct 24--Dec 1} \\
PFAC (provisional) & 1084 & \multicolumn{2}{c}{143} & \multicolumn{2}{c}{437.0} & \multicolumn{3}{c}{Oct 10--Dec 1} \\
\hline
\multicolumn{9}{l}{\textbf{Roman images, $5\sigma$ depth (AB mag)}} \\
Band & F062 & F087 & F106 & F129 & F146 & F158 & F184 & F213 \\
Wavelength ($\mu$m) & 0.629 & 0.870 & 1.057 & 1.290 & 1.438 & 1.575 & 1.839 & 2.123 \\
Abell 3128 & 27.73 & \nodata & 26.98 & \nodata & 27.42 & 26.88 & \nodata & 25.68 \\
EDF-N & 25.88 & \nodata & \nodata & \nodata & 26.32 & \nodata & 24.93 & \nodata \\
COSMOS & 25.85 & \nodata & \nodata & \nodata & \nodata & 25.47 & \nodata & \nodata \\
PFAC (provisional) & \nodata & 27.42 & 26.85 & 26.90 & \nodata & 27.30 & 26.92 & \nodata \\
\hline
\multicolumn{9}{l}{\textbf{Images from other telescopes, $5\sigma$ depth (AB mag)}} \\
Band & VIS & $g$ & $r$ & $i$ & $z$ & $Y$, $J$, $H$\tablenotemark{a} & 3.4 or 3.6~$\mu$m & 4.5 or 4.6~$\mu$m \\
Abell 3128 & 27.17 & 24.90 & 24.73 & 24.86 & 23.57 & \nodata & 20.79 & 20.12 \\
EDF-N & 28.23 & 26.28 & 25.91 & 25.38 & 25.05 & 26.4, 26.5, 26.5 & 24.05 & 23.96 \\
COSMOS & 26.55 & 27.77 & 27.57 & 27.43 & 26.95 & 25.8, 25.7, 25.5 & 25.85 & 25.75 \\
PFAC (provisional) & \nodata & 25.12 & 24.58 & \nodata & 23.12 & \nodata & 20.84 & 20.65 \\
\enddata
\tablenotetext{a}{Euclid NISP $Y$, $J$, and $H$ depths come from empty apertures of diameter $0.80''$ in EDF-N and from Euclid DR1 Deep catalog magnitudes and signal-to-noise ratios in COSMOS.}
\tablecomments{Wavelengths are the pivot wavelengths of the WFI filters in version~1.2 of the Roman Technical Information Repository.
Areas exclude the pixels of each field's coverage mask and count skycell overlaps once.
All depths are $5\sigma$. For dropout bands with $\mathrm{S/N}<2$, we use the $2\sigma$ limit to set a lower bound on the break color (Section~\ref{sec:photometry}). The optical veto thresholds depend on the field and band (Appendix~\ref{app:final_selection}).
Roman depths are medians for a point source in a $0.25''$-radius ($0.50''$-diameter) aperture normalized to total point-source flux on the anchored version~1.2.0 scale.
Ground-based optical images are from DECam (Data Release~10 of the DESI Legacy Imaging Surveys) in Abell~3128, HSC in EDF-N and COSMOS, and BASS/MzLS in PFAC, and the mid-infrared columns list unWISE W1 and W2 in Abell~3128 and PFAC and Spitzer IRAC 3.6 and 4.5~$\mu$m in EDF-N and COSMOS.}
\end{deluxetable*}

All exposures in the final mosaics of the three fields were taken on or after 2026 October~24, after the final focus adjustment (Figure~\ref{fig:image_quality}(a))\footnote{\href{https://roman-docs.stsci.edu/roman-news-hub/roman-commissioning-datasets/commissioning-data-considerations}{\nolinkurl{https://roman-docs.stsci.edu/roman-news-hub/}}\newline\href{https://roman-docs.stsci.edu/roman-news-hub/roman-commissioning-datasets/commissioning-data-considerations}{\nolinkurl{roman-commissioning-datasets/}}\newline\href{https://roman-docs.stsci.edu/roman-news-hub/roman-commissioning-datasets/commissioning-data-considerations}{\nolinkurl{commissioning-data-considerations}}}.
We use the public level-3 skycells and the calibrated single exposures (level~2).
The skycells are mosaic tiles, resampled from the native $0.11''$ WFI pixels onto $0.055''~\mathrm{pixel}^{-1}$.
Each field has one coverage mask per dropout band.
The mask removes image edges, bright stars, and pixels that lack a required band or have only one exposure (Appendix~\ref{app:selections}).

\subsection{Flux Scale, Astrometry, and Correlated Noise} \label{sec:zeropoint}

\begin{figure*}[!t]
\centering
\includegraphics[width=0.85\textwidth]{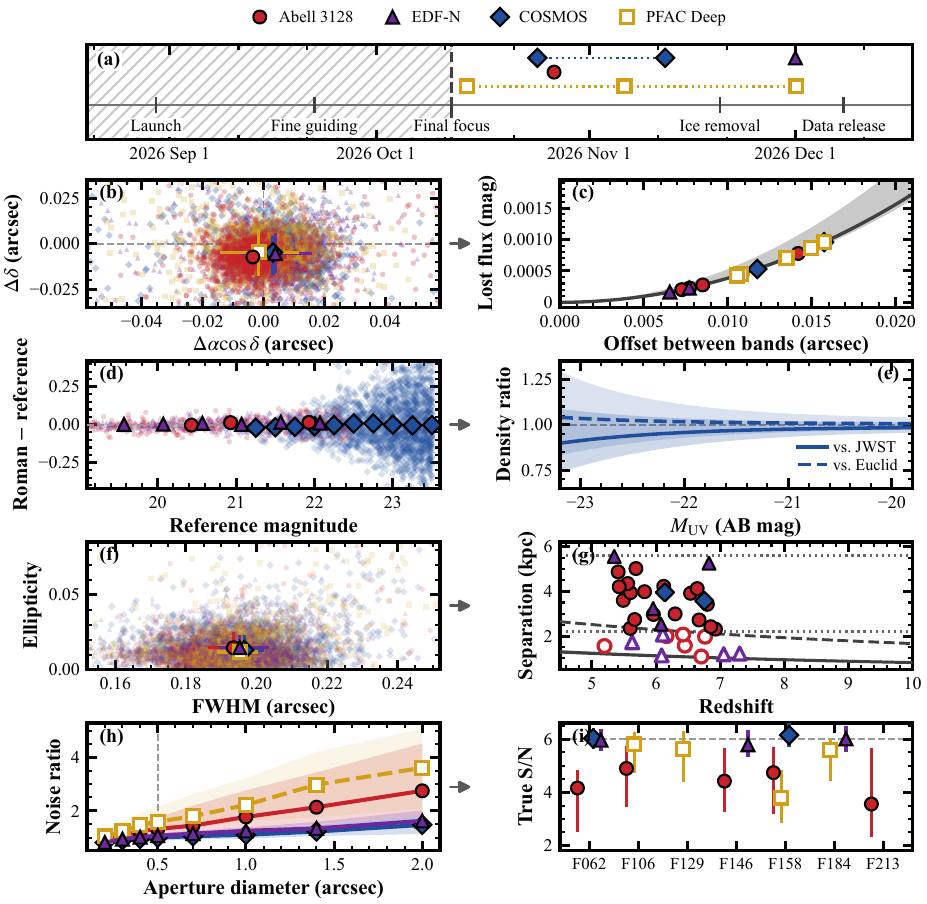}
\caption{Image tests after the final focus adjustment (left) and their effect on the analysis (right, linked by arrows) show median stellar FWHMs of 0.193--0.198$''$, median offsets from Gaia of at most 0.007$''$ along either axis, and F158 fluxes of compact sources in COSMOS within 0.02~mag of JWST and Euclid.
Large symbols in (b) and (f) are field medians in the detection band, and open squares are PFAC Deep, which serves only to validate the images.
Panels (c), (e), and (i) illustrate the effects of interband offsets, photometric calibration, and correlated noise, respectively (Section~\ref{sec:zeropoint}). Panel (g) compares the PSF width with the projected separations of companions (Section~\ref{sec:halo_sims}).
(a)~Commissioning steps and observing dates, hatched before the final focus adjustment.
(b)~Offsets from Gaia~DR3, with the 68\% scatter of single stars.
(c)~Flux lost in our aperture against the offset between bands, for a Gaussian PSF (FWHM $0.195''$, shaded $0.193''$--$0.209''$).
(d)~Roman minus reference magnitudes with running medians, for COSMOS F158 against JWST F150W (compact sources) and F146 against Euclid at zero color (stars in Abell~3128 before and EDF-N after the ice removal, on the October scale).
(e)~Ratio $\phi(M-\Delta m)/\phi(M)$ for the $z=6$ Schechter function of \citet{Bouwens2021}, where $\Delta m$ is the COSMOS F158 offset relative to JWST F150W or Euclid $H$.
(f)~Stellar FWHM and ellipticity across skycells.
(g)~Projected separation against redshift of the 24 components at $0.40''$--$1.00''$ (filled) and the 11 inside $0.40''$ (open), with the PSF FWHM (dark band), the $0.40''$ edge (dashed), and the 2.2--5.6~kpc window of Section~\ref{sec:halo_sims} (dotted).
(h)~Empty-aperture over error-image noise against aperture diameter, with our $0.50''$ aperture dashed.
(i)~Empirical S/N of a source with nominal $\mathrm{S/N} = 6$ (skycell median and 16th--84th percentile range).}
\label{fig:image_quality}
\end{figure*}

The number densities of bright galaxies depend on the flux scale, so we first fix the zero point.
We anchor all photometry to the flux scale of calibration pipeline version~1.2.0, whose fitted offsets from JWST and Euclid for compact sources in COSMOS are below 0.02~mag in absolute value.
After we fit color terms on isolated compact sources, the F158 magnitude minus the JWST NIRCam F150W magnitude at zero color is $+0.014 \pm 0.025$~mag for 2{,}244 sources.
This offset does not depend on magnitude (Figure~\ref{fig:image_quality}(d)).
Against Euclid NISP $H$, the offset is $-0.005 \pm 0.029$~mag for 2{,}525 sources.
Figure~\ref{fig:image_quality}(e) shows how both offsets shift the $z = 6$ luminosity function.
Mosaics from earlier pipeline versions are brighter, and without a transfer onto this scale they would raise the number densities at $\muv = -22$ by a factor of 1.4--1.7.
A flat-field update on 2026 November~11 also changed the throughput without a matching zero-point update.
Stellar F062 magnitudes in COSMOS became 0.10~mag fainter across this update.
We therefore transfer the affected later exposures onto the October scale before stacking (Appendix~\ref{app:cosmos_flux}).
The ice removal around November~20, which warmed parts of the telescope to drive off water ice (Figure~\ref{fig:image_quality}(a)), changed the flux scale much less.
Between November~18 and 30 the same EDF-N stars changed by 0.010, 0.015, and 0.025~mag in F062, F146, and F184.
On the October scale, F146 minus Euclid at zero color is $+0.003 \pm 0.003$~mag for stars in Abell~3128 before the removal and $+0.008 \pm 0.003$~mag for stars in EDF-N after it (Figure~\ref{fig:image_quality}(d)).

\begin{deluxetable*}{llcccccccc}[!t]
\tabletypesize{\footnotesize}
\tablecaption{Astrometric, Point-Spread Function, and Correlated-Noise Tests in the Detection Band \label{tab:image_tests}}
\tablehead{
\colhead{} & \colhead{} & \multicolumn{3}{c}{Gaia stars} & \multicolumn{3}{c}{Euclid galaxies} & \colhead{} & \colhead{} \\
\colhead{Field} & \colhead{Band} & \colhead{$N$} & \colhead{Offset ($''$)} & \colhead{Scatter ($''$)} & \colhead{$N$} & \colhead{Offset ($''$)} & \colhead{Scatter ($''$)} & \colhead{FWHM ($''$)} & \colhead{Noise ratio}
}
\startdata
Abell 3128 & F158 & 1{,}500 & $-0.004$, $-0.007$ & 0.008, 0.008 & 19{,}389 & $-0.004$, $-0.010$ & 0.024, 0.024 & 0.193 & 1.43 \\
EDF-N & F146 & 1{,}790 & $+0.004$, $-0.005$ & 0.012, 0.011 & 6{,}210 & $+0.004$, $-0.007$ & 0.023, 0.024 & 0.195 & 1.07 \\
COSMOS & F158 & 1{,}919 & $+0.003$, $-0.005$ & 0.008, 0.009 & 11{,}577 & $-0.002$, $-0.001$ & 0.023, 0.024 & 0.198 & 0.98 \\
\hline
PFAC (provisional) & F158 & 1{,}339 & $-0.002$, $-0.005$ & 0.012, 0.011 & \nodata & \nodata & \nodata & 0.192 & 1.76 \\
\enddata
\tablecomments{Offsets are medians of Roman minus reference positions in $\Delta\alpha\cos\delta$ and $\Delta\delta$, and scatter is 1.4826 times the median absolute deviation along the same axes.
The noise ratio is the pooled empirical noise in empty $0.50''$-diameter apertures across all measured skycells divided by the error-image pixel errors summed in quadrature within the same aperture.
The FWHM is the median across single skycells.
PFAC lies outside Euclid~DR1.}
\end{deluxetable*}

We measure colors at fixed sky positions in all bands, so the bands must agree in position with Gaia and with each other.
The detection band is F158 in Abell~3128 and COSMOS and F146 in EDF-N.
In this band, the median offsets of unsaturated stars from Gaia~DR3 \citep{GaiaDR32023} are at most 0.007$''$ along either axis (Table~\ref{tab:image_tests} and Figure~\ref{fig:image_quality}(b)).
Between Roman bands, the median stellar offsets are 0.007--0.016$''$.
These offsets cost at most 0.001~mag of flux in our $0.50''$-diameter photometric aperture (Figure~\ref{fig:image_quality}(c)).
Our size measurements compare each source with the point-spread function (PSF), so we also measure the width of the PSF.
A circular Gaussian fitted to the central $0.26''$ of the Gaia stars gives median stellar FWHMs of 0.193--0.198$''$ in the detection bands (Figure~\ref{fig:image_quality}(f)).

Our selection thresholds are set in signal-to-noise ratio (S/N), so they depend on the noise estimate.
The level-3 pixels oversample the native WFI pixels, so adjacent pixels are correlated \citep{Fruchter2002}.
In Abell~3128 and EDF-N, the pipeline error array therefore underestimates the aperture noise.
We instead measure the noise in empty apertures, in every Roman band and in every external band with a local mosaic.
In Abell~3128 F158, a detection with a nominal $\mathrm{S/N} = 6$ has an empirical $\mathrm{S/N}$ of 4.2 from the pooled noise ratio of Table~\ref{tab:image_tests}, or a skycell median of 4.7 (16th--84th percentile range 3.2--5.7; Figure~\ref{fig:image_quality}(h) and (i)).
All depths and selection thresholds use these empirical errors, and photometry taken from the COSMOS catalogs keeps the catalog errors.

\subsection{Dropout Selection} \label{sec:photometry}

A galaxy at high redshift is faint or undetected blueward of its redshifted Lyman break.
We therefore select dropouts, which are sources detected redward of the break and missing in the band blueward of it.
We detect compact sources as local maxima in smoothed inverse-variance signal-to-noise images.
COSMOS uses F158 for these images, and EDF-N uses F146.
Abell~3128 uses F158 and F146 with F213 added, and a second pass searches for faint F106 dropouts.
Automated cuts then remove saturated stars and image artifacts such as diffraction spikes, diffuse ghosts, strongly elongated sources, and single-pixel peaks.
In Abell~3128 and COSMOS, the dropout selection uses Roman photometry only, so external bands can reject candidates but cannot add them.
In EDF-N, deep Euclid and HSC bands bridge the gap between F062 and F146.
When a dropout band has $\mathrm{S/N} < 2$, its $2\sigma$ empirical limit gives a lower limit on the break color.

\textit{F062 dropouts} ($z \sim 5$--7).
In Abell~3128 we require
\begin{equation} \label{eq:a3128_f062}
\begin{aligned}
& \mathrm{F062} - \mathrm{F106} \ge 1.4\ \land\ \mathrm{F106} - \mathrm{F213} \le 1.5 \\
& \land\ (\mathrm{S/N})_{\mathrm{F106}} \ge 5\ \land\ (\mathrm{S/N})_{\mathrm{F146, F158}} \ge 6 \\
& \land\ (\mathrm{S/N})_{\mathrm{F062}} < 2 ,
\end{aligned}
\end{equation}
in COSMOS
\begin{equation} \label{eq:cosmos_f062}
\begin{aligned}
& \mathrm{F062} - \mathrm{F158} \ge 1.4 \\
& \land\ (\mathrm{S/N})_{\mathrm{F158}} \ge 5\ \land\ (\mathrm{S/N})_{\mathrm{F062}} < 2 ,
\end{aligned}
\end{equation}
and in EDF-N
\begin{equation} \label{eq:edfn_f062}
\begin{aligned}
& [\,(\mathrm{S/N})_{\mathrm{F062}} < 2\ \lor\ \mathrm{F062} - \mathrm{F146} > 2.2\,] \\
& \land\ [\,(\mathrm{S/N})_{\mathrm{VIS}} < 2\ \lor\ \mathrm{VIS} - Y > 1.5\,] \\
& \land\ \mathrm{F146} - \mathrm{F184} < 0.75\ \land\ J - H < 0.60 \\
& \land\ (\mathrm{S/N})_{\mathrm{F146}} \ge 6\ \land\ (\mathrm{S/N})_{g, r} < 2 .
\end{aligned}
\end{equation}
Because EDF-N lacks Roman F087 and F106, HSC~$z$ and Euclid~$Y$ define its $z$- and $Y$-dropout selections at $z \sim 7$--8.
Every EDF-N candidate also needs a second detection redward of the break, in Euclid NISP or in F184 (Appendix~\ref{app:selections}).

\begin{figure*}[!t]
\centering
\includegraphics[width=0.80\textwidth]{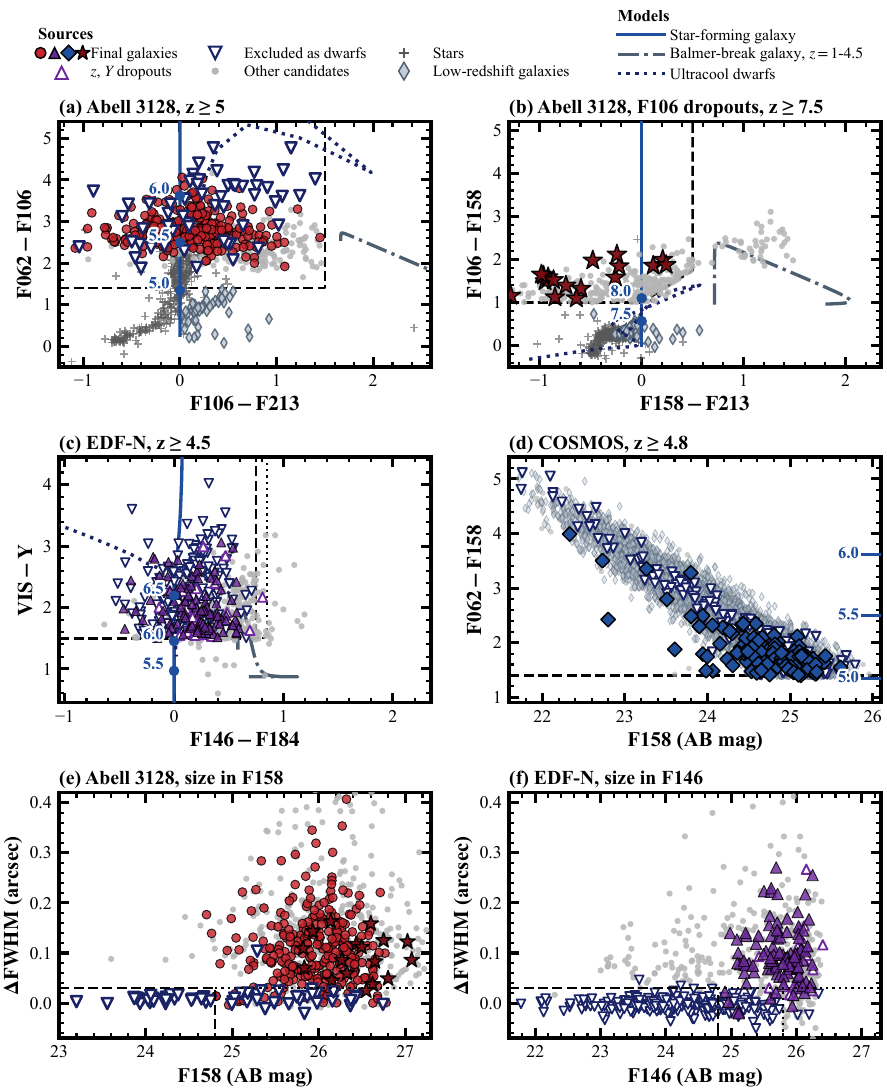}
\caption{Break colors of the dropout candidates, with the selection boundaries dashed.
(a)~Abell~3128 F062 dropouts.
(b)~Abell~3128 F106 dropouts of the diagonal-box search of Equation~(\ref{eq:a3128_diag}), at its colors, with the $1\sigma$ F213 limit for sources with F213 below $\mathrm{S/N} = 2$.
(c)~EDF-N dropouts, with the $\mathrm{F146} - \mathrm{F184} < 0.85$ limit of the $z$-dropout selection dotted, and tracks that approximate VIS by F062 and F087 and $Y$ by F106.
The $z$ and $Y$ dropouts, selected by their own breaks, can lie outside the box.
(d)~COSMOS F062 dropouts.
Panel titles give the lowest redshift each selection admits (Appendix~\ref{app:final_selection}).
Low-redshift galaxies are spectroscopic controls at $z_{\mathrm{spec}} < 4.5$ in (a) and (b) and COSMOS catalog interlopers at $z < 4.8$ in (d).
Tracks are a star-forming galaxy with $\buv = -2$, labeled by redshift, and a Balmer-break galaxy at $z = 1$--4.5.
Galaxies undetected in the dropout band sit at its $2\sigma$ limit, so their break colors are lower limits.
(e, f)~Size excess $\Delta\mathrm{FWHM}$ against detection-band magnitude in Abell~3128 and EDF-N; the dashed corner is the point-source rule and the dotted line the EDF-N limit at $\mathrm{F146} = 25.8$.}
\label{fig:colors}
\end{figure*}

\textit{F106 and F158 dropouts in Abell~3128} ($z \sim 8$--14).
All final F106 dropouts come from a fainter search, which the injected galaxies also use.
The color box of this search has a diagonal edge.
The search takes the $1\sigma$ F213 limit when $\mathrm{S/N}(\mathrm{F213}) < 2$ and requires
\begin{equation} \label{eq:a3128_diag}
\begin{aligned}
& \mathrm{F106} - \mathrm{F158} > 1.0\ \land\ \mathrm{F158} - \mathrm{F213} < 0.5 \\
& \land\ \mathrm{F106} - \mathrm{F158} > 1.0 + 1.5\,(\mathrm{F158} - \mathrm{F213}) \\
& \land\ (\mathrm{S/N})_{\mathrm{F146}} \ge 4.5\ \land\ (\mathrm{S/N})_{\mathrm{F158}} \ge 5.5 \\
& \land\ (\mathrm{S/N})_{\mathrm{F062}} < 2 .
\end{aligned}
\end{equation}
A first pass with higher signal-to-noise limits adds no further F106 dropout.
The F158-dropout selection ($z > 11$) requires $\mathrm{F158} - \mathrm{F213} \ge 1.2$, and none of its candidates reaches the final sample.
The break colors separate the galaxies from most stars and low-redshift galaxies (Figure~\ref{fig:colors}).
Ultracool dwarfs, however, overlap the galaxy colors, and Section~\ref{sec:dwarfs} removes them.

\subsection{Single Exposures and Hot Pixels} \label{sec:level2}

Detector artifacts can mimic faint dropouts in the stacked images, so we check every candidate in the single exposures.
A real galaxy persists across exposures and dithered detector positions.
Cosmic rays, persistence, and unflagged hot pixels are instead isolated in time or fixed on the detector.
We reject a candidate when the diagnostics of the calibrated level-2 exposures flag it as a bad pixel or detector defect.
A detection in another band at $\mathrm{S/N} \ge 2.0$ overrides this rejection.
We then split the single exposures of the detection band into chronological halves, into epochs, and into detector positions.
A candidate that fails a split is rejected.

Single exposures confirm 551 of the 561 final galaxies (98.22\%) at several detector positions.
The released catalog flags the others, and 7 of them are seen at a single detector position.
A control sample shows how often these checks remove real galaxies.
Among 455 high-redshift galaxies in COSMOS identified with JWST photometry, the bad-pixel step removes 0.44\%, and the exposure splits remove 1.32\%.
The only Abell~3128 F158 dropout that passed the initial masks shows why both splits are needed.
This candidate, at $\zphot = 13.71$, passed the detector-position test but failed the chronological split.
Its flux comes from pixels flagged as hot at one dither position and vanishes on clean pixels at the other (Appendix~\ref{app:hotpixel}).

\subsection{Ultracool Dwarfs} \label{sec:dwarfs}

\begin{figure*}[!t]
\centering
\includegraphics[width=\textwidth]{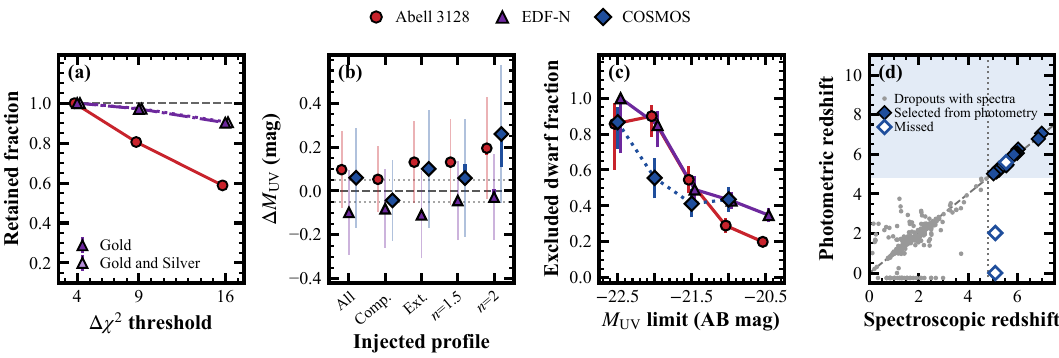}
\caption{Tests of the galaxy selection with injected artificial galaxies, ultracool dwarfs, and spectroscopic redshifts.
(a)~Fraction of injections retained at $\dchi \ge 9$ and 16 relative to $\dchi \ge 4$, for the fields with our multiband redshift fits (not COSMOS).
(b)~Median recovered minus true \muv in the luminosity-function photometry, for the weighted $n = 1$ injections (All) and for compact ($r_e \le 0.12''$), extended, $n = 1.5$, and $n = 2$ subsets, with 68\% errors, scatter (faint bars), and $\pm 0.05$~mag dotted.
(c)~Excluded dwarfs as a fraction of all dropouts brighter than a given \muv at $5.5 \le z < 7.5$, with 68\% binomial errors.
COSMOS (dotted) covers the COSMOS-Web footprint and counts dwarfs to the depth of the optical veto.
(d)~COSMOS2025 (inside COSMOS-Web) or COSMOS2020 photometric redshift against archival spectroscopic redshift for the 353 two-band dropouts with a secure spectrum.
Dots along the bottom have no photometric redshift, filled symbols are dropouts selected with the spectra withheld, and open symbols are the 3 high-redshift dropouts the selection misses, with $z_{\mathrm{spec}} = 4.8$ dotted and $z_{\mathrm{phot}} \ge 4.8$ shaded.}
\label{fig:injections}
\end{figure*}

Milky Way M, L, and T dwarfs have red optical-to-near-infrared colors that mimic a high-redshift Lyman break \citep{Bowler2015Dwarfs, Holwerda2024}, but they are point sources.
We therefore measure the size of every candidate in the detection band as its width excess over the local stellar FWHM, $\Delta\mathrm{FWHM} = \mathrm{FWHM}_{\mathrm{gal}} - \mathrm{FWHM}_{\mathrm{PSF}}$.
We call sources with $\Delta\mathrm{FWHM} > 0.03''$ resolved (Figure~\ref{fig:colors}(e, f)).

In Abell~3128 and EDF-N we apply two rules.
First, the point-source rule excludes every unresolved source brighter than 24.8~mag in the selection photometry of the detection band, regardless of color.
This compactness rule removes no candidate at $\zphot > 8$. Table~\ref{tab:compact_excl} lists the 10 removed compact sources that galaxy templates fit best relative to dwarf models; they may be compact galaxies, active galactic nuclei (AGNs), or little red dots.
Second, we fit every candidate with ATMO~2020 \citep{Phillips2020} and BT-Settl \citep{Allard2012} dwarf atmospheres at 500--3200~K and compare the best dwarf fit with the best galaxy fit at $z \ge 4.5$ through $\dchi_{\mathrm{dwarf}} = \chi^2_{\mathrm{dwarf}} - \chi^2_{z\ge 4.5}$, which is positive when the galaxy fits better.
We exclude fainter unresolved sources with $\dchi_{\mathrm{dwarf}} < 2$ and resolved sources with $\dchi_{\mathrm{dwarf}} < -2$.
In EDF-N, unresolved sources brighter than $\mathrm{F146} = 25.8$ are also excluded if they have T-dwarf colors in Euclid ($J - H < -0.45$) or move between the Euclid and Roman epochs (Appendix~\ref{app:propermotion}).
In COSMOS, where two Roman bands cannot constrain the dwarf fit, we use the COSMOS2025 star-galaxy separation from NIRCam morphologies inside COSMOS-Web; outside it, COSMOS2020 template fits classify all 40 final galaxies as galaxies.

The share of dwarfs among the dropouts grows sharply toward the bright end (Figure~\ref{fig:injections}(c)).
Brighter than $\muv = -22$ at $5.5 \le z < 7.5$, the screen rejects 18 of 20 dropouts in Abell~3128 (90\%, leaving 2 galaxies) and 17 of 20 in EDF-N (85\%, leaving 3).
Galaxy templates fit the broadband photometry of the spectroscopically confirmed T dwarf in Abell~3128 better than dwarf templates do, so only the point-source rule excludes it from the sample.
Fainter than $\mathrm{F158} = 24.8$, a Galactic model of ultracool dwarfs predicts how many residual dwarfs remain in the Abell~3128 sample (Appendix~\ref{app:dwarfs}).

\subsection{The Final Sample} \label{sec:counts}

Photometric redshifts and optical vetoes complete the selection.
Candidates in Abell~3128 and EDF-N need template fits that favor $z \ge 4.5$, and candidates in COSMOS need an external redshift of at least 4.8.
The vetoes reject candidates detected in the optical bands blueward of the break.
When we withhold archival spectra, the selection keeps 14 of the 17 COSMOS dropouts at $z_{\mathrm{spec}} \ge 4.8$ and none of the 336 at lower redshift (Figure~\ref{fig:injections}(d) and Appendix~\ref{app:final_selection}).

The final sample contains 561 galaxies at $z = 4.8$--10.2 over 1.156~deg$^2$.
Table~\ref{tab:counts} gives their numbers per field, dropout band, and photometric tier.
Before this final count, visual inspection removed the remaining artifacts and the dwarf screen of Section~\ref{sec:dwarfs} removed 39 additional dwarf candidates in Abell~3128 and EDF-N (listed under Rej.\ in Table~\ref{tab:counts}).
Figure~\ref{fig:likelihoods}(b) shows the redshift distributions, and Figure~\ref{fig:photometry} shows the Lyman break moving through the bands.

{\setlength{\tabcolsep}{4pt}
\begin{deluxetable*}{lccccccc}[!t]
\tabletypesize{\scriptsize}
\tablecaption{Candidates and Final Galaxies per Field and Selection \label{tab:counts}}
\tablehead{
\colhead{Field and selection} & \colhead{Before visual} & \colhead{Rej.} & \colhead{Final} & \colhead{Gold/CWeb} & \colhead{Silver/Out.} & \colhead{$z$ range} & \colhead{Med.\ $z$} \\
\colhead{} & \colhead{inspection} & \colhead{} & \colhead{} & \colhead{} & \colhead{} & \colhead{} & \colhead{}
}
\startdata
\multicolumn{8}{l}{Abell~3128 (0.263~deg$^2$)} \\
F062 dropouts & 332 & 31 & 301 & 199 & 102 & 5.10--7.92 & 5.97 \\
F106 dropouts\tablenotemark{a} & 20 & 3 & 17 & 2 & 9 & 7.54--10.17 & 8.89 \\
F158 dropouts & 0 & 0 & 0 & \nodata & \nodata & \nodata & \nodata \\
All Abell~3128 & 352 & 34 & 318 & 201 & 111 & 5.10--10.17 & 6.02 \\
\hline
\multicolumn{8}{l}{EDF-N (0.319~deg$^2$)} \\
F062 dropouts & 107 & 5 & 102 & 94 & 8 & 4.79--6.98 & 5.95 \\
$z$ dropouts & 21 & 3 & 18 & 17 & 1 & 6.01--7.64 & 6.81 \\
$Y$ dropouts & 5 & 0 & 5 & 4 & 1 & 6.43--7.78 & 6.79 \\
All EDF-N & 133 & 8 & 125 & 115 & 10 & 4.79--7.78 & 6.01 \\
\hline
\multicolumn{8}{l}{COSMOS (0.574~deg$^2$, from 13{,}624 two-band dropouts)} \\
COSMOS-Web overlap & 81 & 3 & 78 & 63 & \nodata & 4.81--8.11 & 5.48 \\
COSMOS outer & 40 & 0 & 40 & \nodata & 39 & 4.81--8.92 & 5.42 \\
All COSMOS & 121 & 3 & 118 & 63 & 39 & 4.81--8.92 & 5.46 \\
\hline
\textbf{Core total (1.156~deg$^2$)} & \textbf{606} & \textbf{45} & \textbf{561} & \nodata & \nodata & \textbf{4.79--10.17} & \textbf{5.94} \\
\hline
PFAC Deep (prov., 0.121~deg$^2$) & 88 & 0 & 88 & \nodata & \nodata & 6.12--8.69 & 6.76 \\
\enddata
\tablenotetext{a}{Includes 6 diagnostic F106 dropouts at $7.5 \le \zphot < 8.0$ excluded from the Gold and Silver luminosity-function samples.}
\tablecomments{Rej.\ counts the candidates removed by the uniform dwarf screen (Section~\ref{sec:counts}), except in the Abell~3128 F106 and COSMOS rows, where visual inspection and later catalog checks removed them.
In COSMOS, Gold/CWeb counts galaxies with COSMOS2025 photometric redshifts inside the COSMOS-Web NIRCam overlap, and Silver/Out.\ those with COSMOS2020 photometric redshifts in the outer zone.
The COSMOS totals also include 16 galaxies with public archival spectroscopic redshifts, 15 inside the overlap and 1 in the outer zone.}
\end{deluxetable*}}

\subsection{Comparison with Other Roman Searches} \label{sec:cross_catalog}

Two independent searches of the same commissioning images appeared while we prepared this paper.
\citet{Kokorev2026} select galaxies at $z\sim8$--11 in Abell~3128 and in PFAC Deep, which they call the Draco field.
\citet{Li2026} report one compact and luminous candidate at $z\approx8.7$ in PFAC Deep.
We do not use PFAC Deep for measurements because our selection at \mbox{$z\sim5$--7} relies on deep optical imaging, which this field lacks (Section~\ref{sec:images}).
At $z>8$, the Roman F087 band lies blueward of the break and can take this role.
Table~\ref{tab:cross} compares the Abell~3128 candidates at $z\gtrsim8$ that either search selects and the candidate of \citet{Li2026}.

\textbf{A3128-z10b.} Both searches select this source at $z\sim10$.
The F158 magnitude of \citet{Kokorev2026} equals our aperture magnitude corrected as for a point source and is fainter than our total magnitude.
Curves of growth on our images favor a total flux between the two values, and the difference decides whether the source falls in our brightest $z\sim10$ bin (Section~\ref{sec:uvlf_highz}).

\textbf{A3128-z10a.} \citet{Kokorev2026} do not list this source.
On our images it passes their detection and dropout criteria, but a fit to the Roman photometry alone in their apertures favors high redshift by less than their threshold of $\dchi=4$.
Our fit adds the DECam and Euclid VIS nondetections (Section~\ref{sec:highz}).

\textbf{J033021.2$-$521857.} Both searches select this source at $z\approx8.9$.
We resolve the neighboring component J033021.1$-$521859, within $2''$, as a separate object, and the brighter \muv of \citet{Kokorev2026} matches the blended light of the pair (Section~\ref{sec:blending}).

\textbf{J033201.1$-$523543.} Both searches select this bright source, at photometric redshifts on either side of $z=8$.

\textbf{Sources only in \citet{Kokorev2026}.} We detect \mbox{A3128-100298} and \mbox{A3128-454805}, but our bright-star mask excludes both.
Our effective areas and injections (Appendix~\ref{app:catalogue}) exclude the same pixels, so the luminosity functions account for this loss.
\mbox{A3128-396909} fails our F106 dropout color cut by 0.35~mag.

\textbf{J173616.2$+$732024.} \citet{Li2026} and \citet{Kokorev2026} both select this PFAC Deep source.
It is the brightest source at $z>8$ in our provisional PFAC Deep list, released with the catalog (Appendix~\ref{app:catalogue}), and the three searches give consistent photometric redshifts.

\begin{deluxetable*}{lllllllll}[!t]
\tabletypesize{\footnotesize}
\tablecaption{Candidates at $z\gtrsim8$ in Abell~3128 and PFAC Deep Selected by This Work or \citet{Kokorev2026} \label{tab:cross}}
\tablehead{\colhead{This work} & \colhead{K26} & \multicolumn{2}{c}{\zphot} & \multicolumn{2}{c}{F158 (AB mag)} & \multicolumn{2}{c}{\muv} & \colhead{Selected by} \\
\colhead{} & \colhead{} & \colhead{Ours} & \colhead{K26} & \colhead{Ours} & \colhead{K26} & \colhead{Ours} & \colhead{K26} & \colhead{}}
\startdata
J032932.5$-$522833 (A3128-z10b) & A3128-142998 & 9.96 & 10.28 & 25.88 & 26.27 & $-$21.55 & $-$21.32 & Both \\
J033003.5$-$522321 (A3128-z10a) & \nodata & 10.17 & \nodata & 25.85 & \nodata & $-$21.63 & \nodata & This work \\
J033021.2$-$521857 & A3128-216690 & 8.92 & 8.83 & 26.32 & 26.21 & $-$20.93 & $-$21.25 & Both$^{a}$ \\
J033201.1$-$523543 & A3128-134308 & 7.91 & 8.14 & 24.55 & 24.63 & $-$22.49 & $-$22.69 & Both \\
\nodata & A3128-100298 & 8.44 & 8.45 & 26.17 & 26.15 & \nodata & $-$21.16 & K26; star mask \\
\nodata & A3128-454805 & \nodata & 9.02 & 26.42 & 26.39 & \nodata & $-$20.94 & K26; star mask \\
\nodata & A3128-396909 & \nodata & 8.88 & \nodata & 26.61 & \nodata & $-$20.98 & K26; color cut \\
J173616.2$+$732024 & Draco-570652 & 8.69 & 8.53 & 25.40 & 25.23 & $-$21.95 & $-$21.93 & All three$^{b}$ \\
\enddata
\tablenotetext{a}{Our J033021.1$-$521859, within $2''$, is a separate object in our catalog.}
\tablenotetext{b}{PFAC-z8 of \citet{Li2026}, who give $\zphot=8.68$, F158 $=25.34$, and $\muv=-22.0$; our values come from the provisional PFAC Deep list.}
\tablecomments{K26 denotes \citet{Kokorev2026}, with their identifiers, photometric redshifts, F158 total magnitudes, and \muv.
Our F158 values are total magnitudes; for the two masked sources they come from our measurements before the final mask.
Our \muv include the lensing correction of Appendix~\ref{app:lens}; those of K26 assume no magnification.}
\end{deluxetable*}

\section{Two Candidate GN-z11 Analogs at $z \sim 10$} \label{sec:z10}

\begin{figure*}[!t]
\centering
\includegraphics[width=\textwidth]{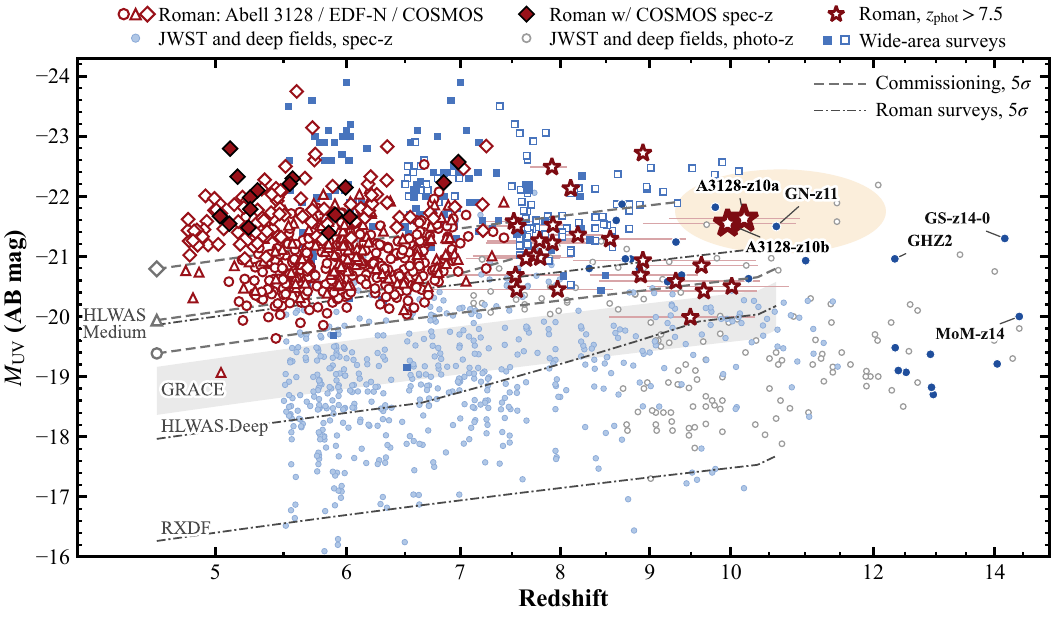}
\caption{UV absolute magnitude versus redshift for 561 Roman galaxies (red) and 939 literature galaxies.
Open red circles, triangles, and diamonds mark Roman galaxies in Abell~3128, EDF-N, and COSMOS, respectively. Filled dark red diamonds mark COSMOS galaxies with spectroscopic redshifts.
Stars mark Roman candidates at $\zphot>7.5$, with 68\% redshift intervals except the 2 in COSMOS. The two candidate GN-z11 analogs, A3128-z10a and A3128-z10b, are the largest stars.
The shaded ellipse highlights A3128-z10a, A3128-z10b, and GN-z11, which is plotted at its NIRSpec prism magnitude near 1500~\AA\ \citep{Bunker2023}.
Circles show galaxies from JWST imaging, deep Hubble fields, and lensing clusters, filled blue for spectroscopic redshifts \citep{Oesch2015,Schaerer2022,Harikane2024,Harikane2025,Heintz2025,Bakx2026,CurtisLake2026,RobertsBorsani2026,Scholtz2026,Tang2026,Nakane2026,Kreilgaard2026,Tanaka2026} and open gray for photometric redshifts \citep{Donnan2023,Harikane2023,Casey2024,Finkelstein2024,Kreilgaard2026}.
Larger dark blue circles mark confirmed galaxies at $z>8$ brighter than $\muv=-20.5$ or at $z>12$.
Blue squares show ground-based and Hubble wide-area surveys, filled for spectroscopic redshifts \citep{Harikane2022,Harikane2025,RobertsBorsani2025,Bakx2026,Komarova2026} and open for photometric redshifts \citep{Bowler2020,Kauffmann2022,Donnan2023,Leethochawalit2023,Varadaraj2023}.
Roman magnitudes are corrected for lensing.
Dashed curves show the $5\sigma$ depths of our fields for a flat $f_\nu$ continuum redward of \lya (F158 in COSMOS and Abell~3128, F146 in EDF-N), and each curve starts at its field's gray symbol.
Dash-dotted curves show the corresponding limits for the High-Latitude Wide-Area Survey (HLWAS) \citep{RDoxHLWAS2026} and the Roman eXtreme Deep Field (RXDF) \citep{Yan2026}, and the gray band spans the GRACE depths \citep{GRACE2026}.
The horizontal axis is linear in $\log(1+z)$.}
\label{fig:muvz}
\end{figure*}

Most of our galaxies are brighter than those found in JWST imaging and deep Hubble fields (Figure~\ref{fig:muvz}).
Over 1.156~deg$^2$ in the three fields, we find 229 sources at $5.5\le z<10.5$ with $\muv<-21$, including 221 with photometric redshifts.
Among these bright sources, two candidates in Abell~3128 lie close to GN-z11 in both UV luminosity and redshift.

\begin{figure*}[!t]
\centering
\includegraphics[width=\textwidth]{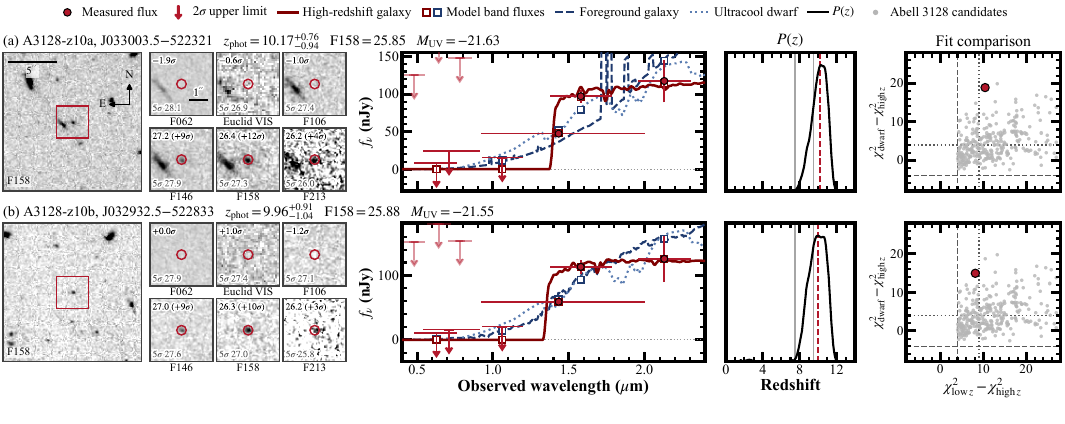}
\caption{The two Abell~3128 candidates at $z\sim10$, A3128-z10a (a) and A3128-z10b (b); (a) has a bright neighbor 1.03$''$ to the east, outside the aperture.
Each row shows a $14.3''$ F158 image, on which the red box outlines the $3.3''$ cutouts (north up, east left).
All cutouts in a row share one point-source flux scale, so a shallow band looks noisier rather than empty.
Circles mark the $0.25''$-radius apertures.
Labels above each cutout give the aperture magnitude and S/N (S/N alone below 2), and labels below give the local $5\sigma$ depth. Row headings give \zphot (median and 16th--84th percentiles), the total F158 magnitude, and \muv.
The spectral energy distributions show $1\sigma$ errors or $2\sigma$ upper limits, with ground-based DECam $griz$ in lighter symbols, together with the best high-redshift, foreground, and dwarf templates; open squares give the band fluxes of the high-redshift (red) and foreground (blue) models.
In each $P(z)$ the dashed line marks the median and the gray lines mark $z=7.5$ and 9.5.
At right, positive $\dchi$ and $\dchi_{\rm dwarf}$ favor the high-redshift fit over foreground galaxies and ultracool dwarfs, respectively. Gray points show other Abell~3128 candidates. Figure~\ref{fig:likelihoods}(a) gives the size-dependent dwarf cuts.}
\label{fig:highz}
\end{figure*}

\begin{deluxetable*}{llccccccccc}[!t]
\tabletypesize{\scriptsize}
\tablecaption{Candidates in the Core Sample at $\zphot \ge 8.0$ \label{tab:highz}}
\tablehead{
\colhead{Name} & \colhead{Field} & \colhead{R.A.} & \colhead{Decl.} & \colhead{Tier} & \colhead{$m_{\mathrm{tot}}$} & \colhead{\zphot} & \colhead{68\% interval} & \colhead{\muv} & \colhead{$\mu$} & \colhead{$r_e$} \\
\colhead{} & \colhead{} & \colhead{(deg)} & \colhead{(deg)} & \colhead{} & \colhead{(AB mag)} & \colhead{} & \colhead{} & \colhead{(AB mag)} & \colhead{} & \colhead{(kpc)}
}
\startdata
J033003.5$-$522321 (A3128-z10a)\tablenotemark{a} & Abell~3128 & 52.51442 & $-52.38929$ & Gold & 25.85 & 10.17 & 9.23--10.93 & $-21.63$ & 1.07 & 0.48 \\
J033134.7$-$522733 & Abell~3128 & 52.89473 & $-52.45934$ & Silver & 26.80 & 10.01 & 8.97--10.78 & $-20.50$ & 1.09 & 0.39 \\
J032932.5$-$522833 (A3128-z10b)\tablenotemark{a} & Abell~3128 & 52.38556 & $-52.47583$ & Silver & 25.88 & 9.96 & 8.92--10.87 & $-21.55$ & 1.08 & 0.40 \\
J033021.1$-$521859 & Abell~3128 & 52.58794 & $-52.31643$ & Silver & 26.82 & 9.66 & 8.89--10.34 & $-20.42$ & 1.05 & 0.52 \\
J033205.7$-$521606 & Abell~3128 & 53.02374 & $-52.26859$ & Gold & 26.46 & 9.63 & 8.87--10.36 & $-20.85$ & 1.02 & $< 0.35$ \\
J033028.2$-$525615 & Abell~3128 & 52.61765 & $-52.93759$ & Silver & 27.19 & 9.49 & 8.53--10.31 & $-19.99$ & 1.02 & 0.43 \\
J033018.1$-$522809 & Abell~3128 & 52.57553 & $-52.46921$ & Silver & 26.60 & 9.31 & 8.42--10.38 & $-20.59$ & 1.17 & 0.29 \\
J100030.8+023732 & COSMOS & 150.12841 & 2.62569 & Outer & 24.57 & 8.92 & \nodata & $-22.72$ & 1.00 & 0.56 \\
J033021.2$-$521857 & Abell~3128 & 52.58848 & $-52.31604$ & Silver & 26.32 & 8.92 & 8.14--10.33 & $-20.93$ & 1.05 & 0.51 \\
J033053.1$-$522617 & Abell~3128 & 52.72115 & $-52.43814$ & Silver & 26.24 & 8.89 & 8.32--9.58 & $-20.69$ & 1.38 & 0.31 \\
J032829.7$-$524432 & Abell~3128 & 52.12380 & $-52.74246$ & Silver & 25.83 & 8.54 & 7.90--9.44 & $-21.29$ & 1.02 & 0.68 \\
J033046.0$-$524737 & Abell~3128 & 52.69176 & $-52.79387$ & Silver & 25.68 & 8.19 & 7.76--8.47 & $-21.36$ & 1.04 & 0.54 \\
J095935.3+022702 & COSMOS & 149.89701 & 2.45077 & CWeb & 25.00 & 8.11 & \nodata & $-22.13$ & 1.00 & $< 0.46$ \\
\enddata
\tablenotetext{a}{Candidate GN-z11 analogs (Figure~\ref{fig:highz}).}
\tablecomments{In Abell~3128, \zphot is the median of $P(z)$, and the interval spans its 16th to 84th percentiles.
The COSMOS galaxies (tiers CWeb and Outer) take photometric redshifts from COSMOS2025 and COSMOS2020, respectively, without an interval (Appendix~\ref{app:final_selection}).
Here $m_{\mathrm{tot}}$ is the observed total F158 magnitude, and $\mu$ is the lensing magnification.
Both \muv and the catalog half-light radius $r_e$ include the lensing correction.
Radii come from Gaussian widths ($2\sigma$ upper limits for unresolved sources). Figure~\ref{fig:z10_size} uses exponential profiles instead.}
\end{deluxetable*}

\subsection{Evidence for the Two Candidates} \label{sec:highz}

Only two of the 7 Abell~3128 candidates at $\zphot\ge9$ are detected in F213 (Figure~\ref{fig:highz}).
We detect A3128-z10a ($\zphot=10.17$) at $4.1\sigma$ and A3128-z10b ($\zphot=9.96$) at $3.5\sigma$ in this band.
The other 5 fall below $2\sigma$ in F213, leaving detections only in the overlapping F146 and F158 bands (Appendix~\ref{app:highz_other}).
Table~\ref{tab:highz} lists the candidates at $\zphot\ge8.0$.

Both sources in Figure~\ref{fig:highz} fall below $2\sigma$ in F062, F106, Euclid VIS, and DECam $griz$.
In single exposures we recover A3128-z10a at 8 of 9 detector positions and A3128-z10b at 4 of 4 ($\mathrm{S/N}\ge2.5$).
These repeated detections argue against hot pixels (Section~\ref{sec:level2}).
Both are resolved in F158 (Section~\ref{sec:z10_properties}).
Their photometry alone favors the high-redshift fits over ultracool-dwarf spectra by $\dchi_{\mathrm{dwarf}}=18.9$ and 15.0.

The evidence for a Lyman break comes mainly from F106 and the F146-to-F158 flux ratio, since the broad F146 band spans the break.
The F106 fluxes lie $2.5\sigma$ and $2.6\sigma$ below the best-fitting foreground models at $z<4.5$.
With the selection templates (Appendix~\ref{app:final_selection}), we find $\dchi=10.4$ and 8.2, with $P(z>9.5)=0.77$ and 0.67, respectively.
Setting the negative F106 fluxes ($-1.0\sigma$ and $-1.2\sigma$) to zero without changing their uncertainties reduces \dchi to 7.4 and 4.7, still above the selection threshold of 4.

We tested three additional foreground template sets from \texttt{EAZY} at $z<6$ \citep{Brammer2008}.
The first includes star-forming, dusty, and quiescent galaxies with moderate nebular emission (rest-frame \oiii equivalent widths up to 138~\AA).
The second combines the \texttt{EAZY} dusty and emission-line templates with the strong-line spectrum of \citet{Erb2010}.
The third combines the spectrum of \citet{Erb2010} with the first set and copies of that set reddened by $A_V=1$--4 following \citet{Calzetti2000}.
Even the best foreground fits give $\chi^2$ values above those of the original high-redshift fits by 9.3 for A3128-z10a and 7.7 for A3128-z10b.

We added noise to the best-fitting model fluxes using the measured uncertainties and repeated the photometric selection.
For the foreground spectra from the second set, 0.020\% and 0.17\% of realizations pass at $\zphot\ge9.5$ with at least the observed \dchi, compared with 18\%--23\% for the high-redshift spectra.
The injection test below converts such fractions into numbers of interlopers by weighting each galaxy type by its abundance.

Strong emission lines combined with heavy reddening can still mimic a Lyman break \citep[e.g.,][]{ArrabalHaro2023}.
We applied the same attenuation law to two templates with combined rest-frame H$\beta$ and [\ion{O}{3}] equivalent widths of 1564 and 2820~\AA\ (the latter from \citealt{Erb2010}).
Adding the weaker-line template at $A_V=2$ to the selection library gives $\dchi=10.4$ and 6.6.
At $A_V=4$, both templates reduce \dchi below the selection threshold, so the photometry alone cannot exclude such dusty strong-line galaxies.
The values for A3128-z10a and A3128-z10b are $(3.5,2.2)$ for the weaker lines and $(1.8,1.1)$ for the stronger lines.
These models fit well only in a narrow interval near $z=2.54$, where \oiii enters F158 and \ha leaves F213.
Including both templates over the full attenuation range thus changes the integrated $P(z>9.5)$ little, to 0.76 and 0.66.

To estimate contamination by red galaxies, we injected 24{,}000 COSMOS2025 sources at $z=0.5$--4.5 into the Abell~3128 images.
Of the 73 injections passing the luminosity-function selection at $\zphot\ge7.5$, 16 reach $\zphot\ge9.5$.
For our estimate we require $\mathrm{S/N}\ge5$ in NIRCam F150W, F277W, and F444W and $\mathrm{F150W}-\mathrm{F277W}>-0.4$ in the parent catalog.
Of the 16 recoveries, none meet both requirements.
Spurious F150W detections account for 15 recoveries, including all three with reconstructed $\muv\le-21.5$.
The remaining source passes the S/N cuts but fails the color cut ($\mathrm{F150W}-\mathrm{F277W}=-1.20$).

At $7.5\le\zphot<9.5$, the 11 recoveries in Figure~\ref{fig:uvlf}(c) and (d) predict $8.28 \pm 3.02$ interlopers after weighting by parent abundance and survey area.
On the wider magnitude grid of the injection simulations, the same redshift range gives 12 recoveries, corresponding to $8.70 \pm 3.05$ interlopers among 9 candidates.
The simulated interlopers therefore match the candidates in number at $7.5\le\zphot<9.5$.
At $\zphot\ge9.5$, no recovery meets both requirements. With the mean weight of the 12 recoveries at $7.5\le\zphot<9.5$, the one-sided 84\% Poisson upper limit is 1.3 interlopers.
The limit rises to 2.0 with the mean weight of all injections and 3.8 with the largest weight.

\subsection{Grism Spectra of the High-Redshift Candidates} \label{sec:grism} \label{app:grism}

\begin{figure*}[!t]
\centering
\includegraphics[width=\textwidth]{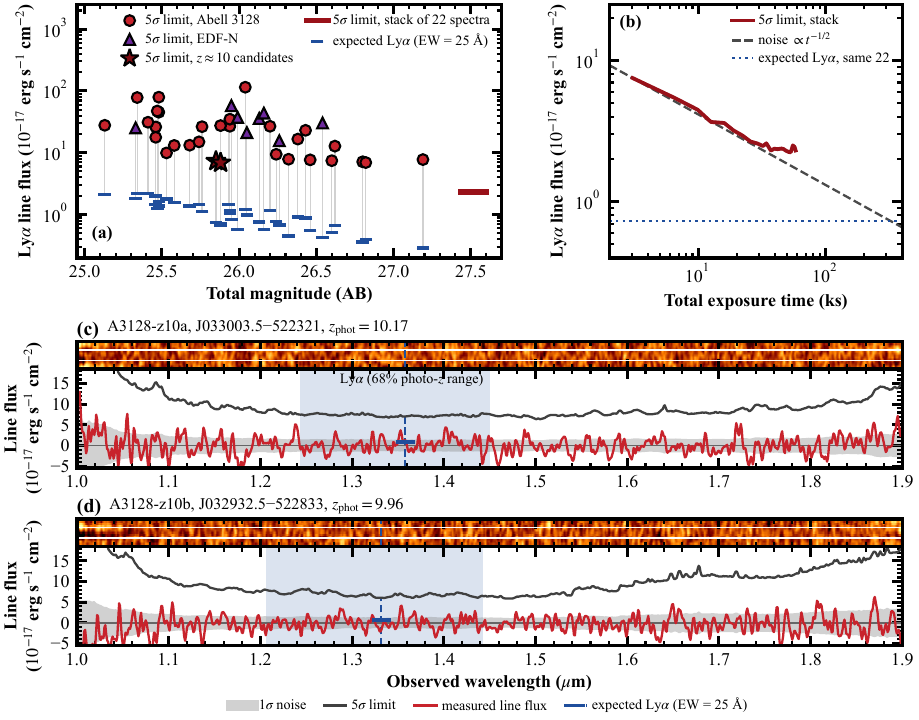}
\caption{\lya sensitivity of the Roman G150 spectra.
(a)~The $5\sigma$ flux limits (median over each covered \lya window within 1.00--1.90~$\mu$m) lie above the fluxes expected for a rest-frame equivalent width of 25~\AA\ (blue bars), to which thin lines join them.
Stars mark the two $z\sim10$ candidates, and the red bar at the right edge is the limit of the stack. Magnitudes are F158 in Abell~3128 and F146 in EDF-N.
(b)~The red curve shows how the limit changes as we stack spectra, deepest first, with the uncertainty of its blank-sky noise as a band. The dashed line shows $t^{-1/2}$ scaling from the deepest spectrum, and the dotted line the expected flux for the stack ($0.73 \times 10^{-17}$~erg~s$^{-1}$~cm$^{-2}$), which the dashed line reaches near 322~ks.
(c, d)~Two-dimensional S/N (top) and line flux (red, bottom) for A3128-z10a and A3128-z10b.
The S/N is continuum-subtracted, smoothed by one pixel, and scaled from $-4$ (black) to $+6$ (white), with thin lines bracketing the central five rows.
Below it, the gray band shows the $1\sigma$ noise around zero and the black curve the $5\sigma$ limit.
The blue shading spans the 68\% redshift interval. The dashed line marks \lya at \zphot and the blue bar its expected flux.
Fluxes are uncorrected for lensing.}
\label{fig:grism}
\end{figure*}

Neither A3128-z10a nor A3128-z10b shows a secure \lya line in the Roman G150 spectra (Figure~\ref{fig:grism}(c) and (d)).
The spectra also cannot exclude the dusty foreground galaxies of Section~\ref{sec:highz}.
At $A_V=4$, their predicted \oiii fluxes of $(1.7\text{--}2.5)\times10^{-17}$~erg~s$^{-1}$~cm$^{-2}$ correspond to only 0.9--1.1 times the local noise.
Deeper spectroscopy or imaging at 3--5~$\mu$m could distinguish these solutions.

Of the 47 Abell~3128 and EDF-N candidates whose 68\% redshift intervals extend above $z=7.2$, 40 lie in the G150 footprint.
Our COSMOS data contain no G150 exposures.
We calibrated the spectral traces on field stars and extracted spectra with RomanXYZ \citep{ZhuRomanXYZ}, recovering 14 of 17 EDF-N \ha emitters with DESI redshifts.
In 39 spectra we could search for \lya within the usable G150 range (1.00--1.90~$\mu$m).
We found 2 peaks with $\mathrm{S/N}\ge5$ in the \lya windows.
One disappeared when we omitted the dominant dither position.
The other passed the dither and blank-sky tests, but subsequent inspection showed comparable signal on and off the spectral trace.
We therefore find no secure \lya detection.

We estimated the matched-filter noise on blank sky and corrected the flux limits for losses measured with injected lines.
The median $5\sigma$ limits are $1.78\times10^{-16}$ in Abell~3128 and $3.32\times10^{-16}$~erg~s$^{-1}$~cm$^{-2}$ in EDF-N (Figure~\ref{fig:grism}(a)).
\label{sec:cosmos_test}%
A line with rest-frame equivalent width $\mathrm{EW}_0=25$~\AA\ would reach a median of only 4.9\% of the local limit.
We estimated the continuum from the UV slope and the total detection-band flux density, using F146 as a proxy for F158 in EDF-N.
We evaluated the ratio at the \lya wavelength implied by \zphot or, for the 15 sources with \lya below the G150 band edge, at the median wavelength of the covered interval.
To predict the number of detections, we adopted the \lya emitter fractions measured for fainter galaxies at $z\sim7$ \citep{Pentericci2018,Nakane2024} and the exponential equivalent-width scales of \citet{Pentericci2018}.
We would then expect only 0.004--0.044 detections.

Excluding the two spectra with peaks leaves 22 usable spectra at the predicted \lya wavelength for an inverse-variance-weighted stack (Figure~\ref{fig:grism}(b)).
For a line exactly at each \zphot, the scatter of blank-sky stacks gives $5\sigma$ sensitivities of $2.31\times10^{-17}$~erg~s$^{-1}$~cm$^{-2}$ and 66~\AA.
Allowing for redshift uncertainty with a Gaussian of rest-frame width $\sigma=87$~\AA\ raises the equivalent-width limit to 545~\AA.
This width is the median of the larger half-widths of the redshift intervals converted to rest-frame wavelength.

\subsection{Properties of the Two Candidates} \label{sec:z10_properties}

At their photometric redshifts, A3128-z10a and A3128-z10b have lensing magnifications of 1.07 and 1.08, respectively (Appendix~\ref{app:lens}).
Their intrinsic UV magnitudes are $-21.63$ and $-21.55$.
Only F213 lies entirely redward of the break throughout both 68\% redshift intervals, leaving the UV slopes poorly constrained.
For stellar UV emission and a Kroupa initial mass function, the calibration of \citet{KennicuttEvans2012} gives star formation rates (SFRs) of 18 and 16~\msun~yr$^{-1}$ without a dust correction.

Both candidates are resolved in F158 (Figure~\ref{fig:z10_size}).
We fitted exponential profiles convolved with empirical PSFs (Appendix~\ref{app:catalogue}), including the eastern neighbor of A3128-z10a in the fit.
The circularized source-plane half-light radii are $0.40\;[0.30,\,0.45]$ and $0.31\;[0.21,\,0.37]$~kpc, with 68\% intervals in brackets.
The Bayesian information criterion \citep{Schwarz1978} favors the exponential profiles over point sources by $45.4\;[20.2,\,66.5]$ and $15.9\;[11.0,\,53.3]$.
None of the point sources injected into nearby backgrounds at matched S/N appeared as extended.
In F146, A3128-z10a is marginally resolved and the fitted axis ratio of A3128-z10b reaches its lower bound.
F213 is too shallow to measure either size.

Both F158 radii lie below the mean size--luminosity relation of \citet{Holwerda2015} at $z\sim9$--10.
They are several times larger than the half-light radius of GN-z11 measured from its combined core and extended emission \citep{Tacchella2023} and that of GHZ2 \citep{Castellano2024}, and close to that of JADES-GS-z14-0 \citep[labeled in Figure~\ref{fig:z10_size};][]{Carniani2024}.
If UV light traces star formation, the mean SFR surface densities within $r_e$, $\Sigma_{\rm SFR}={\rm SFR}/(2\pi r_e^2)$, are $18.1\;[13.2,\,33.8]$ and $27.6\;[18.3,\,61.0]$~\msun~yr$^{-1}$~kpc$^{-2}$.

The source 1.03$''$ east of A3128-z10a is visible in F062, F106, and Euclid VIS, placing it in the foreground.
We find no other candidate at $\zphot>8$ within $5'$ of either source, consistent with the 0.5 expected within such a circle from the field average.

\subsection{The Expected Number of GN-z11 Analogs} \label{sec:z10_abundance}

GN-z11 has $z=10.60$ and $\muv=-21.50$ from its NIRSpec prism spectrum near rest-frame 1500~\AA\ \citep{Bunker2023}.
We call A3128-z10a and A3128-z10b candidate analogs because they match GN-z11 in UV luminosity at similar redshifts (Figure~\ref{fig:muvz}).

\begin{figure}[!t]
\centering
\includegraphics[width=\columnwidth]{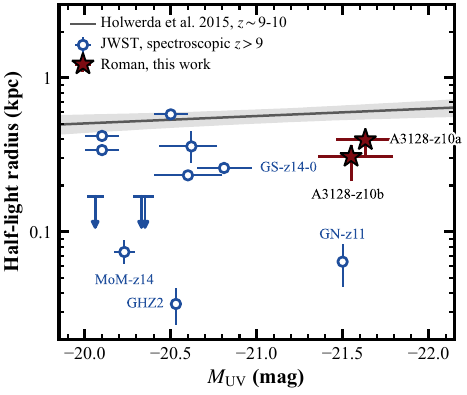}
\caption{Half-light radius versus UV absolute magnitude.
Stars show the two Roman candidates in F158, corrected for lensing, with 68\% intervals.
The line and shaded band show the $z\sim9$--10 relation of \citet{Holwerda2015} and its 68\% uncertainty.
Open circles show measurements at spectroscopic $z>9$ \citep{Tacchella2023,Bunker2023,Castellano2024,Carniani2024,Naidu2025,Finkelstein2022,ArrabalHaro2023,Akins2026,Donnan2026,ArrabalHaro2023b}, including four redshifts from continuum breaks.
Arrows mark upper limits \citep{Donnan2025}.}
\label{fig:z10_size}
\end{figure}

Only Abell~3128 (0.263~deg$^2$) has the filter coverage required by our F106-dropout selection.
To predict the number of analogs in this field, we used 12 luminosity functions at $z\sim10$ \citep{Oesch2018,Bowler2020,PerezGonzalez2023,Casey2024,Donnan2024,Finkelstein2024,McLeod2024,Harikane2025,Whitler2025,Franco2025,Kreilgaard2026}.
The 68\% magnitude intervals of both candidates span $\muv=-21.5$ (Figure~\ref{fig:z10_size}).
At the steep bright end, fainter galaxies can contribute substantially to the counts through scatter across this threshold.
We weighted each simulated galaxy by the predicted abundance at its input magnitude and redshift, accounting for lensing and the sampling density of the injections.
We then applied $9.5\le\zphot\le11$ and $\muv\le-21.5$ to the recovered values.
For \citet{Franco2025} we used only the two brightest bins, omitting scatter from fainter galaxies.

Across the 12 luminosity functions, we expect 0.057--1.77 galaxies (median 0.67).
The Poisson probability of finding at least two galaxies ranges from 0.16\% to 53\% (median 14.4\%).
Such a count is rare for the lowest predicted abundances and common for the highest.
These probabilities hold the luminosity functions and recovery model fixed and omit cosmic variance.

Requiring an additional $3\sigma$ detection in F213 lowers the median expectation to 0.51 galaxies.
Widening the redshift window alone to $9\le\zphot\le11$ raises it to 1.05.
For comparison, a binned calculation restricted to true $\muv\le-21.5$ and $9.5\le z\le11$ gives a median of 0.51 galaxies.
The F106-dropout completeness is $0.301 \pm 0.033$ in the candidates' magnitude bin ($-22\le\muv<-21.5$), for which Section~\ref{sec:uvlf_highz} gives the number density.

\section{The UV Luminosity Function at $z \sim 6$--10} \label{sec:z6}

In Abell~3128 and EDF-N, the dwarf cuts remove most dropouts brighter than $\muv=-22$ (Section~\ref{sec:dwarfs}).
Ground-based seeing can also blend fainter galaxies into a single bright source (Section~\ref{sec:blending}).

\subsection{The UV Luminosity Function at $z \sim 6$ and 7} \label{sec:uvlf}

\begin{figure*}[!t]
\centering
\includegraphics[width=0.82\textwidth]{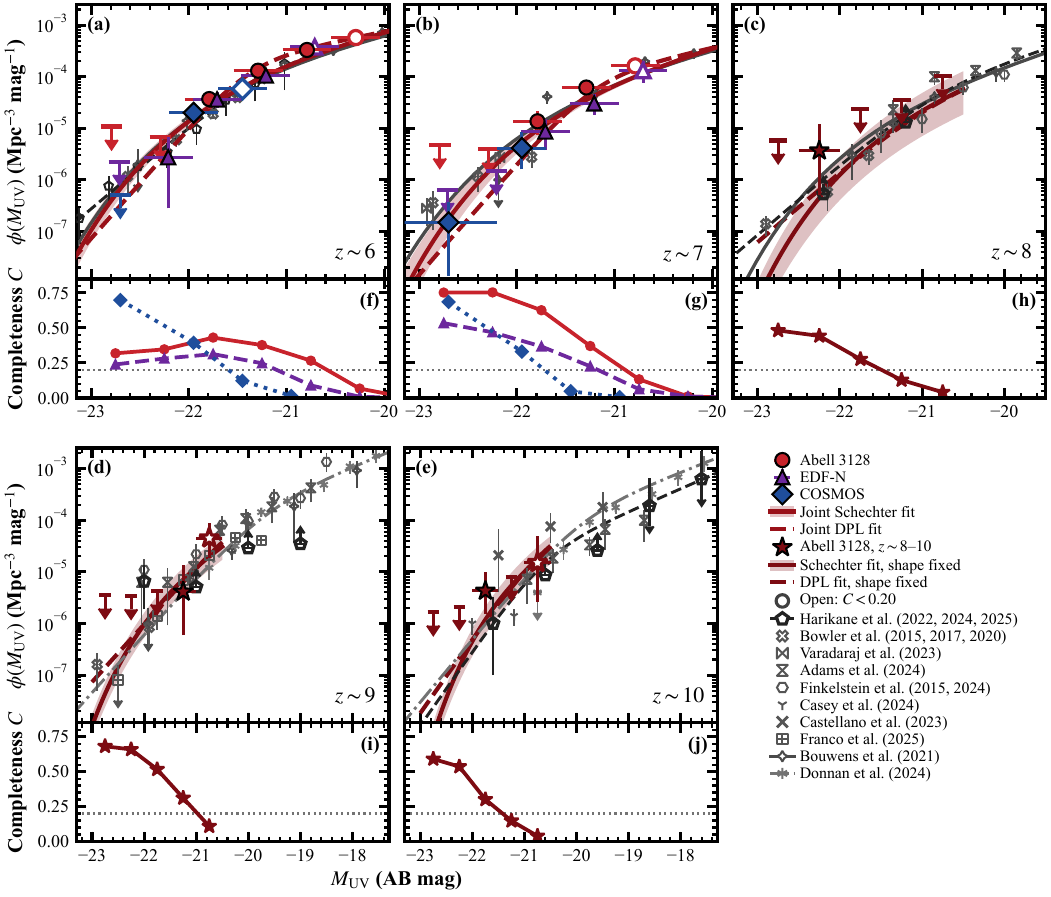}
\caption{UV luminosity functions at $z\sim6$--10 (a)--(e), with $5.5\le z<6.5$, $6.5\le z<7.5$, $7.5\le z<8.5$, $8.5\le z<9.5$, and $9.5\le z\le11$. Each strip below a panel shows the fraction $C$ of injected galaxies recovered (f)--(j), one curve per field.
In (a) and (b) the Roman densities account for expected low-redshift interlopers and residual dwarfs. In (c)--(e) the background comes from simulated low-redshift interlopers, with none recovered at $z\sim10$ after the parent sample cuts (Appendix~\ref{app:uvlf_fit}). Red circles, purple triangles, and blue diamonds mark Abell~3128, EDF-N, and COSMOS, respectively, in (a) and (b). Dark red stars mark Abell~3128 in (c)--(e).
Red curves show our Schechter fits (solid, with 68\% intervals) and double power laws (dashed).
We fit the three fields jointly with fainter HST data in (a) and (b).
In (c)--(e) we fit only the normalization of each function to Abell~3128.
The filled star in (e) marks the two candidate GN-z11 analogs of Section~\ref{sec:z10}.
Open Roman symbols fall below $C=0.20$ (dotted lines) and enter the fits only in (c)--(e).
Colored arrows give $1\sigma$ upper limits. The Roman error bars at $z\sim10$ include only Poisson uncertainties (Appendix~\ref{app:uvlf_fit}).
Black pentagons and dashed curves show the measurements and fits of \citet{Harikane2022,Harikane2024,Harikane2025}.
Gray symbols show HST and ground-based measurements \citep{Bouwens2021,Bowler2015Dwarfs,Bowler2017,Bowler2020,Varadaraj2023,Finkelstein2015} and JWST measurements \citep{Adams2024,Finkelstein2024,Franco2025,Donnan2024,Casey2024,Castellano2023}.
Gray curves show the fits of \citet{Bouwens2021} at $z\sim6$--8 (solid) and \citet{Donnan2024} at $z\sim9$ and 10 (dash-dotted).}
\label{fig:uvlf}
\end{figure*}

Near $\muv=-22$, our Schechter fits are broadly consistent with those of \citet{Bouwens2021} at $z\sim6$ and 7 and \citet{Harikane2022} at $z\sim6$ (Figure~\ref{fig:uvlf}).
The brightest $z\sim6$ bins contain fewer sources than our Schechter fit predicts.

We fit the Roman counts in bins of \muv and redshift jointly with the fainter HST measurements of \citet{Bouwens2021}, fixing the faint-end slope to their relation between slope and redshift (Table~\ref{tab:uvlf_fits}).
We use all three fields, restricting COSMOS to the COSMOS-Web footprint, where NIRCam morphologies separate galaxies from ultracool dwarfs (Section~\ref{sec:dwarfs}).
Among the 270 candidates in the fit, we expect 7.8 low-redshift interlopers and 3.2 residual dwarfs.

\begin{deluxetable*}{lccccccc}[!t]
\tabletypesize{\footnotesize}
\tablecaption{Fits of the Ultraviolet Luminosity Function \label{tab:uvlf_fits}}
\tablehead{
\colhead{Function} & \colhead{$z$ interval} & \colhead{$N$ ($N_{\mathrm{bin}}$)} & \colhead{$\alpha$ (fixed)} & \colhead{$M^{*}$ (AB mag)} & \colhead{$\log_{10}(\phi^{*}/\mathrm{Mpc}^{-3})$} & \colhead{$\beta$} & \colhead{Cash dev./dof ($p$)}
}
\startdata
\multicolumn{8}{l}{Joint fits of the three core fields ($C \ge 0.20$)} \\
Schechter fit & $5.5 \le z < 6.5$ & 212 (11) & $-1.94$ & $-20.95\pm 0.09$ & $-3.29\pm 0.05$ & \nodata & 41.96/17 \\
 & $6.5 \le z < 7.5$ & 58 (10) & $-2.05$ & $-20.87\pm 0.15$ & $-3.59\pm 0.10$ & \nodata & \nodata \\
\hline
DPL fit & $5.5 \le z < 6.5$ & 212 (11) & $-1.94$ & $-21.38^{+0.11}_{-0.10}$ & $-3.61\pm 0.06$ & $-6.35^{+0.74}_{-1.04}$ & 31.96/16 \\
 & $6.5 \le z < 7.5$ & 58 (10) & $-2.05$ & $-21.18\pm 0.14$ & $-3.90\pm 0.10$ & $-6.35^{+0.74}_{-1.04}$ & \nodata \\
\hline
\multicolumn{8}{l}{Abell~3128, shape fixed to a reference function} \\
Schechter fit & $7.5 \le z < 8.5$ & 5 (5) & $-2.16^{\rm f}$ & $-20.82^{\rm f}$ & $-4.03^{+0.35}_{-0.49}$ & \nodata & 4.69/4 (0.32) \\
 & $8.5 \le z < 9.5$ & 4 (5) & $-2.33^{\rm f}$ & $-21.15^{\rm f}$ & $-4.58^{+0.23}_{-0.26}$ & \nodata & 6.96/4 (0.14) \\
 & $9.5 \le z \le 11$ & 3 (5) & $-2.10^{\rm f}$ & $-20.65^{\rm f}$ & $-4.21^{+0.25}_{-0.29}$ & \nodata & 4.97/4 (0.29) \\
\hline
DPL fit & $7.5 \le z < 8.5$ & 5 (5) & $-2.27^{\rm f}$ & $-20.88^{\rm f}$ & $-4.24^{+0.35}_{-0.49}$ & $-4.45^{\rm f}$ & 4.10/4 (0.39) \\
 & $8.5 \le z < 9.5$ & 4 (5) & $-2.00^{\rm f}$ & $-19.70^{\rm f}$ & $-3.39^{+0.23}_{-0.26}$ & $-3.81^{\rm f}$ & 6.69/4 (0.15) \\
 & $9.5 \le z \le 11$ & 3 (5) & $-2.10^{\rm f}$ & $-20.61^{\rm f}$ & $-4.26^{+0.25}_{-0.29}$ & $-4.60^{\rm f}$ & 5.20/4 (0.27) \\
\enddata
\tablecomments{$N$ is the total number of candidates in the $N_{\mathrm{bin}}$ fitted bins, including bins shown as upper limits.
For the double power law (DPL), $\phi(M)=0.4\ln 10\,\phi^{*}/[10^{0.4(\alpha+1)(M-M^{*})}+10^{0.4(\beta+1)(M-M^{*})}]$.
The joint fits use the bins with $C \ge 0.20$ in the three core fields, and their likelihood also includes the binned densities of \citet{Bouwens2021} fainter than these bins (Appendix~\ref{app:uvlf_fit}).
Their faint-end slopes $\alpha$ are fixed to the relation of \citet{Bouwens2021}, because the fitted bins do not reach far enough below $M^{*}$ to constrain them.
The joint fits give posterior medians and central 68\% intervals including systematic uncertainties (Appendix~\ref{app:uvlf_fit}).
We interpolate the parameters linearly between $z=6$ and 7 and fit a common DPL slope $\beta$ with a uniform prior from $-10$ to $-3$.
The Cash deviance \citep{Cash1979} includes only Roman counts at both redshifts.
We evaluate it at the joint Roman and HST maximum-likelihood fit with fixed backgrounds and no other Roman systematics.
Because that fit also uses the HST densities, we omit $p$ values for these fits.
For Abell~3128 alone, superscript f marks parameters fixed to \citet{Harikane2025} at $z\sim8$ and 10, and to \citet{Bouwens2021} (Schechter, $J$-band dropouts) and \citet{Donnan2024} (DPL) at $z\sim9$.
We give maximum-likelihood normalizations with 68\% profile-likelihood intervals.
The degrees of freedom and $p$ values for these constrained fits are nominal.}
\end{deluxetable*}

We predict the counts in each bin from the fraction of injected galaxies recovered there, including scatter in magnitude and redshift (Appendix~\ref{app:uvlf_fit}).
For each bin we estimate the density as $(N_i-B_i)/(V_i\,\Delta\muv)$, where $N_i$ is the count, $B_i$ the expected contamination, and $V_i$ the model-dependent effective volume.
In panels~(a) and (b), we show an upper limit if the lower error bar reaches zero, even for an occupied bin.
The likelihood uses the counts themselves.

At $\muv=-22$, the Schechter fits give $\log_{10}[\phi/(\mathrm{Mpc}^{-3}\,\mathrm{mag}^{-1})]=-4.86^{+0.07}_{-0.08}$ at $z\sim6$ and $-5.34^{+0.13}_{-0.15}$ at $z\sim7$.
The fitted $M^{*}$ values are 0.08 and 0.20~mag fainter than those of \citet{Bouwens2021}, respectively.
A double power law (DPL) with a common bright-end slope at both redshifts adds one parameter.
At the joint posterior modes it lowers the sum of the Roman Cash deviance and the HST $\chi^2$ by 3.84 relative to the Schechter fit.

At $z\sim6$, the fitted bins entirely brighter than $\muv=-22$ contain 4 candidates, compared with 13.7 expected for the Schechter fit and 9.2 for the DPL, including contaminants.
The posterior predictive probabilities of finding at most 4 candidates are 0.006 and 0.077, respectively.
In Abell~3128 and EDF-N, the point-source cut at 24.8~mag can also remove compact galaxies and AGNs.
Retaining bright unresolved sources that pass the dwarf-template test raises the count to 10 and the corresponding probability for the refitted Schechter function to 0.039.
For comparison, AGNs contribute at most 1.3\% to the luminosity function of \citet{Harikane2022} at $\muv=-22.25$.
The deficit at $z\sim6$ thus holds for the Schechter fit and weakens for the DPL or when the bright unresolved sources are retained.

At $z\sim7$, the fitted bins entirely brighter than $\muv=-22$ contain 4 candidates, compared with 7.2 expected for the Schechter fit and 5.1 for the DPL.
The effective volume of the brightest COSMOS bin depends on a few faint injected galaxies that appear much brighter after blending.
Fitting a DPL, adopting JWST galaxy sizes, or omitting Abell~3128 each shifts $\log_{10}\phi$ at $\muv=-22$ by more than the posterior standard deviation (0.14~dex).
We therefore find no clear evidence for a deficit of luminous galaxies at $z\sim7$.

\subsection{Abell~3128 at $z \sim 8$--10} \label{sec:uvlf_highz}

Only Abell~3128 has the F106 imaging required for our selection at $z\ge7.5$.
In each redshift interval we fit the counts in all 5 bins brighter than $\muv=-20.5$, including those plotted as upper limits (Figure~\ref{fig:uvlf}(c)--(e)).
We require at least 10 recovered injections per bin.
This excludes 1 candidate at $z\sim9$ and 2 at $z\sim10$ from these panels and fits. They remain in Table~\ref{tab:highz}.

We fix the shapes of the Schechter function and the DPL to the literature fits in Table~\ref{tab:uvlf_fits} and fit only the normalization $\phi^{*}$ of each.
The Poisson likelihood accounts for scatter between bins, interlopers, cosmic variance, and the finite number of injections (Appendix~\ref{app:uvlf_fit}).
At $z\sim8$, 9, and 10, the ratios of the fitted to the reference DPL normalizations are $0.7^{+0.9}_{-0.5}$, $1.6^{+1.1}_{-0.7}$, and $1.7^{+1.3}_{-0.8}$, respectively.
All three 68\% intervals include unity for our fiducial galaxy sizes.
At $z\sim9$ and 10 the lower bounds exceed unity if we increase the assumed galaxy sizes or adopt the size distribution measured with JWST.
A fit to the total count in each redshift interval is, however, consistent with no galaxies at $z\sim8$ and 9 (Appendix~\ref{app:uvlf_fit}).
The Schechter and DPL deviances differ by at most 0.6.

At $z\sim8$, we expect 4.9 interlopers among 5 candidates.
The only density measurement in panel~(c) comes from a single candidate at $-22.5\le\muv<-22$.
No simulated interloper falls in this bin.
The fainter bins, where the reference function predicts most of the galaxies, show no excess over the expected contamination.
They therefore favor a lower normalization than the single bright point suggests.

At $z\sim9$, the simulations place all 3.4 expected interlopers in the three brightest bins, which are empty, and none in the two occupied bins.
If this expectation is correct, the probability of finding no interlopers in these bins is 3.4\%.
Because the simulated interlopers fall only in empty bins, their abundance does not affect the fitted $\phi^{*}$.

At $z\sim10$, no simulated interloper meets the parent sample criteria of Section~\ref{sec:highz}.
We constrain the contamination using the 84\% upper limit of 1.3 interlopers.
The two candidates at $-22\le\muv<-21.5$ give $\phi=(4.3^{+5.7}_{-2.8})\times10^{-6}$~Mpc$^{-3}$~mag$^{-1}$.
This density is consistent within the uncertainties with the measured densities of \citet{Harikane2025} and \citet{Castellano2023} near this magnitude. It is 6.9 times that of the reference DPL of \citet{Harikane2025}.
\citet{Kokorev2026} measure A3128-z10b fainter in F158 than we do (Section~\ref{sec:cross_catalog}). A change of only 0.05~mag would leave one candidate in this bin, and the reference DPL predicts at least one with a probability of 25\%, compared with 3.45\% for at least two.
One candidate at $-21\le\muv<-20.5$ gives $\phi=(1.5^{+3.5}_{-1.2})\times10^{-5}$~Mpc$^{-3}$~mag$^{-1}$ at a completeness of 0.04.

The reference DPL predicts 0.29 galaxies in the bin containing both candidate analogs, with a 3.45\% probability of finding at least two.
Over all 5 bins it predicts 1.80 galaxies, with a 26.89\% probability of finding at least 3.
The excess in the bright bin thus does not extend to the total count.
Both counts include the same two candidates as the cumulative comparison in Section~\ref{sec:z10_abundance}.

\subsection{Blending at Ground-Based Seeing} \label{sec:blending}

To test how ground-based seeing affects the bright end, we convolved the Roman mosaics to $0.8''$ and $0.5''$, scaled aperture fluxes to total fluxes, and repeated the dropout selection.
At $0.8''$, 7 of 10 sources brighter than $\muv=-22$ had no counterpart that bright at Roman resolution, compared with 5 of 8 at $0.5''$.
Requiring the brightest counterpart to lie at least $1\sigma$ below the luminosity threshold reduced these counts to 6 of 10 and 4 of 8, respectively.
These counts are upper bounds on the effect of blending, because even galaxies with no neighbor within $2''$ brightened by a median of 0.07~mag at $0.8''$.
Conversely, 12.3\% of the original dropouts failed the selection at $0.8''$ because neighboring optical light entered the larger aperture.

Even at Roman resolution, separate S\'ersic fits to the two galaxies in the $0.35''$ EDF-N pair gave $\muv\simeq-22$ for each.
A simultaneous fit gave $\muv=-21.21$ and $-20.76$, with an F146 flux ratio of 0.63 (Table~\ref{tab:systems}).
We therefore use simultaneously fitted member magnitudes in bins brighter than $\muv=-21.5$ (Appendix~\ref{app:systems}).
HST and JWST imaging of ground-selected dropouts likewise showed that resolving multiple components steepens the bright end at $z\sim7$ \citep{Bowler2017,Harikane2025}.
\needspace{8\baselineskip}

\section{Companions and Clustering of Luminous Galaxies} \label{sec:companions}

At $5.5\le z<7.5$, Roman resolves companions a few kiloparsecs apart and maps the surrounding galaxy distribution over tens of megaparsecs.
We ask whether galaxies that remain luminous after deblending have more close companions and whether pair separations vary with environment.

\subsection{Close Companions and the Simulations} \label{sec:halo_sims} \label{sec:neighbor_method}

\begin{figure*}[!t]
\centering
\includegraphics[width=\textwidth]{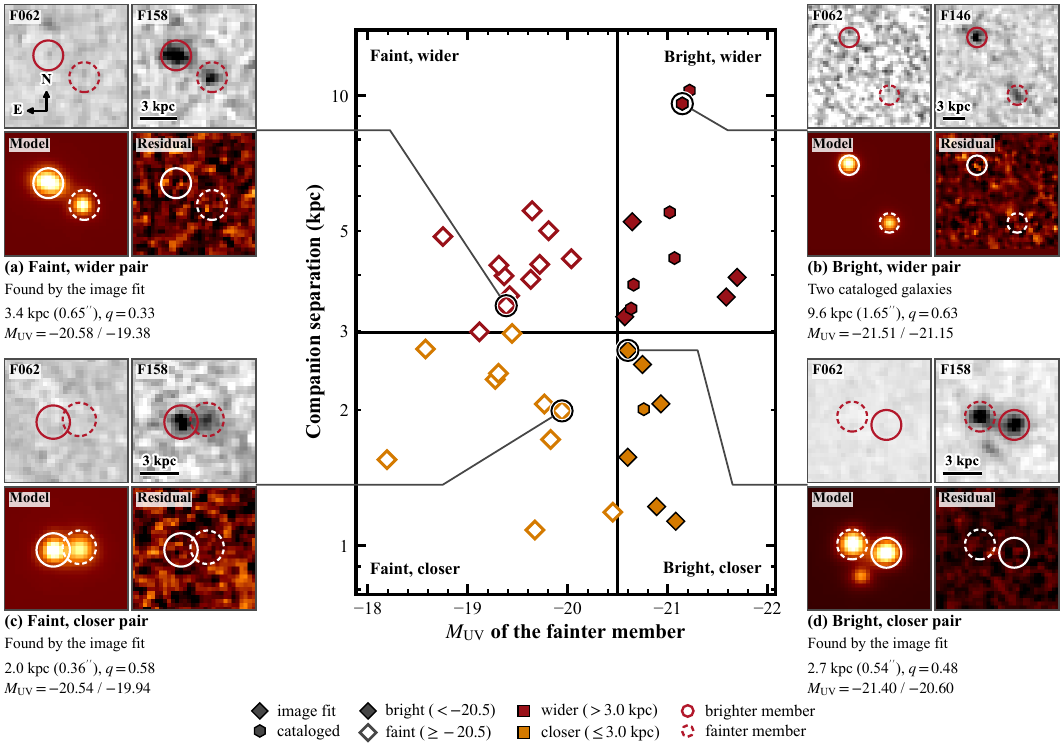}
\caption{Projected separation versus \muv of the fainter member for pairs in all three fields.
The vertical line divides bright pairs ($\muv<-20.5$, filled symbols) from faint pairs (open symbols), and the horizontal line, at the median separation of the deep-field pairs with luminous primaries (3.0~kpc), divides wider pairs (red) from closer pairs (orange).
Diamonds mark pairs identified by image fitting and hexagons mark cataloged pairs.
The four circled pairs, (a)--(d), are one example from each quadrant. For each, the side panels show the F062 image, the detection-band image (F158 in Abell~3128, F146 in EDF-N), the fitted PSF-convolved model, and the residual, with north up, east left, and 3~kpc bars.
Solid and dashed circles mark the brighter and fainter members in the UV, respectively.
Labels give the two classes, the detection method, the separation, the detection-band flux ratio $q$ (fainter over brighter), and the \muv of both members.
In (d) the third, fainter source is fitted as a neighbor and is not counted as a member.}
\label{fig:gallery}
\end{figure*}

\begin{figure}[!t]
\centering
\includegraphics[width=\columnwidth]{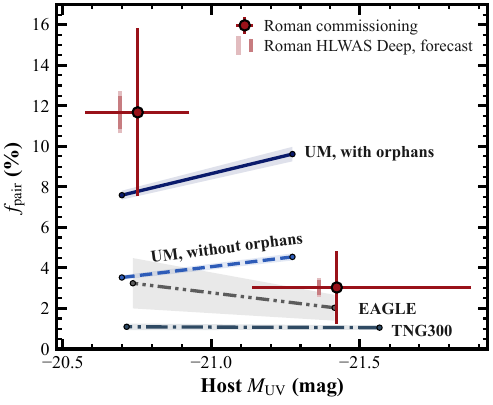}
\caption{Corrected fraction of hosts with a companion at 2.2--5.6~kpc, three fields pooled, in two host luminosity bins, $-21.0\le\muv<-20.5$ (140 hosts) and $\muv<-21.0$ (214 hosts).
Circles sit at the median host \muv of each bin. Horizontal bars span the 16th--84th percentiles of host \muv, and vertical bars show total $1\sigma$ uncertainties.
Narrow bars just to the left of the circles show the forecast $1\sigma$ errors for HLWAS Deep, centered vertically on the measured fractions. The full length uses host counts scaled from the deep fields and the darker segment uses the forecast model.
Lines show the simulations in the same two bins, drawn between the median \muv of each simulation's own hosts (dots), with jackknife errors shaded. UM denotes UniverseMachine, shown with and without orphan galaxies.}
\label{fig:fsep_threshold}
\end{figure}

We search for companions within $2''$ (11.4~kpc at $z=6$) down to a detection-band flux ratio $q=0.20$, where $q$ is the smaller flux divided by the larger.
For pairs of cataloged galaxies we fit both members simultaneously.
We also search for companions at $0.20''$--$1.00''$ by fitting each source with one and two PSF-convolved components.
We require an improvement of at least 10 in the Bayesian information criterion \citep{Schwarz1978} and confirmation in individual exposures at different detector positions or, if the exposure test is inconclusive, in a second band.
We fit other neighbors simultaneously, including the third source in Figure~\ref{fig:gallery}(d).

We assign each pair the redshift of the member brighter in the UV (the primary).
We call a pair bright if both members have $\muv<-20.5$ and faint otherwise.
We classify galaxies without a detected companion as single.
Across the three fields we find 17 bright and 21 faint pairs, counting the triplet as one bright pair (Figure~\ref{fig:gallery}).
This census includes cataloged pairs with discrepant photometric redshifts (Appendix~\ref{app:systems}).

For comparison with simulations, we measure the fraction \fpair of galaxies with a companion at 2.2--5.6~kpc ($0.4''$--$1.0''$ at $z=6$), which Roman resolves at all redshifts of the sample.
Each eligible cataloged galaxy counts once as a host, so both members of a cataloged pair can contribute.
Cataloged partners must have compatible photometric redshifts and at least 20\% of the host flux.
Of 354 hosts brighter than $\muv=-20.5$, 20 have a detected companion in this range.

We fit a common pair fraction across the three fields, correcting for chance projections and the recovery of injected pairs by both methods (Appendix~\ref{app:companion_tests}).
To distinguish companions from star-forming clumps, we degraded JWST COSMOS-Web images to Roman resolution and depth.
We estimate that $(92.2 \pm 5.9)\%$ of the excess components found by image fitting are separate galaxies.
The corrected fraction is $\fpair=(6.25 \pm 1.99)\%$ assuming point-like companions and $(10.5 \pm 3.3)\%$ assuming extended companions.

We find no evidence for an increase in \fpair toward brighter hosts (Figure~\ref{fig:fsep_threshold}).
For $-21\le\muv<-20.5$, 13 of 140 hosts have a detected companion, giving $\fpair=(11.68 \pm 4.14)\%$ assuming point-like companions.
For $\muv<-21$, the corresponding count is 7 of 214 and $\fpair=(3.03 \pm 1.79)\%$.
The difference, bright minus faint, is $-8.64 \pm 4.44$ percentage points (1.95$\sigma$).
Counting only the brighter member of each pair as a host gives $-5.86 \pm 4.31$ percentage points.
Combining the alternative host selections, chance-projection estimates, and completeness models changes the difference to $-2.3 \pm 4.0$ percentage points.

In the deep fields, members of bright pairs and single galaxies also have similar UV luminosities and slopes.
The 29 bright-pair members have median $\muv=-20.93$, compared with $-21.04$ for single galaxies ($p=0.3223$).
The 11 cataloged members with measured UV slopes have median $\buv=-2.05$, compared with $-2.00$ for single galaxies matched in luminosity, depth, and redshift ($p=0.5738$).

The simulations predict similar galaxy biases (6.5--8.0) but a wide range of pair fractions (Appendix~\ref{app:simulations}).
In UniverseMachine, retaining satellites after their dark matter subhalos become unresolved (orphan galaxies) leaves the bias nearly unchanged (7.16 to 7.19) but raises \fpair from 3.91\% to 8.31\%.
Our estimate for point-like companions lies between these predictions and that for extended companions lies above both.
The model with orphans predicts a bright-minus-faint difference of $+2.03 \pm 0.42$ percentage points, compared with our $-8.64 \pm 4.44$.

\subsection{Clustering} \label{sec:neighbor_function}

\begin{figure*}[!t]
\centering
\includegraphics[width=\textwidth]{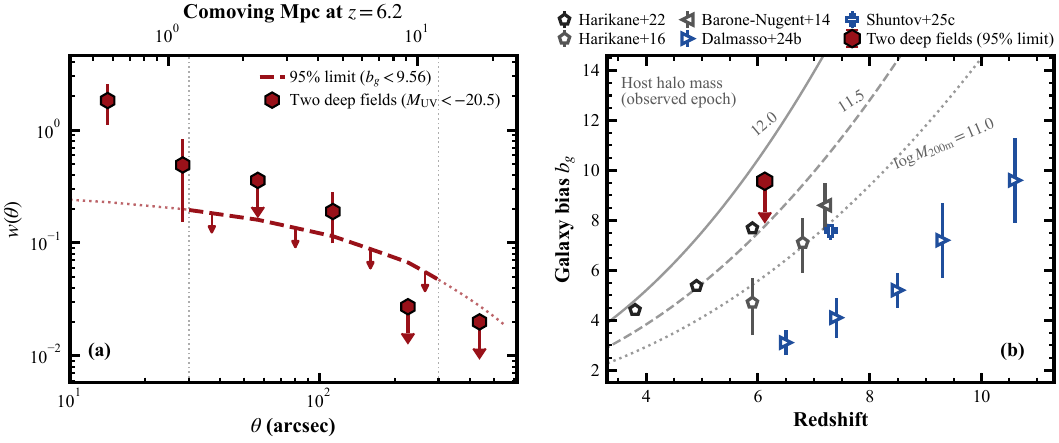}
\caption{Angular clustering and the upper limit on galaxy bias.
(a)~Angular autocorrelation $w(\theta)$ of the 306 galaxies with $\muv<-20.5$ at $5.5\le z<7.5$ in the two deep fields.
Errors combine the jackknife uncertainties and the scatter among random catalog weightings.
Bins with $w(\theta)<0$ are shown as $2\sigma$ upper limits.
The dashed curve with downward arrows shows the Limber model at the 95\% upper limit on the bias, including the integral constraint, over the fitted range bracketed by the vertical dotted lines. The thin dotted curve extends the model outside this range.
(b)~Galaxy bias versus redshift, with our upper limit (arrow) and measurements from the literature that use different luminosity cuts and tracers \citep{Harikane2016,Harikane2022,BaroneNugent2014,Dalmasso2024b,Shuntov2025}.
Gray curves show the bias of halos of fixed mass, labeled by $\log_{10}(M_{200\mathrm{m}}/\msun)$, from \citet{Tinker2010} with the transfer function of \citet{Eisenstein1998}.}
\label{fig:clustering}
\end{figure*}

We measure the angular autocorrelation of 306 galaxies with $\muv<-20.5$ in Abell~3128 and EDF-N (Figure~\ref{fig:clustering}).
Fitting the projected Planck~2018 linear matter correlation function over $30''$--$300''$ gives an amplitude $A=-4.4 \pm 43.8$, consistent with zero.
In the linear bias model $A=b_g^2$.
Including field-to-field variance gives a 95\% upper limit of $\bg<9.56$ (Appendix~\ref{app:clustering}).
Extrapolating the halo bias relation of \citet{Tinker2010} to $z=6.12$ gives a corresponding characteristic halo mass limit of $\log_{10}(M_{200\mathrm{m}}/\msun)<11.86$.
All simulations in Section~\ref{sec:halo_sims} predict biases below this limit.

\subsection{Close Pairs near Galaxy Density Peaks} \label{sec:environment}

\begin{figure*}[!t]
\centering
\includegraphics[width=\textwidth]{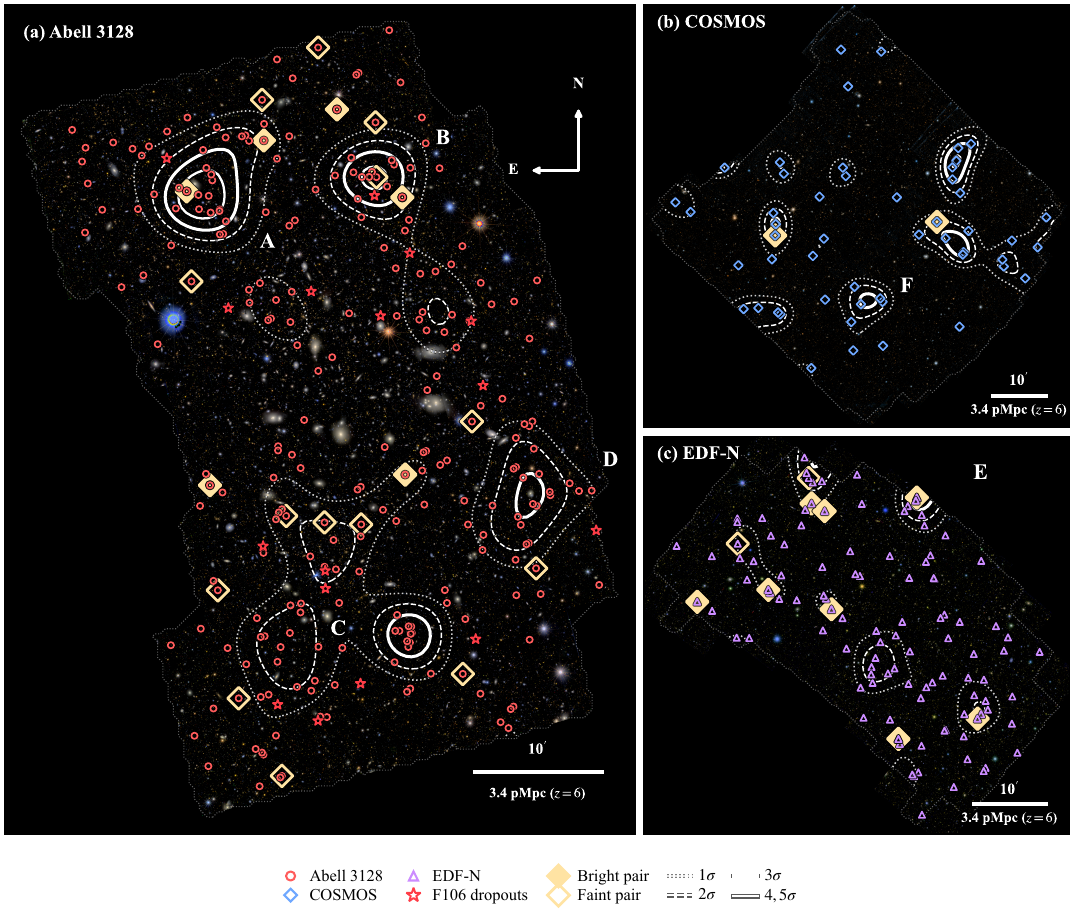}
\caption{Projected density of the 405 core galaxies at $5.5\le z<7.5$ over Roman color images of (a)~Abell~3128, (b)~COSMOS, and (c)~EDF-N.
Contours show the local significance of the density excess after Gaussian smoothing ($\sigma=2.5'$), counting each pair once.
Letters mark the peaks in Table~\ref{tab:peaks}.
Filled and open diamonds mark bright and faint pairs, respectively.
Red stars mark F106 dropouts ($z\gtrsim7.5$), which do not enter the density calculation.
Red, green, and blue are F158, F106, and F062 in (a) and F184, F146, and F062 in (c). In (b) red and blue are F158 and F062 and green is their mean.}
\label{fig:overdensities}
\end{figure*}

\begin{figure*}[!t]
\centering
\includegraphics[width=0.86\textwidth]{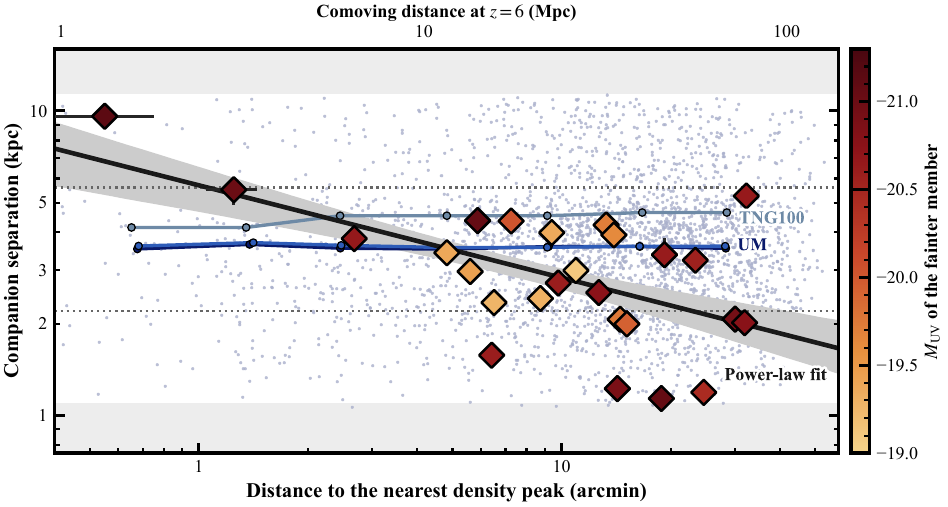}
\caption{Projected pair separation versus distance to the nearest density peak for 26 deep-field pairs with $\muv<-20.5$ for the primary.
Diamond color gives the fainter member's \muv.
Vertical bars reflect the 68\% photometric redshift intervals and horizontal bars span one map grid step.
The black line and gray band show the power-law fit and its 68\% interval.
Dotted lines mark the 2.2--5.6~kpc range used for \fpair.
Dark and light blue curves show the median separations in UniverseMachine (UM) and TNG100 after applying our $0.2''$--$2''$ Roman detection model, and faint dots show a random sample of selection-matched UniverseMachine pairs. Light gray bands mark separations outside the $0.2''$--$2''$ search range.}
\label{fig:zones}
\end{figure*}

\begin{figure*}[!t]
\centering
\includegraphics[width=0.86\textwidth]{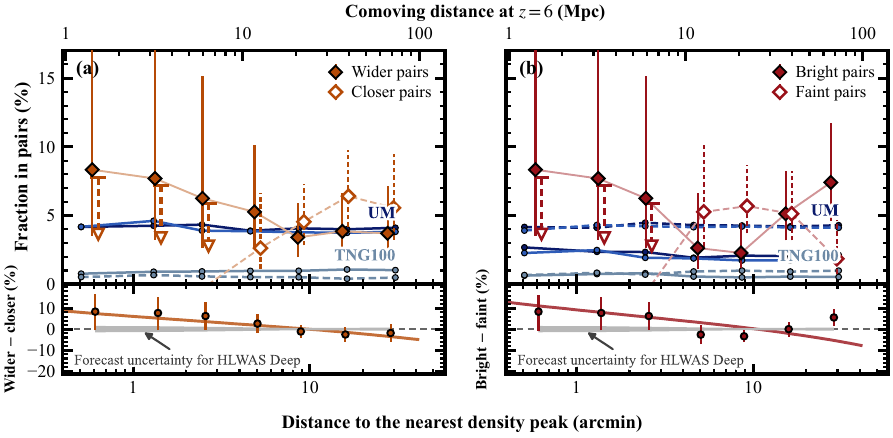}
\caption{Fraction of deep-field systems in each pair class versus distance to the nearest density peak, counting each single galaxy or pair once.
We divide pairs by (a)~separation at 3.0~kpc and (b)~the fainter member's magnitude at $\muv=-20.5$.
Filled diamonds show wider or bright pairs and open diamonds closer or faint pairs. We offset them slightly to the left and right of the same bin median, respectively. Vertical bars show 68\% intervals.
Thin light lines join the bins of each class, solid for the filled and dashed for the open class, and drop to zero in bins without pairs of that class.
In such bins a short horizontal bar with a dashed shaft and an open arrowhead marks the upper limit.
Dark and light blue curves with dots show UniverseMachine (UM) and TNG100 after our selection, solid for wider or bright pairs and dashed for closer or faint pairs.
In (a) most closer pairs fall below the resolution of UniverseMachine, so only TNG100 is shown for this class.
Lower panels show differences in percentage points between classes (wider minus closer, bright minus faint) in bins (points with 68\% intervals) and from unbinned logistic fits (colored curves), with the forecast $1\sigma$ uncertainty for HLWAS Deep around zero (gray bands).}
\label{fig:pair_frac_peak}
\end{figure*}

\begin{deluxetable*}{llccccccclc}[!t]
\tabletypesize{\scriptsize}
\setlength{\tabcolsep}{3.5pt}
\tablecaption{Density Peaks Above $3\sigma$ Across the Three Core Fields ($5.5 \le z < 7.5$) \label{tab:peaks}}
\tablehead{
\colhead{Peak} & \colhead{Field} & \colhead{R.A.} & \colhead{Decl.} & \colhead{$z_{\mathrm{med}}$ (IQR)} & \colhead{$N_{2.5'}$} & \colhead{$\delta_{2.5'}$} & \colhead{$\sigma$} & \colhead{$p_{\mathrm{global}}$} & \colhead{Resident pair} & \colhead{$\sigma_{\mathrm{coll}} / \sigma_{\mathrm{rem}}$ ($p_{\mathrm{rem}}$)} \\
\colhead{} & \colhead{} & \colhead{(deg)} & \colhead{(deg)} & \colhead{} & \colhead{} & \colhead{} & \colhead{} & \colhead{} & \colhead{} & \colhead{}
}
\startdata
A & Abell~3128 & 52.9497 & $-52.3178$ & 6.20 (0.54) & 12 & 1.46 & 4.85 & 0.0375 & Pair J033155.6$-$521838\tablenotemark{a} & 4.85 / 4.26 (0.11) \\
B & Abell~3128 & 52.5876 & $-52.2911$ & 5.97 (0.80) & 10 & 1.32 & 4.26 & 0.1120 & \nodata & 4.26 / 3.91 (0.21) \\
C & Abell~3128 & 52.5108 & $-52.8778$ & 6.39 (0.61) & 11 & 1.15 & 3.89 & 0.2210 & \nodata & 3.89 / 3.89 \\
D & Abell~3128 & 52.2585 & $-52.6978$ & 6.35 (0.74) & 10 & 0.96 & 3.22 & 0.5815 & \nodata & 3.22 / 3.22 \\
E & EDF-N & 267.7465 & $+64.9625$ & 5.77 (0.13) & 4 & 2.23 & 3.60 & 0.4005 & Pair J175104.3+645738 & 3.60 / 2.41 (0.97) \\
F & COSMOS & 149.9501 & $+2.1890$ & 5.99 (0.06) & 3 & 3.11 & 3.72 & 0.8535 & \nodata & 3.72 / 3.72 \\
\enddata
\tablenotetext{a}{Fails the redshift-compatibility criterion (Table~\ref{tab:systems}, note a).}
\tablecomments{The listed coordinates are the peak positions on the map that counts each pair once. We recenter the peaks for the removal test in the last column. $N_{2.5'}$ and $z_{\mathrm{med}}$ (interquartile range) give the count and median redshift within $2.5'$ of each peak.
The smoothed overdensity $\delta_{2.5'}$ and its local significance $\sigma$ count each pair once.
$p_{\mathrm{global}}$ is the probability of finding a peak at least this high anywhere in an unclustered realization of the field (Appendix~\ref{app:environment}).
The last column gives the recentered significance with every pair in the field collapsed to one galaxy ($\sigma_{\mathrm{coll}}$) and with the resident system removed ($\sigma_{\mathrm{rem}}$), with the recalibrated field-wide probability of the latter in parentheses. At Peak~B only the triplet is removed.}
\end{deluxetable*}

We mapped the projected density of the 405 galaxies at $5.5\le z<7.5$ in all three fields (Figure~\ref{fig:overdensities}).
We counted each pair once to limit its contribution to the local density.
Six peaks exceed the local $3\sigma$ threshold and contain at least three galaxies in a $\Delta z=0.5$ slice (Table~\ref{tab:peaks}).
Peak~A is the strongest, with $p_{\mathrm{global}}=0.0375$ for the full Abell~3128 field.

Wider pairs tend to lie closer to density peaks (Figure~\ref{fig:zones}).
To cover the full range of separations, this test uses all 26 pairs in the two deep fields with a primary brighter than $\muv=-20.5$, which span 1.1--9.6~kpc.
We leave out COSMOS, whose shallower imaging recovers fewer companions and whose sample relies on external photometric redshifts. Adding its three pairs keeps the sign of the trend but does not strengthen it.
The fitted slope of log separation against log distance to the nearest peak is $-0.30\pm0.09$.
The Spearman coefficient is $\rho=-0.44$ ($p=0.051$ for permutations within each field).
Requiring compatible redshifts leaves 24 pairs and changes the coefficient to $-0.41$ ($p=0.08$).

Omitting the widest pair, near Peak~E, weakens the evidence for this trend ($p=0.25$).
Removing it from the density map also brings Peak~E below $3\sigma$ (Table~\ref{tab:peaks}).
Cataloged pairs tend to be wider and closer to peaks than pairs identified by image fitting.
Permuting within each field and detection method gives $p=0.20$.
We find no trend among the 17 pairs at 2.2--5.6~kpc.

Figure~\ref{fig:pair_frac_peak} shows how often galaxies near peaks belong to each pair class.
Here we count each pair once. The sample comprises 299 single galaxies and pair primaries brighter than $\muv=-20.5$ in the two deep fields.
Splitting the pairs at their median separation of 3.0~kpc, we find 4 of 13 wider pairs and 0 of 13 closer pairs within $5'$ of a peak (Fisher's exact test, $p=0.10$).
In unbinned logistic fits the fraction in wider pairs falls with distance while the fraction in closer pairs rises.
The slopes in log odds differ by $-1.66\pm0.92$ per decade in distance (wider minus closer).
The fraction in bright pairs also falls relative to that in faint pairs, with slopes that differ by $-2.33\pm1.11$ per decade.

In UniverseMachine, the median projected separation varies little with peak distance after applying the Roman detection model.
In samples of 26 simulated pairs, 0.9\% of the slopes are at least as negative as observed.
Reducing recovery near peaks to account for crowding raises this fraction to 1.2\% (Appendix~\ref{app:environment}).
Although we expect only 0.057 chance cataloged pairs at separations from 3~kpc to $2''$ within $5'$ of a peak, galaxies in the same overdensity can still align along the line of sight.

\section{Discussion} \label{sec:discussion}

We first discuss the bright end of the luminosity function from $z \sim 6$ to the two GN-z11 analogs at $z \sim 10$, then what the companions and environment of the luminous galaxies at $z \sim 6$ add, and close with what Roman's wide surveys will measure.

\subsection{The Bright End from $z \sim 6$ to $z \sim 10$} \label{sec:disc_abundance}

At $z \sim 6$ and 7, our joint fits to the Roman counts and fainter HST data broadly agree with earlier work near $\muv = -22$ (Section~\ref{sec:uvlf}).
The brightest $z \sim 6$ cells contain fewer sources than our Schechter fit predicts.
The discrepancy weakens if we fit a DPL or repeat the Schechter fit with the bright unresolved sources that pass the dwarf-template test.

At $z \sim 10$, the predicted abundance of galaxies as luminous as GN-z11 depends strongly on the assumed bright-end shape.
The Schechter and DPL fits of \citet{Whitler2025} to their JADES sample predict 0.25 and 1.77 galaxies, respectively, under our Abell~3128 selection (Section~\ref{sec:z10_abundance}).

\begin{figure*}[!t]
\centering
\includegraphics[width=0.94\textwidth]{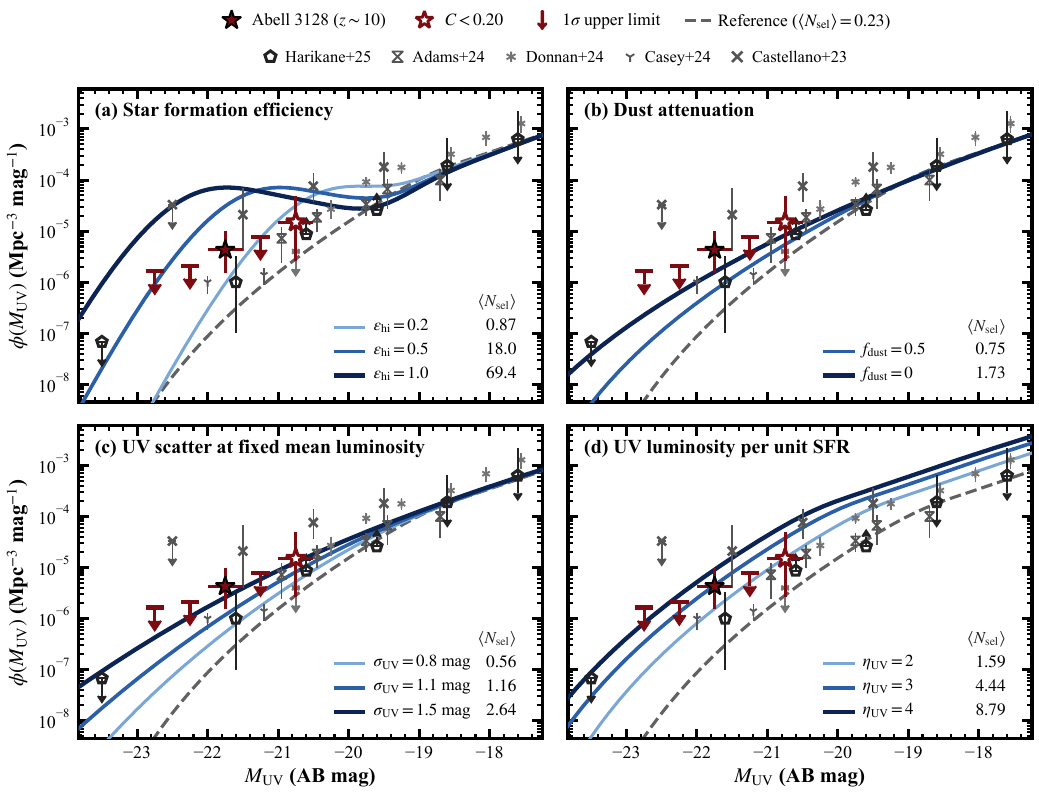}
\caption{Illustrative UV luminosity functions at $z=10$.
Each panel varies one property of the reference model (gray dashed curve).
(a) Star formation efficiency of a second population whose fraction increases with halo mass.
(b) Attenuation relative to the reference value in magnitudes.
(c) Scatter in UV magnitude at fixed mean luminosity and halo mass.
(d) UV luminosity per unit star formation rate relative to the reference value.
For each model, $\langle N_{\rm sel}\rangle$ includes redshift evolution and selection in Abell~3128 at $9.5\leq\zphot\leq11$ and reconstructed $\muv\leq-21.5$ (Section~\ref{sec:z10_abundance}).
Symbols follow Figure~\ref{fig:uvlf}(e).
The filled star contains both candidates, the open star lies outside the count selection, and red arrows give $1\sigma$ upper limits.
Section~S3 of the supplement gives the model prescriptions.}
\label{fig:zTenScenarios}
\end{figure*}

To explore what sets this abundance, we varied one property at a time in an illustrative halo model (Figure~\ref{fig:zTenScenarios}).
We calibrated the relation between star formation efficiency and halo mass to the $z=6$ UV luminosity function of \citet{Bouwens2021}.
Keeping this relation fixed with redshift gives 0.23 galaxies under the same selection.

In panel~(a), a second population whose fraction rises with halo mass produces a peak that shifts to brighter magnitudes as its star formation efficiency increases.
Without dust attenuation, we expect 1.73 galaxies.
Increasing the scatter in UV magnitude from $0.4$ to $1.5$~mag at fixed mean luminosity and halo mass broadens the bright end and raises the expected count to 2.64.
Doubling the UV luminosity per unit star formation rate shifts the entire luminosity function to brighter magnitudes and gives 1.59 galaxies.

For comparison, we applied our selection to the luminosity functions of \citet{Li2024} for feedback-free starbursts.
At $\epsilon_{\rm max}=0.2$, we expect 1.18 galaxies for their shell model, 3.81 for their disk model, and 11.4 without attenuation.

If both candidates are confirmed, several models could account for their abundance.
Wider Roman surveys can test these models by measuring the shape of the bright end (Section~\ref{sec:disc_lessons}).

Our G150 spectra cannot rule out dusty foreground galaxies with strong emission lines (Section~\ref{sec:grism}).
Deeper near-infrared spectra with JWST could establish the candidates' redshifts and test for signatures of black hole accretion like those reported for GN-z11 \citep{Maiolino2024}.

\subsection{Probing the Origin of High UV Luminosities at $z \sim 6$} \label{sec:disc_luminosity} \label{sec:disc_survival}

At fixed halo mass, increasing either the mean UV luminosity or its scatter can raise the abundance of luminous galaxies (Section~\ref{sec:disc_abundance}).
Clustering offers a way to distinguish these possibilities \citep{Munoz2023, Sun2025}.
We examine this connection at $z \sim 6$, where our sample also allows us to study close companions and their environments.
Because the halo mass threshold for feedback-free starbursts changes rapidly with redshift \citep{Dekel2023, Li2024}, we do not extrapolate these measurements directly to $z \sim 10$.

Bursts of star formation can bring galaxies in more abundant lower-mass halos into a UV-selected sample, lowering the bias at fixed luminosity \citep{Munoz2023, Sun2025}.
Our 95\% upper limit $\bg < 9.56$ allows both the smooth and bursty star formation models of \citet{Sun2025} (Section~\ref{sec:neighbor_function}).
For HLWAS Deep, we forecast a 1.3--2.9$\sigma$ separation between their bias predictions when combining both luminosity bins (Appendix~\ref{app:forecast}).

If mergers commonly drive high UV luminosities while both galaxies are resolved, brighter galaxies should more often have close companions.
We find no such increase at 2.2--5.6~kpc (Section~\ref{sec:halo_sims}).
The difference in pair fraction, bright minus faint, changes from $-8.64 \pm 4.44$ to $-2.3 \pm 4.0$ percentage points under alternative assumptions about host luminosities, chance projections, and completeness.
We cannot exclude merger-induced bursts that peak after coalescence \citep{Lotz2008}.
For HLWAS Deep, the forecast uncertainty on the difference is 0.70--1.01 percentage points (Appendix~\ref{app:forecast}).

The overall pair fraction also probes satellite survival.
Including orphan galaxies in UniverseMachine raises the predicted pair fraction from 3.91\% to 8.31\% with little change in galaxy bias (Section~\ref{sec:halo_sims}).
Distinguishing these predictions requires better constraints on companion sizes, which affect the completeness correction.

Roman resolves kiloparsec-scale pairs in the same fields in which it maps megaparsec-scale overdensities (Figure~\ref{fig:overdensities}).
Figure~\ref{fig:zones} shows how projected pair separation varies with distance to the nearest density peak.
Figure~\ref{fig:pair_frac_peak} shows how often galaxies at a given distance belong to wider or closer pairs, counting each pair once.

Among the 26 deep-field systems spanning 1.1--9.6~kpc, wider pairs tend to lie nearer to peaks ($p = 0.051$ for permutations within fields).
The cataloged pairs are typically wider and closer to peaks than those identified by fitting the images.
The evidence weakens when we account for the detection method within each field ($p = 0.20$) or omit the widest pair near Peak~E ($p = 0.25$).
We detect no trend among the 17 systems at 2.2--5.6~kpc (Section~\ref{sec:environment}).
HLWAS Deep could test the relation separately for each detection method, while grism redshifts could reduce line-of-sight projection.

\subsection{What Roman's Wide Surveys Can Measure\label{sec:disc_lessons}}

The 12 luminosity functions in Section~\ref{sec:z10_abundance} predict 8--290 galaxies as luminous as GN-z11 ($\muv \le -21.5$) at $9.5 \le z \le 11$ over the 19.2~deg$^2$ of HLWAS Deep \citep{RDoxHLWAS2026}, before selection losses.
For illustration, applying the Abell~3128 F106-dropout completeness measured in the candidates' magnitude bin to all these galaxies gives 2.5--87 expected detections.
Neither the Deep nor the Medium tier includes F062, which we used to reject foreground sources in Abell~3128 (Equation~\ref{eq:a3128_diag}).
The 2{,}283~deg$^2$ Medium tier also lacks F146 and F213.
With the selection function calibrated by source injections for each tier, counts in bins of UV magnitude could test the different bright-end shapes in Section~\ref{sec:disc_abundance}.

At $z \sim 6$--7, HLWAS Medium could extend the companion search to rare, luminous hosts with the aid of optical imaging for dropout selection.
A companion with $q = 0.20$ reaches the nominal F158 point-source limit of this tier throughout our redshift interval only for hosts brighter than $\muv \approx -22.4$.

For the host selection of Section~\ref{sec:halo_sims} ($\muv < -20.5$), we expect 9{,}996--43{,}380 galaxies in HLWAS Deep, compared with 354 in our three commissioning fields.
The lower estimate scales the surface density in our two deep fields by area, and the upper estimate comes from a separate model (Appendix~\ref{app:forecast}).
The larger sample would allow us to test whether the separations of kiloparsec-scale pairs vary with distance to megaparsec-scale density peaks at fixed host UV luminosity.
\needspace{6\baselineskip}

\section{Summary} \label{sec:summary}
We selected 561 Lyman-break galaxy candidates at $z = 4.8$--10.2 from 1.156~deg$^2$ of Roman commissioning imaging in Abell~3128, EDF-N, and COSMOS.
The catalog is available on Zenodo (\href{https://doi.org/10.5281/zenodo.25297675}{doi:10.5281/zenodo.25297675}, Appendix~\ref{app:catalogue}).

\begin{enumerate}[leftmargin=*, itemsep=2pt, topsep=3pt]
\item \textit{Science validation and the UV luminosity function.}
We checked photometric zero points across a flat-field update, measured noise in empty apertures, and inspected individual exposures for hot pixels.
At $z \sim 6$--7, our ultracool dwarf cuts rejected 85\%--90\% of the dropouts brighter than $\muv = -22$ in the two deep fields (Section~\ref{sec:dwarfs}).
Our joint Roman and HST fits at these redshifts broadly agree with earlier measurements near this magnitude.
The brightest $z \sim 6$ bins contain fewer sources than our Schechter fit predicts (Section~\ref{sec:uvlf}).
In our $0.8''$ seeing experiment, blending and changes in flux recovery moved galaxies across the luminosity threshold (Section~\ref{sec:blending}).

\item \textit{Two candidate GN-z11 analogs at $z \sim 10$.}
Only Abell~3128 has the filter coverage required for our F106-dropout search.
A3128-z10a ($\zphot = 10.17$, $\muv = -21.63$) and A3128-z10b ($\zphot = 9.96$, $\muv = -21.55$) are both resolved in F158.
The photometry favors high redshifts over standard and moderately reddened foreground templates ($\dchi \ge 7.7$) and ultracool dwarfs ($\dchi_{\mathrm{dwarf}} \ge 15.0$).
Dusty galaxies with strong emission lines near $z = 2.54$ fit nearly as well, and our G150 spectra cannot exclude them (Section~\ref{sec:z10}).
Across luminosity functions from the literature, the expected number of GN-z11 analogs passing our Abell~3128 selection spans 0.057--1.77 (Section~\ref{sec:z10_abundance}).
Even if both candidates are confirmed, their number alone cannot distinguish higher star formation efficiency from greater scatter in UV luminosity at fixed halo mass (Section~\ref{sec:disc_abundance}).

\item \textit{Companions, clustering, and environment at $z \sim 6$.}
For galaxies brighter than $\muv = -20.5$ across all three fields, the corrected pair fraction at 2.2--5.6~kpc is $6.25 \pm 1.99$\% assuming point-like companions.
Using the completeness for extended companions raises this estimate to $10.5 \pm 3.3$\%.
We find no evidence that the pair fraction increases toward brighter hosts (Section~\ref{sec:halo_sims}).
In the two deep fields, clustering gives $\bg < 9.56$ at 95\% confidence (Section~\ref{sec:neighbor_function}).
Among the 26 systems spanning 1.1--9.6~kpc, wider pairs tend to lie closer to projected density peaks.
The trend weakens when we control for the detection method, and we detect no trend at 2.2--5.6~kpc (Section~\ref{sec:environment}).
\end{enumerate}

Before selection losses, the same luminosity functions predict 8--290 galaxies as luminous as GN-z11 in HLWAS Deep at $9.5 \le z \le 11$ (Section~\ref{sec:disc_lessons}).

\section*{Acknowledgments}
This work was supported by JSPS KAKENHI Grant Numbers JP24K17084, JP25H00663, and JP22K21349, and by the JSPS Core-to-Core Program, grant number JPJSCCA20210003.
YL acknowledges the International Leading Research program ``Comprehensive understanding of the formation history of structures in the Universe'' and SUPER-IRNET 1.0 and 2.0.
MO acknowledges support from the World Premier International Research Center Initiative (WPI Initiative), MEXT, Japan, the joint research program of the Institute for Cosmic Ray Research (ICRR), the University of Tokyo, and KAKENHI (25H00674) through JSPS.
YK acknowledges support by KAKENHI (26KJ0960) through JSPS, JSR Fellowship, and FoPM, WINGS Program, the University of Tokyo.
SC gratefully acknowledges support from the Italian Ministry of University and Research (MUR) under the FARE 2020 program CosmicNodes (grant no. R20S99FS3J, CUP H45E21000490001) and from the European Research Council (ERC) Consolidator Grant 864361 (CosmicWeb).

We thank the Nancy Grace Roman Space Telescope mission team, including the engineers who built and commissioned the observatory, the Project Infrastructure Teams (PITs), the Roman Science Operations Center at STScI, and the Roman Science Support Center at IPAC, whose work made these data public so early.
This work is based on public Nancy Grace Roman Space Telescope commissioning observations (PID~1042, PID~1049, PID~1061, and PID~1084) accessed through the Roman Research Nexus (RRN).
This work has made use of the Euclid DR1 data from the \textit{Euclid} mission of the European Space Agency (ESA), 2026, \url{https://doi.org/10.57780/esa-d079c51}.
This work is based in part on observations made with the NASA/ESA/CSA James Webb Space Telescope (COSMOS-Web, GO~1727; GO-5545), obtained from the Mikulski Archive for Space Telescopes at the Space Telescope Science Institute, which is operated by the Association of Universities for Research in Astronomy, Inc., under NASA contract NAS 5-03127 for JWST.
Some of the data products presented herein were retrieved from the Dawn JWST Archive (DJA), an initiative of the Cosmic Dawn Center (DAWN), which is funded by the Danish National Research Foundation under grant DNRF140.
This paper is based in part on data collected at the Subaru Telescope, which is operated by the National Astronomical Observatory of Japan; we are honored and grateful for the opportunity of observing the Universe from Maunakea, which has the cultural, historical, and natural significance in Hawai'i.
This work uses the DESI Legacy Imaging Surveys (DECaLS, BASS, and MzLS), acknowledged in full at \url{https://www.legacysurvey.org/acknowledgment/}.
This work also uses data from Spitzer, WISE and unWISE, Pan-STARRS1, the ESA mission \textit{Gaia}, DESI~DR1, and the NASA/IPAC Infrared Science Archive.

Data analysis used the Multi-wavelength Data Analysis System (MDAS) of the Astronomy Data Center, NAOJ.
Claude (Anthropic), ChatGPT (OpenAI), and Gemini (Google) helped with code and proofreading; the authors checked all code, results, and text and take full responsibility for them, with ChatGPT access provided by the OpenAI ChatGPT for Academic Researchers program and Gemini access provided by the Google program Accelerate Scientific Workflows in Google Antigravity.

\facilities{Roman (WFI), Euclid (VIS, NISP), JWST (NIRCam, NIRSpec), Blanco (DECam), Bok (90Prime), Mayall (Mosaic-3), Subaru (HSC), Spitzer (IRAC), Pan-STARRS1, WISE, Gaia}

\software{\texttt{EAZY-py} \citep[v0.8.7;][]{Brammer2008}, \texttt{sedpy} (v0.4.1), \texttt{Astropy} (v7.2.0), \texttt{NumPy}, \texttt{SciPy}, \texttt{Matplotlib}, \texttt{RomanXYZ} \citep{ZhuRomanXYZ}.}

\clearpage
\appendix
\restartappendixnumbering

\section{The Released Catalog} \label{app:catalogue}

The catalog on Zenodo (\href{https://doi.org/10.5281/zenodo.25297675}{doi:10.5281/zenodo.25297675}) lists 561 Lyman-break galaxy candidates and flags rejected sources by the criterion they failed.
A separate file lists the 88 provisional candidates in PFAC Deep, of which 17 are recovered by a selection repeated on the post-focus images. The file gives the status of each source, and none enters a measurement in this paper.
Table~\ref{tab:sources} gives the spectroscopically confirmed galaxies and the brightest photometric candidates.

\begin{figure*}[!t]
\centering
\includegraphics[width=\textwidth]{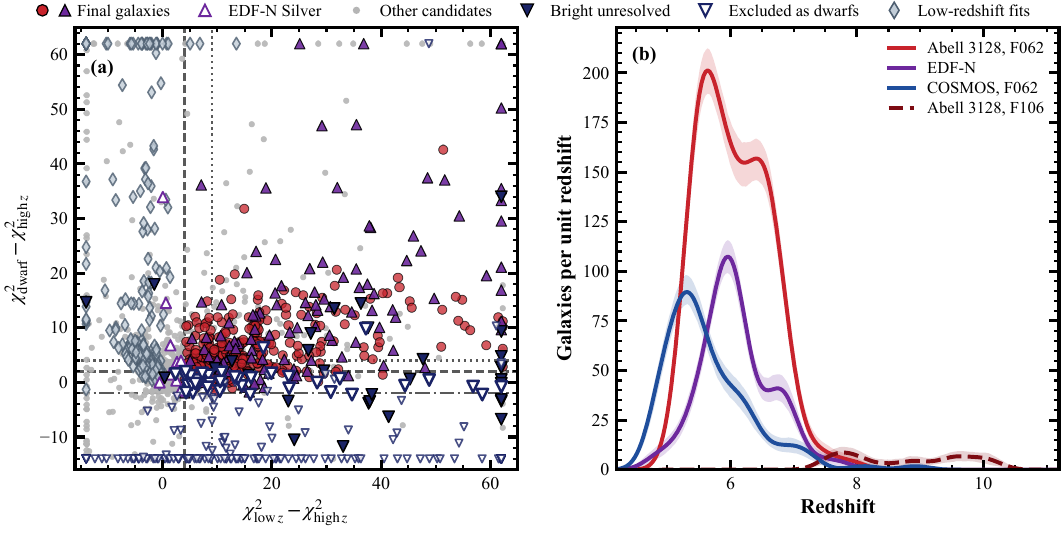}
\caption{Template fits and redshift distributions.
(a)~$\dchi_{\mathrm{dwarf}}$ against $\dchi$ for candidates in Abell~3128 and EDF-N, clipped to $[-14, 62]$. Positive values favor high-redshift galaxies over dwarfs and foreground galaxies, respectively.
Final galaxies and dwarf rejections of the uniform screen are shown at the selection fits, and other candidates at an earlier fit.
Filled downward triangles mark bright unresolved sources removed by the initial screen.
Dashed lines show the selection limits on \dchi (Appendix~\ref{app:final_selection}) and $\dchi_{\mathrm{dwarf}}$ (Section~\ref{sec:dwarfs}), the dash-dotted line the dwarf limit for resolved sources, and dotted lines the Abell~3128 Gold thresholds.
EDF-N Silver galaxies pass a cut on $P(z\ge4.5)$ in place of \dchi.
(b)~Redshift distributions of the final galaxies by field, with Abell~3128 split into F062 and F106 dropouts, smoothed with a Gaussian ($\sigma_z=0.22$), with 68\% bootstrap bands.}
\label{fig:likelihoods}
\end{figure*}

\begin{figure*}[!t]
\centering
\includegraphics[width=0.85\textwidth]{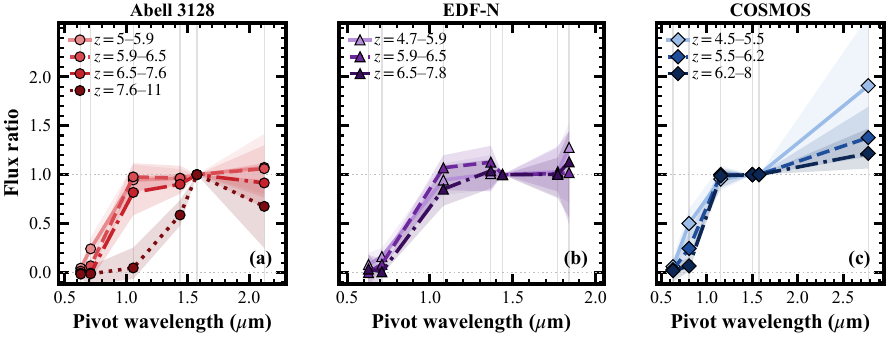}
\caption{Median flux ratios in the redshift bins shown for (a)~Abell~3128, (b)~EDF-N, and (c)~COSMOS.
Panels (a) and (b) include all galaxies of these fields, with fluxes normalized to F158 and F146, respectively.
Panel (c) includes the galaxies within COSMOS-Web in the plotted redshift range. In (c), we normalize Roman fluxes to F158 and HST/ACS and JWST/NIRCam fluxes to F150W.
Vertical lines mark each filter's pivot wavelength, shading spans the 16th--84th percentiles, and dotted lines mark flux ratios of 0 and 1.}
\label{fig:photometry}
\end{figure*}

For detection, colors, and photometric redshifts, we measured Roman fluxes in $0.25''$-radius apertures and subtracted the clipped median sky in an annulus.
Stellar curves of growth give the correction to total point-source flux.
We derived these curves by pooling measurements across skycells in each field and band. We initially selected Gaia~DR3 stars with $17.8\le G\le21.8$, no other Gaia source within $4.5''$, and a renormalized unit weight error below 1.4 when available. We required a peak S/N of at least 25, rejected one-sided excesses in the stellar images, and applied additional brightness and shape cuts.
For the field PSFs used in the Abell~3128 size fits, we median-stacked stars in each band with $G\ge18.5$, a magnitude of at least 19.2 within a $2''$ radius, ellipticity below 0.12, $0.10''<\mathrm{FWHM}<0.34''$, and $\mathrm{S/N}\ge40$ within a $0.25''$ radius.
For the two $z\sim10$ candidates, we also constructed independent PSFs in each skycell and band from stellar images selected directly on the mosaics. We required peaks above 45 and below 3000 times the background rms, FWHMs of $0.13''$--$0.29''$, and ellipticities no greater than 0.25. We adopted the local median stack when at least three stars passed these cuts and the image-quality checks (A3128-z10b). Otherwise we adopted the Gaia-based field PSF (A3128-z10a). We repeated the fits with the Gaia-based field PSF for A3128-z10b and an independently constructed field PSF for A3128-z10a.
On ancillary images we used PSF-matched apertures at the Roman positions.
For total magnitudes we fit PSF-convolved S\'ersic profiles in the detection band, fitting close neighbors jointly.
We refit isolated sources with $n=1$ if the total-to-aperture flux ratio exceeded 1.8.

We fit $f_\lambda\propto\lambda^{\buv}$ in linear flux density with a 5\% calibration floor.
We use Roman bands in Abell~3128 and add Euclid $J$ and $H$ in EDF-N.
In these fields we require the full passband to lie redward of 1250~\AA\ and its pivot wavelength below 3000~\AA\ in the rest frame.
We flag slopes as unconstrained when the longest and shortest pivot wavelengths differ by a factor below 1.15, and Section~\ref{sec:halo_sims} omits these slopes from the UV-slope comparison.
In COSMOS we use COSMOS2025 NIRCam F115W and F150W.

For resolved sources (Section~\ref{sec:dwarfs}), the catalog gives the circularized Gaussian half-light radius $\re=\tfrac12(\mathrm{FWHM}_{\mathrm{gal}}^2-\mathrm{FWHM}_{\mathrm{PSF}}^2)^{1/2}$ in the detection band.
We quote $2\sigma$ upper limits for unresolved sources and divide Abell~3128 radii by $\sqrt{\mu}$ (Appendix~\ref{app:lens}).
For 296 resolved COSMOS galaxies the median Roman-to-NIRCam radius ratio is 0.77.

\begin{deluxetable*}{llcccccccc}[!t]
\tabletypesize{\scriptsize}
\tablecaption{Spectroscopically Confirmed and Brightest Photometric Core Galaxies \label{tab:sources}}
\tablehead{
\colhead{Name} & \colhead{Field} & \colhead{R.A.} & \colhead{Decl.} & \colhead{Tier} & \colhead{$m_{\mathrm{tot}}$} & \colhead{$z$} & \colhead{\muv} & \colhead{$\mu$} & \colhead{$r_e$} \\
\colhead{} & \colhead{} & \colhead{(deg)} & \colhead{(deg)} & \colhead{} & \colhead{(AB mag)} & \colhead{} & \colhead{(AB mag)} & \colhead{} & \colhead{(kpc)}
}
\startdata
\multicolumn{10}{l}{Spectroscopically confirmed galaxies in COSMOS} \\
J100152.3+022542 & COSMOS & 150.46794 & 2.42841 & SpecZ & 24.43 & 6.98$^{*}$ & $-22.57$ & 1.00 & 0.62 \\
J100305.2+021842 & COSMOS & 150.77187 & 2.31183 & SpecZ & 24.60 & 6.85$^{*}$ & $-22.23$ & 1.00 & 0.92 \\
J095944.0+021000 & COSMOS & 149.93325 & 2.16686 & SpecZ & 25.12 & 6.03$^{*}$ & $-21.66$ & 1.00 & 0.43 \\
J095956.5+021226 & COSMOS & 149.98562 & 2.20749 & SpecZ & 24.64 & 5.99$^{*}$ & $-22.15$ & 1.00 & 0.42 \\
J100030.6+021934 & COSMOS & 150.12745 & 2.32638 & SpecZ & 24.70 & 5.91$^{*}$ & $-21.69$ & 1.00 & 1.13 \\
J100015.1+021305\tablenotemark{b} & COSMOS & 150.06297 & 2.21823 & SpecZ & 24.96 & 5.85$^{*}$ & $-21.39$ & 1.00 & 0.37 \\
J095900.9+020527 & COSMOS & 149.75372 & 2.09101 & SpecZ & 24.61 & 5.57$^{*}$ & $-22.30$ & 1.00 & 0.36 \\
J095951.7+022242 & COSMOS & 149.96537 & 2.37837 & SpecZ & 24.51 & 5.55$^{*}$ & $-22.21$ & 1.00 & 0.93 \\
J095902.1+020902 & COSMOS & 149.75875 & 2.15070 & SpecZ & 24.32 & 5.30$^{*}$ & $-22.10$ & 1.00 & 0.91 \\
J100042.4+023421 & COSMOS & 150.17674 & 2.57255 & SpecZ & 25.00 & 5.25$^{*}$ & $-21.79$ & 1.00 & 0.35 \\
J095930.5+020802 & COSMOS & 149.87694 & 2.13408 & SpecZ & 24.21 & 5.25$^{*}$ & $-21.98$ & 1.00 & 0.76 \\
J100005.1+020312 & COSMOS & 150.02127 & 2.05336 & SpecZ & 24.77 & 5.24$^{*}$ & $-21.48$ & 1.00 & 1.01 \\
J100004.1+023735 & COSMOS & 150.01689 & 2.62663 & SpecZ & 24.20 & 5.16$^{*}$ & $-22.33$ & 1.00 & 0.61 \\
J100024.1+015334\tablenotemark{a} & COSMOS & 150.10047 & 1.89301 & SpecZ & 22.16 & 5.10$^{*}$ & $-22.80$ & 1.00 & 0.72 \\
J100041.1+021820 & COSMOS & 150.17142 & 2.30558 & SpecZ & 25.05 & 5.10$^{*}$ & $-21.55$ & 1.00 & 0.53 \\
J100125.1+020508 & COSMOS & 150.35438 & 2.08563 & SpecZ & 25.19 & 5.03$^{*}$ & $-21.67$ & 1.00 & 0.63 \\
\hline
\multicolumn{10}{l}{Brightest photometric core galaxies} \\
J095846.2+021605 & COSMOS & 149.69241 & 2.26808 & Outer & 22.57 & 5.60 & $-23.75$ & 1.00 & 0.69 \\
J100217.6+020005 & COSMOS & 150.57334 & 2.00157 & Outer & 23.26 & 5.72 & $-23.14$ & 1.00 & $< 0.34$ \\
J095938.8+022854 & COSMOS & 149.91168 & 2.48184 & CWeb & 24.04 & 7.25 & $-22.84$ & 1.00 & $< 0.33$ \\
J100130.3+014946 & COSMOS & 150.37635 & 1.82966 & Outer & 23.79 & 6.34 & $-22.83$ & 1.00 & $< 0.39$ \\
J100030.8+023732 & COSMOS & 150.12841 & 2.62569 & Outer & 24.57 & 8.92 & $-22.72$ & 1.00 & 0.56 \\
J100230.9+022445 & COSMOS & 150.62860 & 2.41271 & Outer & 23.76 & 5.75 & $-22.70$ & 1.00 & 1.61 \\
J100221.2+020743 & COSMOS & 150.58839 & 2.12884 & Outer & 23.89 & 5.74 & $-22.61$ & 1.00 & 0.92 \\
J033210.3$-$523019 & Abell~3128 & 53.04279 & $-52.50535$ & Gold & 24.28 & 6.67 & $-22.53$ & 1.04 & 0.82 \\
J095946.3+022020 & COSMOS & 149.94292 & 2.33912 & CWeb & 24.15 & 5.52 & $-22.50$ & 1.00 & 0.53 \\
J033201.1$-$523543 & Abell~3128 & 53.00473 & $-52.59533$ & Gold & 24.55 & 7.91 & $-22.49$ & 1.04 & 0.72 \\
J100157.8+020847 & COSMOS & 150.49093 & 2.14643 & Outer & 24.39 & 7.03 & $-22.46$ & 1.00 & $< 0.33$ \\
\enddata
\tablenotetext{a}{Background source of the COSMOS-Web Einstein Ring, $z_{\mathrm{spec}} = 5.1043 \pm 0.0004$ \citep{Shuntov2025Ring}.
The catalog sets $\mu = 1$ for it, so its \muv and $r_e$ carry no strong-lensing correction.}
\tablenotetext{b}{$z_{\mathrm{spec}} = 5.85431$ from [\ion{O}{2}], $\mathrm{H}\beta$, and \oiii in the NIRSpec prism spectrum of source 13448 of JWST program GO-5545 in the DAWN JWST Archive v4.6 \citep{BrammerValentino2025DJA}, reduced as in \citet{Heintz2025}.}
\tablecomments{Asterisks mark spectroscopic redshifts from \citet{Khostovan2026} and the surveys therein, except for note~b. Other columns follow Table~\ref{tab:highz}.}
\end{deluxetable*}

The catalog and supplement list 35 subarcsecond components in 33 systems.
In addition to the criteria in Section~\ref{sec:neighbor_method}, we require combined $\mathrm{S/N}\ge5$, detection-band $\mathrm{S/N}\ge3$, and dropout-band $\mathrm{S/N}<3$ at the component position.
Individual exposures confirm both components in 31 fits and a second band confirms the remaining 4.

\subsection{Selection Details} \label{app:selections}

In overlapping skycells we use the highest detection-band weight.
The mask in Section~\ref{sec:images} excludes a $2.20''$ border along skycell and exposure edges, bright stars with their diffraction spikes, saturated regions, and pixels that lack a required band or have only one exposure.
We apply it to the data, injections, effective volumes, and random catalogs.
In EDF-N we require detections in at least two visits and a Euclid match within $0.45''$.
We reject F146 fluxes above 100~nJy that exceed the Euclid flux by a factor greater than 2.5.

In the initial Abell~3128 search, the F158$-$F213 cut applies only for $\mathrm{S/N}(\mathrm{F213})\ge2$.
We select F106 dropouts with
\begin{equation} \label{eq:a3128_f106}
\begin{aligned}
& \mathrm{F106} - \mathrm{F158} \ge 1.4\ \land\ \mathrm{F158} - \mathrm{F213} \le 1.5 \\
& \land\ (\mathrm{S/N})_{\mathrm{F146}} \ge 5.5\ \land\ (\mathrm{S/N})_{\mathrm{F158}} \ge 6 \\
& \land\ (\mathrm{S/N})_{\mathrm{F062, F106}} < 2 .
\end{aligned}
\end{equation}
For F158 dropouts ($z > 11$) the selection requires
\begin{equation} \label{eq:a3128_f158}
\begin{aligned}
& \mathrm{F158} - \mathrm{F213} \ge 1.2\ \land\ (\mathrm{S/N})_{\mathrm{F213}} \ge 5.5 \\
& \land\ (\mathrm{S/N})_{\mathrm{F062, F106, F158}} < 2 .
\end{aligned}
\end{equation}

In EDF-N a second detection requires $\mathrm{S/N}\ge2.5$ in a Euclid NISP band ($J$ or $H$ for $Y$ dropouts), $\ge3.5$ in F184, or a combined NISP $\mathrm{S/N}\ge3$ ($3.5$ for F062 and $Y$ dropouts).
For $z$ dropouts we also require
\begin{equation} \label{eq:edfn_z}
\begin{aligned}
& [\,(\mathrm{S/N})_{z} < 2\ \lor\ z - J > 1.3\,] \\
& \land\ \mathrm{F146} - \mathrm{F184} < 0.85\ \land\ J - H < 0.65 \\
& \land\ (\mathrm{S/N})_{\mathrm{F146}} \ge 5.5\ \land\ (\mathrm{S/N})_{g, r, i, \mathrm{VIS, F062}} < 2 ,
\end{aligned}
\end{equation}
and $Y$ dropouts require
\begin{equation} \label{eq:edfn_y}
\begin{aligned}
& [\,(\mathrm{S/N})_{Y} < 2\ \lor\ Y - J > 1.0\,] \\
& \land\ \mathrm{F146} - \mathrm{F184} < 0.90\ \land\ J - H < 0.85 \\
& \land\ (\mathrm{S/N})_{\mathrm{F146}} \ge 5.5\ \land\ (\mathrm{S/N})_{g, r, i, z, \mathrm{VIS, F062}} < 2 .
\end{aligned}
\end{equation}
The EDF-N selection colors combine Euclid catalog fluxes in apertures of twice the PSF FWHM with Roman aperture fluxes.

We visually inspect individual exposures for ambiguous detections and sources seen at only one detector position.
Without valid level-2 coverage, we require $\mathrm{S/N}\ge5$ in at least two independent space-based bands.

\subsection{Photometric Redshifts, Vetoes, and Tests of the Selection} \label{app:final_selection}

In Abell~3128 and EDF-N we fit all fluxes, including nondetections at their measured flux and error, with \texttt{EAZY} \citep{Brammer2008} and take the median of $P(z)$ as \zphot.
We use \texttt{blue\_sfhz\_13} over $0.05<z<15$ (upper bound 14 in EDF-N), add a 5\% flux uncertainty in quadrature, and impose no magnitude prior.
We model intergalactic and proximate H~\textsc{i} absorption following \citet{Inoue2014} and \citet{Asada2025}.
In COSMOS we use spectroscopic redshifts when available, otherwise COSMOS2025 \citep{ShuntovCOSMOS2025} inside COSMOS-Web and COSMOS2020 \citep{Weaver2022} outside it. We require $z\ge4.8$.

We define $\dchi=\chi^2_{z<4.5}-\chi^2_{z\ge4.5}$ from the best fits in each range.
In Abell~3128 we require $P(z\ge4.5)\ge0.7$ and $\dchi\ge4$.
F062 and F106 dropouts must have $\zphot\ge5.0$ and $\zphot\ge7.5$, respectively.
For F106 dropouts we also require $\mathrm{F158}-\mathrm{F213}\le0.8$ when both bands are measured.
Gold requires $P(z\ge4.5)\ge0.9$, $\dchi\ge9$, and $\dchi_{\mathrm{dwarf}}\ge4$ for sources initially classified as unresolved ($\mathrm{FWHM}<0.22''$).
The remaining eligible sources are Silver (Table~\ref{tab:counts}, note~a).

EDF-N requires $P(z\ge4.5)\ge0.50$ and $\chi^2_{z\ge4.5}\le40$.
Gold requires $P(z\ge4.5)\ge0.70$, $\dchi\ge4$, and $\chi^2_{z\ge4.5}\le30$. The rest are Silver.

The optical vetoes in Abell~3128 reject candidates detected at $\ge 3\sigma$ in DECam $g$ or $r$ (and in $i$ or $z$ for F106 and F158 dropouts), or in at least two blue bands at $\mathrm{S/N} \ge 2$ with a quadrature sum $\ge 4$.
We also reject candidates detected at $\ge 3\sigma$ in Euclid VIS at $\zphot \ge 6.2$, where \lya lies near the red edge of VIS \citep{Cropper2025}.
In EDF-N, we reject candidates with $\ge 2.5\sigma$ detections in F062, $g$, or $r$ and, depending on the dropout type, in HSC $i$ or $z$ or in Euclid VIS.
Further EDF-N vetoes remove Gaia stars, DESI spectroscopic interlopers at $z < 4.5$ \citep{DESIDR12025}, and dusty low-redshift galaxies with $> 5\sigma$ 3.6~$\mu$m detections exceeding eight times the F146 flux.

We measured completeness and the migration between magnitude and redshift bins by injecting artificial galaxies into the masked images and recovering them like the real candidates.
Of 83{,}428 injections within the masks, 14{,}783 pass the dropout, redshift, and veto cuts before the luminosity-function restrictions (Appendix~\ref{app:uvlf_fit}).
We weighted each field to the same distribution of \muv, redshift, \buv, and rest-frame \lya equivalent width.
We convolved S\'ersic profiles ($n=1$, with tests at $n=1.5$ and 2) with the local PSF.
Half-light radii have log-normal scatter $\sigma_{\ln r}=0.50$ about $r_e\propto L^{0.27}(1+z)^{-1.1}$ \citep{Shibuya2015}.
At $\muv=-21$ and $z=6$ we adopt 0.72~kpc and test 0.50 and 0.90~kpc.

In the deep fields we also injected sources into Euclid and ground-based images and repeated the optical vetoes and tier selection.
In Abell~3128, using an F158 core radius of $0.14''$ for injections versus $0.09''$ for real sources in the artifact cuts changes completeness by at most 0.18 percentage points.
In EDF-N we modeled the Euclid match probability as a function of magnitude and morphology.
Every real EDF-N galaxy has a Euclid match, but 31 injections without one enter the fit. Removing them shifts $M^*$ and $\log_{10}\phi(-22)$ by at most 0.014 posterior standard deviations.
In COSMOS-Web we applied the two-band selection and image quality cuts to Roman mosaics alone and modeled the external redshift scatter (Appendix~\ref{app:uvlf_fit}).

Figure~\ref{fig:injections}(a) shows how completeness changes with the $\dchi$ threshold.
In panel~(b) the median magnitude offsets are within 0.14~mag except for $n=2$ profiles in Abell~3128 and COSMOS ($+0.20$ and $+0.26$~mag).

We withheld the spectroscopic redshifts of 353 COSMOS two-band dropouts with a secure archival redshift within $0.6''$ to test the external photometric selection.
The two Roman bands alone keep all 353, so this test measures only the step that adds the external photometric redshifts, for the sources the archives observed.
For this spectroscopic sample, the exact 68\% binomial lower limit on purity is 87.7\% (Figure~\ref{fig:injections}(d)).

We visually inspected multiband cutouts of every candidate (Section~\ref{sec:counts}).
Before the uniform dwarf screen of Section~\ref{sec:counts}, an initial dwarf screen used the selection-stage width, with $\mathrm{FWHM}<0.22''$ marking unresolved sources in Abell~3128.

\subsection{Other Candidates at High Redshift} \label{app:highz_other}

We find 25 candidates at $\zphot>7.5$ and none has a spectroscopic redshift.
The sample includes 21 in Abell~3128, 2 in EDF-N, and 2 in COSMOS.
All 7 candidates at $\zphot\ge9$ are Abell~3128 F106 dropouts, including 5 at $\zphot\ge9.5$ (Table~\ref{tab:highz}).

J033021.2$-$521857 ($\zphot=8.92$) lies 1.84$''$ from a candidate at $\zphot=9.66$.
Its best fit with the flexible foreground templates at $z=1.99$ has a $\chi^2$ only 4.9 above the high-redshift fit.
J033134.7$-$522733 ($\zphot=10.01$) has marginal optical flux in Euclid VIS (2.2$\sigma$) and DECam $g$ (2.5$\sigma$).
For J175342.8+644253 in EDF-N ($\zphot=7.64$), the dwarf fit is slightly better ($\dchi_{\mathrm{dwarf}}=-1.3$).
The brightest of these candidates in COSMOS ($\zphot=8.92$, Figure~\ref{fig:muvz}) lies outside COSMOS-Web and has only a COSMOS2020 photometric redshift.

\setcounter{figure}{0}
\setcounter{table}{0}
\setcounter{equation}{0}
\section{Ultracool Dwarf Contamination} \label{app:dwarfs}

\subsection{Nature of the Excluded Sources} \label{app:euclidspectra}

\begin{figure*}[!t]
\centering
\includegraphics[width=\textwidth]{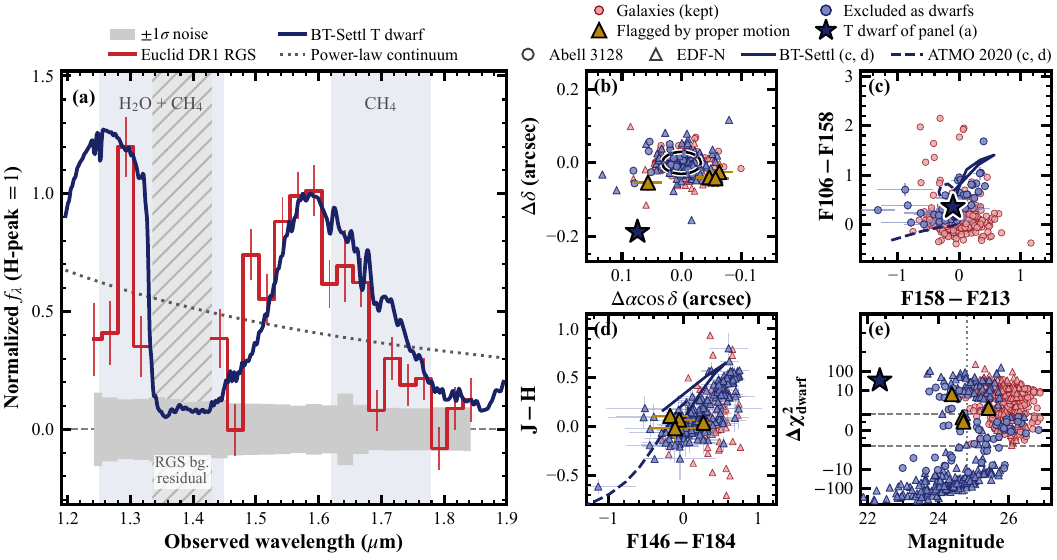}
\caption{Evidence for ultracool dwarfs in Abell~3128 and EDF-N.
(a)~Euclid NISP red-grism spectrum of the T dwarf J033247.4$-$521722, normalized at the $H$-band peak, with its $1\sigma$ noise around zero (gray), the best-fitting BT-Settl atmosphere (1200~K), and the best-fitting power-law continuum (dotted).
Hatching marks the background residual excluded from both fits, and shading marks water and methane absorption.
(b)~Displacements between the Euclid and Roman epochs. The dashed ellipse encloses 68\% of the fitted Abell~3128 control-galaxy distribution; the T dwarf moved by $(+0.074, -0.188)''$.
(c)~$\mathrm{F106}-\mathrm{F158}$ against $\mathrm{F158}-\mathrm{F213}$ in Abell~3128 for sources with $\mathrm{S/N}\ge2$ in F158 and F213, with F106 at its $2\sigma$ limit where $\mathrm{S/N}<2$.
(d)~Euclid $J-H$ against Roman $\mathrm{F146}-\mathrm{F184}$ in EDF-N for sources with $\mathrm{S/N}\ge2$ in all four bands.
Solid and dashed curves in (c) and (d) are BT-Settl and ATMO~2020 tracks.
(e)~$\dchi_{\mathrm{dwarf}}$ against F158 (Abell~3128) or F146 (EDF-N) magnitude, on a scale linear near zero and logarithmic beyond; positive values favor galaxies.
Dashed lines mark the limits for faint unresolved ($2$) and resolved ($-2$) sources, and the dotted line the point-source cut (24.8).
In (b)--(e), circles mark Abell~3128 and triangles EDF-N. Red circles in (b) show the Abell~3128 astrometric controls. Other red symbols show retained galaxies, blue symbols show sources excluded as dwarfs, the star marks the T dwarf, and yellow triangles mark the 4 EDF-N sources excluded on proper motion.}
\label{fig:dwarfs}
\end{figure*}

The brightest source excluded as a dwarf in Abell~3128 is J033247.4$-$521722 ($\mathrm{F158}=22.34$).
Its Euclid~DR1 spectrum \citep{EuclidDR1Spec2026} shows peaks at 1.27 and 1.58~$\mu$m between water and methane absorption bands (Figure~\ref{fig:dwarfs}(a)).
Excluding the background residual at 1.335--1.430~$\mu$m leaves 450 pixels.
Over these pixels, a 1200~K BT-Settl T-dwarf spectrum gives $\chi^2=1295$, compared with 1369 for a power law with $\beta=-1.74$.
In broadband photometry, a galaxy at $\zphot=7.1$ fits better than a dwarf ($\chi^2=5.3$ versus 39.3), so only the point-source cut excludes it.
Of our bright, optically dark, unresolved sources, 9 have Euclid spectral classifications.
All are labeled as galaxies, including this T dwarf.

Dwarfs of types T3--T8 typically have negative $\mathrm{F158}-\mathrm{F213}$ colors because of water and methane absorption \citep{Burgasser2006,Honaker2026}.
The excluded sources follow the dwarf tracks but overlap the galaxy colors (Figure~\ref{fig:dwarfs}(c)--(e)).
We require $\mathrm{S/N}\ge2$ in F158 and F213 in Abell~3128 (using the $2\sigma$ F106 limit for nondetections) and in all four bands in EDF-N.

Of the 47 bright unresolved sources that pass all other cuts, 14 have $\dchi_{\mathrm{dwarf}}\ge2$.
Table~\ref{tab:compact_excl} lists the 10 with the strongest preference for a galaxy template.
Broad passbands smooth over the molecular absorption bands, and galaxy fits with many templates have more freedom than single-temperature dwarf grids. As the confirmed T dwarf illustrates, a positive $\dchi_{\mathrm{dwarf}}$ alone therefore does not exclude an ultracool dwarf, and only spectra can tell whether these sources are compact galaxies, AGNs, or dwarfs.

\begin{deluxetable*}{llcccccc}[!t]
\tabletypesize{\footnotesize}
\tablecaption{Compact Sources Removed by the Point-Source Rule \label{tab:compact_excl}}
\tablehead{
\colhead{Name} & \colhead{Field} & \colhead{Magnitude} & \colhead{$\Delta\mathrm{FWHM}$} & \colhead{\zphot} & \colhead{\muv} & \colhead{$\dchi_{\mathrm{dwarf}}$} & \colhead{Best dwarf} \\
\colhead{} & \colhead{} & \colhead{(AB mag)} & \colhead{($''$)} & \colhead{} & \colhead{} & \colhead{} & \colhead{type}
}
\startdata
J175008.1+643101 & EDF-N & 23.86 (F146) & $-0.016 \pm 0.014$ & $6.09^{+0.09}_{-0.10}$ & $-22.58$ & 109.3 & L1 \\
J033056.4$-$524656 & Abell~3128 & 23.90 (F158) & $+0.010 \pm 0.010$ & $6.14^{+0.55}_{-0.31}$ & $-22.20$ & 15.6 & L0 \\
J033021.4$-$524548 & Abell~3128 & 24.70 (F158) & $+0.002 \pm 0.010$ & $6.71^{+0.34}_{-0.45}$ & $-21.87$ & 14.0 & L0 \\
J033125.1$-$524056 & Abell~3128 & 24.09 (F158) & $+0.004 \pm 0.010$ & $6.91^{+0.24}_{-0.34}$ & $-22.44$ & 13.8 & L2 \\
J175048.1+642953 & EDF-N & 24.13 (F146) & $-0.012 \pm 0.014$ & $5.03^{+0.06}_{-0.05}$ & $-21.99$ & 9.6 & M4 \\
J033118.3$-$525705 & Abell~3128 & 24.53 (F158) & $+0.005 \pm 0.010$ & $5.89^{+0.21}_{-0.17}$ & $-22.00$ & 9.2 & M7 \\
J174935.6+643023 & EDF-N & 24.38 (F146) & $-0.004 \pm 0.014$ & $6.27^{+0.08}_{-0.12}$ & $-22.23$ & 6.4 & L0 \\
J032952.3$-$521629 & Abell~3128 & 24.21 (F158) & $+0.007 \pm 0.010$ & $6.85^{+0.31}_{-0.35}$ & $-22.30$ & 4.8 & L2 \\
J033031.1$-$524615 & Abell~3128 & 24.75 (F158) & $+0.004 \pm 0.010$ & $6.92^{+0.30}_{-0.29}$ & $-21.93$ & 4.3 & T1 \\
J032914.5$-$523552 & Abell~3128 & 24.33 (F158) & $+0.008 \pm 0.010$ & $6.77^{+0.31}_{-0.31}$ & $-22.28$ & 4.3 & T1 \\
\enddata
\tablecomments{Sources are ranked by decreasing $\dchi_{\mathrm{dwarf}}=\chi^2_{\mathrm{dwarf}}-\chi^2_{z\ge4.5}$ (Section~\ref{sec:dwarfs}), which is positive when a galaxy template at $z\ge4.5$ fits better than a dwarf model.
\zphot gives the median and 16th--84th percentiles of $P(z)$. We correct \muv for lensing in Abell~3128.}
\end{deluxetable*}

\subsection{Multi-Epoch Proper Motions} \label{app:propermotion}

In Abell~3128 we aligned Euclid $J,H$ positions (2024 July) and Roman F158 positions (2026 October~27) using 140 compact galaxies.
The per-axis uncertainty over 2.29~yr is 0.006--0.010$''~\mathrm{yr}^{-1}$.
The T dwarf has a proper motion of $(0.089 \pm 0.006)''~\mathrm{yr}^{-1}$ (Figure~\ref{fig:dwarfs}(b)).

In EDF-N we subtracted the local offset of the 25 nearest reference galaxies.
For unresolved sources brighter than $\mathrm{F146}=25.8$ we rejected displacements above $0.055''$ ($\simeq0.024''~\mathrm{yr}^{-1}$), 1.4 times the per-axis scatter of 0.041$''$.
Proper motion alone removed 4 sources in the initial screen. Only J174942.1+643130 would pass the subsequent magnitude and template cuts.

\subsection{Residual Dwarfs and Compact Galaxies}

We combined local dwarf densities and absolute magnitudes \citep{Kirkpatrick2024,Best2024,Dupuy2012} with Galactic disk scale heights \citep{Aganze2022,Juric2008}, a 5\% thick-to-thin disk density ratio, and the leakage rates of our ATMO~2020 and BT-Settl templates.
Approximating F158 by $H$, the model predicts 23 L and T dwarfs at $H=22$--24.75 in Abell~3128 (16th--84th percentiles, 20--33).
Among the excluded unresolved sources brighter than $\mathrm{F158}=24.75$, 17 favor L or T types over other dwarf templates.
This count lies below the 16th percentile of the model.
At $\mathrm{F158}=24.8$--26.5, the model predicts 19 residual dwarfs (13--36) using template leakage rates from an earlier selection.
This prediction is not the prior of the luminosity-function fits. Proper motions in EDF-N cannot measure the fraction of faint dwarfs that pass, so the fits marginalize over their own residual-dwarf term (Appendix~\ref{app:uvlf_fit}).

Applying the point-source cut in COSMOS would remove 6 of 16 galaxies at $5.5\le z<7.5$ brighter than $\mathrm{F158}=24.8$.
Of these, 5 lie outside COSMOS-Web.
The remaining source is unresolved in NIRCam and its best-fitting COSMOS2025 template is a quasar.

\setcounter{figure}{0}
\setcounter{table}{0}
\setcounter{equation}{0}
\section{Tests of the Measurements} \label{app:calibration}

\subsection{Flux Scale, Astrometry, and Correlated Noise} \label{app:cosmos_flux}

To compare Roman F158 with JWST and Euclid in COSMOS (Section~\ref{sec:zeropoint}), we used wide apertures and sky annuli around isolated compact sources and convolved F150W to the Roman PSF.
For the 78 catalog galaxies with F150W photometry, the median total magnitude difference (Roman minus JWST) is +0.071~mag with a normalized median absolute deviation of 0.287~mag.

Mosaics from pipeline versions 1.0.2 and 1.0.3 were 0.04--0.21~mag brighter than those from version~1.2.0.
We placed them on the version~1.2.0 scale.
Across the November flat-field update, stellar F062 magnitudes in COSMOS become 0.10~mag fainter and F158 magnitudes agree within 0.013~mag.
In EDF-N, Gaia and HSC stars show a similar F062 shift, and F146 magnitudes are 0.04--0.06~mag fainter than interpolated Euclid magnitudes.
Before stacking, we placed the later F062 exposures in both fields and F146 in EDF-N on the October scale.

We propagated Gaia~DR3 positions from epoch 2016.0 to the Roman observations.
The scatter for individual stars is 0.008--0.012$''$ (Figure~\ref{fig:image_quality}(b)).
We estimated the aperture noise as 1.4826 times the median absolute deviation of fluxes in at least 5{,}000 empty apertures per field and band, scaling locally with the inverse-variance weight.

\subsection{A Hot Pixel Rejected by the Single-Exposure Checks} \label{app:hotpixel}

\begin{figure*}[!t]
\centering
\includegraphics[width=\textwidth]{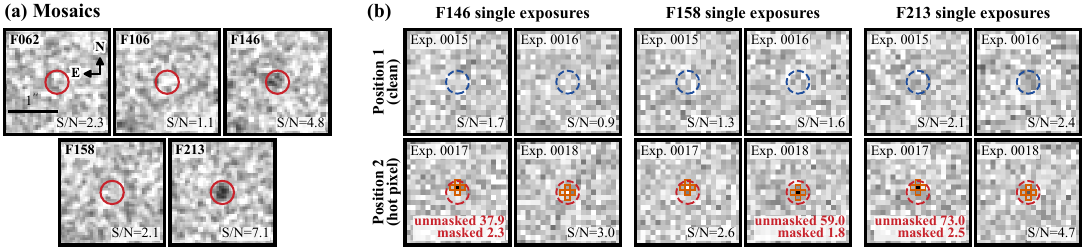}
\caption{A hot pixel mimicking an F158 dropout in Abell~3128.
(a)~Mosaic cutouts labeled with their peak S/N, a diagnostic only, since the dropout cuts use aperture S/N. F213 and F146 show apparent detections at peak S/N of 7.14 and 4.80, respectively.
(b)~Single exposures at the two dither positions on detector WFI01.
At position~1 (top) no source is detected.
At position~2 (bottom), orange boxes mark pixels flagged \texttt{HOT} or \texttt{DO\_NOT\_USE}; their peaks reach $\mathrm{S/N}=73.0$ unmasked (upper red value) and fall to the noise when masked (lower value).}
\label{fig:hotpixel_case_study}
\end{figure*}

The F158 dropout J033147.8$-$523431 ($\zphot=13.71$) failed the chronological split in Section~\ref{sec:level2}.
Masking flagged pixels removes the apparent F213 detection (Figure~\ref{fig:hotpixel_case_study}).

\subsection{Two-Halo Lens Model in Abell~3128} \label{app:lens}

\begin{figure*}[!t]
\centering
\includegraphics[width=\textwidth]{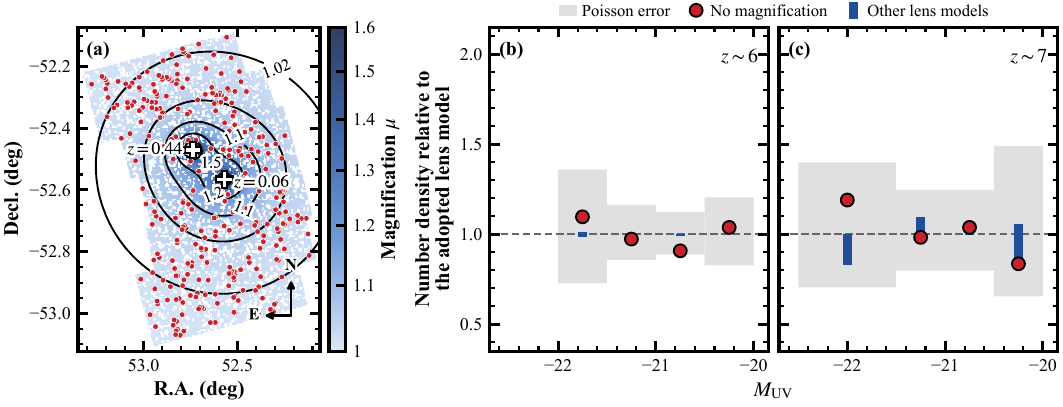}
\caption{Two-halo lens model of Abell~3128.
(a)~Magnification at $z=6$, the two halo centers (crosses), and the 318 galaxies.
(b), (c)~Number densities relative to the adopted model at $z\sim6$ and 7.
Circles omit magnification. Bars span $\pm1\sigma$ halo mass variations and a shift of the foreground halo center to the southwest subcluster.
Gray bands show 68\% Poisson intervals of the adopted counts.}
\label{fig:lens}
\end{figure*}

We modeled the clusters at $z=0.060$ and 0.44 with two NFW halos \citep{Navarro1997,Werner2007,McCleary2015}.
We used the magnification $\mu$ to correct luminosities, effective volumes, and clustering random catalogs, divided radii by $\sqrt{\mu}$, and transformed separations with the inverse magnification tensor.
The median $\mu$ is 1.034 and the maximum is 2.42.
Varying the halo parameters shifts the binned densities by less than their Poisson errors (Figure~\ref{fig:lens}).

The strong-lensing model of \citet{Furtak2026} covers the core of ACT-CL~J0330$-$5227.
Using it within its footprint changes the $z\sim6$--7 densities by at most 0.12\%.
For the two $z\sim10$ candidates, an isothermal profile with the same Einstein radius ($12''$ at $z_s=10$) changes $\mu$ by at most 0.3\%.

\setcounter{figure}{0}
\setcounter{table}{0}
\setcounter{equation}{0}
\section{The Luminosity-Function Fit} \label{app:uvlf_fit}

\textit{Joint fits at $z\sim6$ and 7.}
We fit the Roman counts in 21 bins of \muv and photometric redshift with mean completeness $C\ge0.20$ and at least ten effective injections at the fiducial size normalization of 0.72~kpc.
For bin $i$ in field $c$ the Poisson mean is
\begin{equation} \label{eq:uvlf_model}
\begin{split}
\lambda_i(\theta) = {} & e_c \sum_j \left(R_{ij} - f_c R^{>}_{ij}\right) g_{c s_j}(M_j)\,\phi(M_j, z_j; \theta) \\
& \times \Delta M_j\,\Delta V_j + T_c \sum_s A_s B_{is} + u_c D_i ,
\end{split}
\end{equation}
where $\phi(M_j,z_j;\theta)\Delta M_j\Delta V_j$ gives the expected galaxy count in input bin $j$.
The fraction $R_{ij}$ recovered in bin $i$ includes scatter in both magnitude and redshift.
Here $s_j$ denotes the true-redshift slice of input bin $j$.
$R^{>}_{ij}$ is the contribution from sources recovered brighter than 24.8~mag in F158 (F146 in EDF-N).
The fraction $f_c$ accounts for additional galaxies lost to the point-source cut.

For observed and injected galaxies we derive \muv at 1500~\AA\ from the best-fitting template scaled to the S\'ersic total flux.
In the COSMOS-Web overlap we use the total F158 magnitude at the adopted redshift and iterate the mean UV slope--luminosity relation twice.
In COSMOS each injected galaxy receives its true redshift plus Gaussian scatter of $0.025(1+z)$, clipped to $4\le z\le12$. This scatter describes the typical errors of the external redshifts but not catastrophic failures or magnitude-dependent errors.
We correct observed fluxes for Galactic extinction \citep{Schlegel1998,Schlafly2011,Fitzpatrick1999} and Abell~3128 luminosities for magnification.
The COSMOS catalog uses individual F115W$-$F150W colors without the extinction correction.
At $z\sim6$, our fit magnitudes are a median 0.04~mag fainter before the extinction correction.
The brightest COSMOS bin contains 6 galaxies with catalog magnitudes and 1 with the fit convention.

We model cosmic variance in field $c$ and true-redshift slice $s$ with $g_{cs}(M)=\exp[\sigma_{\mathrm{cv}}(M)\epsilon_{cs}-\sigma_{\mathrm{cv}}^2(M)/2]$, where $\epsilon_{cs}$ is a standard normal deviate.
We multiply the rms matter fluctuation in each survey volume \citep{Trenti2008} by the halo bias \citep{Tinker2010} from abundance matching to the fitted luminosity function.
The resulting $\sigma_{\mathrm{cv}}$ rises from 0.13 at the faint end to 0.41 at the bright end.

The point-source cut would remove one of seven bright galaxies in the COSMOS-Web overlap, the quasar candidate in Appendix~\ref{app:dwarfs}.
We retain it in the fit.
For Abell~3128 and EDF-N we adopt a uniform prior on $f_c$ from zero to the 84th percentile of this $1/7$ rate minus the fraction already lost in the injections (mean upper bound 0.39).
The Euclid match efficiency factor $e_c$ is uniform from 0.8 to 1.2 in EDF-N and unity elsewhere.

In Abell~3128 the recovered red-galaxy injections set the distribution $B_{is}$ of interlopers over bins.
The totals $A_s$ have gamma priors with means and standard deviations of $3.35 \pm 2.43$ and $5.14 \pm 3.10$ at $z\sim6$ and 7.
For EDF-N we scale the Abell~3128 rate by area and a factor $T_c$ with a unit-width Gaussian prior on $\ln T_c$.
In COSMOS, individual low-redshift probabilities replace the interloper term.
The dwarf distribution $D_i$ follows the Galactic model weighted by template leakage.
We assign exponential priors to $u_c$ with means of 3\% of the predicted dwarfs for the deep fields and 0.5\% for COSMOS.

For the fainter HST bins we add Gaussian likelihood terms in $\phi$ using the densities and errors of \citet[][Table~4]{Bouwens2021} at their mean redshifts.
We use bins fainter than $\muv=-20.5$ at $z\sim6$ and $-21$ at $z\sim7$.
The photometric redshift distributions in both Abell~3128 intervals and in COSMOS at $z\sim7$ differ from the predictions, with posterior predictive probabilities as low as 0.019.

\textit{Abell~3128 at $z\sim8$--10.}
For each shape in Table~\ref{tab:uvlf_fits}, we multiply the predicted galaxy counts by $\phi^*/\phi^*_{\mathrm{ref}}$ and add the expected interlopers.
For the reference DPLs, 37\%, 31\%, and 32\% of the expected galaxies at $z\sim8$, 9, and 10 originate outside their observed redshift intervals.
The ratio $\phi^*/\phi^*_{\mathrm{ref}}$ thus scales the counts in the observed redshift interval. Its 68\% profile-likelihood intervals exclude the uncertainties of the reference functions, and the Cash values in Table~\ref{tab:uvlf_fits} are count deviances with nominal degrees of freedom.
We report the following tests for the DPLs.

The interloper totals at $z\sim8$ and 9 have gamma constraints of $4.9 \pm 2.6$ and $3.4 \pm 1.6$, respectively.
We distribute them over magnitude according to the simulated recoveries, independently of the observed counts.
At $z\sim10$ we use an exponential constraint with 84th percentile 1.3 and the magnitude distribution of the 16 recoveries rejected by the parent sample cuts (Section~\ref{sec:highz}).
We use mean-one log-normal factors for cosmic variance in each redshift interval and for injection sampling in each bin.
The fractional cosmic variance is 0.20, 0.22, and 0.19, respectively.
The sampling uncertainties in the bright and faint occupied bins at $z\sim10$ are 14\% and 22\%.
Redrawing Poisson counts at the fitted means with fixed constraints gives coverage of 71.6\%, 71.7\%, and 69.6\% for the nominal 68\% intervals.

Fitting only the total count at each redshift gives $\phi^*/\phi^*_{\mathrm{ref}}=0.5$ at $z\sim8$ and 0.6 at $z\sim9$, with 68\% upper bounds of 1.7 and 1.7.
At $z\sim10$, fixing the contamination at 1.3 gives $1.1^{+1.3}_{-0.8}$ for the simulated distribution.
Dividing the same total equally between the two occupied bins gives 0.13 with a 68\% upper bound of 1.3.

Without interlopers or auxiliary constraints the ratios at $z\sim8$, 9, and 10 are $1.7^{+0.9}_{-0.7}$, $1.6^{+0.9}_{-0.7}$, and $1.7^{+1.1}_{-0.8}$.
Before imposing the minimum number of recovered injections, the same fit at $z\sim10$ gave 2.7.
In particular, the excluded bin at $-20.5\le\muv<-20$ contains two candidates but only one recovered injection.

We tested a 0.90~kpc size normalization and the JWST size distribution (median 1.5 times the fiducial relation).
The corresponding $\phi^*/\phi^*_{\mathrm{ref}}$ values are $2.1^{+1.4}_{-0.9}$ and $2.6^{+1.7}_{-1.1}$ at $z\sim9$, and $2.4^{+1.8}_{-1.2}$ and $2.6^{+2.0}_{-1.3}$ at $z\sim10$.
At the fiducial sizes the reference normalization lies inside the 68\% interval at all three redshifts. With either larger size distribution the lower bounds at $z\sim9$ and 10 are at least 1.14 and exclude the reference normalization.

\textit{Binned densities.}
For Figure~\ref{fig:uvlf}, we divide the predicted galaxy count in each bin by the model density at its center and by the bin width to obtain $V_i$.
We use the joint fit at $z\sim6$ and 7 and the reference DPLs at $z\sim8$--10.
In the bin containing the two candidate GN-z11 analogs, scatter between bins raises the expected count by a factor of 1.45 relative to the estimate from that bin's completeness alone.
Errors combine Poisson noise, contamination, effective-volume uncertainty, and cosmic variance at $z\sim6$ and 7.
At $z\sim8$ and 9 we use the completeness uncertainty in place of the volume uncertainty, and at $z\sim10$ we show only Poisson errors.
At $z\sim8$--10 the $1\sigma$ upper limit is the 84.13th percentile of the posterior for a nonnegative signal with a flat prior and fixed background and volume.

\setcounter{figure}{0}
\setcounter{table}{0}
\setcounter{equation}{0}
\section{Companions, Clustering, and Density Peaks} \label{app:companions}

\subsection{Pairs and Their Member Luminosities} \label{app:systems}

\begin{deluxetable*}{llccccccc}[!t]
\tabletypesize{\scriptsize}
\setlength{\tabcolsep}{4pt}
\tablecaption{Cataloged Pairs Closer Than $2''$ in the Three Core Fields \label{tab:systems}}
\tablehead{
\colhead{System} & \colhead{Field} & \colhead{$N_{\mathrm{mem}}$} & \colhead{Sep.} & \colhead{$r_p$} & \colhead{Member \zphot} & \colhead{Member \muv} & \colhead{$q$} & \colhead{Region} \\
\colhead{} & \colhead{} & \colhead{} & \colhead{(arcsec)} & \colhead{(kpc)} & \colhead{} & \colhead{(AB mag)} & \colhead{} & \colhead{}
}
\startdata
J033007.2$-$521906 & Abell~3128 & 3 & 0.68--1.75 & 3.9--10.0 & 5.97, 5.99, 5.69 & \twoline{$-20.79, -20.97, -20.66$}{Bright pair} & 0.91 & Field \\
J033040.1$-$521222\tablenotemark{b} & Abell~3128 & 3 & 0.44--0.84 & 2.3--4.5 & 6.93, 6.64 & \twoline{$-21.49, -21.07$}{Bright pair} & 0.74 & Field \\
J033155.6$-$521838\tablenotemark{a} & Abell~3128 & 2 & 0.94 & 5.4 & 6.25, 5.51 & \twoline{$-21.06, -21.02$}{Bright pair} & 0.77 & Peak A \\
J175104.3+645738 & EDF-N & 2 & 1.65 & 9.6 & 5.85, 5.80 & \twoline{$-21.52, -21.15$}{Bright pair} & 0.63 & Peak E \\
J175126.8+642556 & EDF-N & 2 & 0.35 & 2.0 & 6.01, 5.85 & \twoline{$-21.21, -20.76$}{Bright pair} & 0.63 & Field \\
J033028.4$-$530144 & Abell~3128 & 2 & 1.25 & 7.5 & 5.39, 5.38 & $-20.47, -21.03$ & 0.57 & $z < 5.5$ \\
J100041.5+024501 & COSMOS & 2 & 1.72 & 10.4 & 5.51, 5.30 & \twoline{$-21.22, -21.69$}{Bright pair} & 0.65 & Field \\
J033021.2$-$521857 & Abell~3128 & 2 & 1.84 & 8.0 & 9.66, 8.92 & $-20.42, -20.93$ & 0.63 & $z > 7.5$ \\
\enddata
\tablenotetext{a}{The Peak~A pair has $|\Delta z|/(1+z)=0.107$ but consistent Roman colors. The Euclid VIS/Roman flux ratios differ by $1.3\sigma$.}
\tablenotetext{b}{The two cataloged members lie $0.84''$ apart. The candidate component $0.39''$ from J033040.1$-$521222 is undetected in a simultaneous fit to the full system.}
\tablecomments{We list the 7 systems with $|\Delta z|/(1+z)<0.10$ and the pair in note~a.
$N_{\mathrm{mem}}$ includes accepted subarcsecond components. Redshifts, magnitudes, and the faintest-to-brightest flux ratio $q$ refer to cataloged members.
The projected separation $r_p$ uses their median redshift without a lensing correction.
Region identifies the peak in Table~\ref{tab:peaks}, the surrounding field, or the redshift range for primaries outside $5.5\le z<7.5$.}
\end{deluxetable*}

We used a friends-of-friends algorithm with a $2''$ linking length, merging fitted components within $0.25''$ of a cataloged galaxy.
Before cuts on luminosity, redshift, and flux ratio, we find 43 systems, including 9 with multiple catalog entries and 34 from image fitting alone.
For cataloged pairs we fit PSF-convolved S\'ersic profiles simultaneously with nearby sources.
The two-component fits use $2.5''$ cutouts, a likelihood that accounts for correlated noise, and the acceptance criteria of Appendix~\ref{app:catalogue}.

Photometric redshifts are broad inside the dropout window, so the physical association of pairs closer than $2''$ rests mainly on their excess above random projections.
For the pair census and environmental tests we use the primary's redshift and correct separations in Abell~3128 for lensing (Appendix~\ref{app:lens}).
The census includes two Abell~3128 pairs and one COSMOS pair with incompatible photometric redshifts.
Both Abell~3128 systems enter the peak-distance analysis.

\subsection{Companion Recovery and Pair Fractions} \label{app:companion_tests}

\begin{figure*}[!t]
\centering
\includegraphics[width=\textwidth]{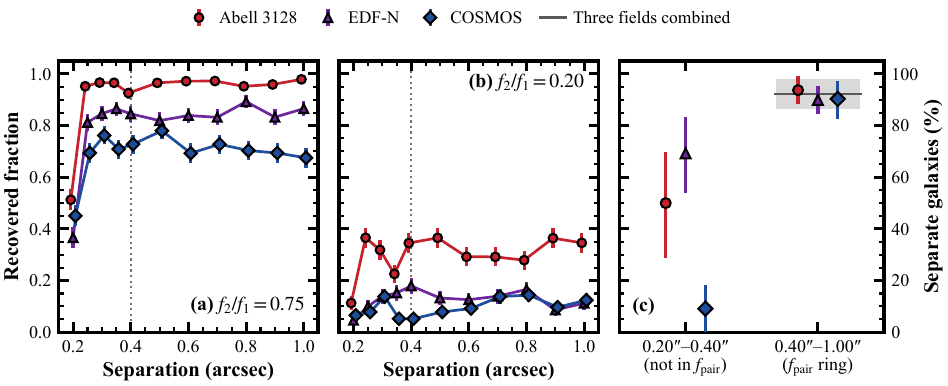}
\caption{Completeness and purity of the two-component fits.
(a), (b)~Recovery of injected pairs at flux ratios of 0.75 and 0.20, weighted by the probability of passing the single-exposure checks, with binomial errors.
The dotted line marks $0.40''$, near the inner edge of the 2.2--5.6~kpc window at $z=6$.
(c)~Fraction of excess components identified as separate galaxies in degraded COSMOS-Web images at $0.20''$--$0.40''$ and $0.40''$--$1.00''$, with 68\% intervals. The gray line and band combine the three fields in the outer angular bin.}
\label{fig:companion_tests}
\end{figure*}

For each field and luminosity bin, $k$ of $N_{\mathrm{elig}}$ hosts have a detected companion at 2.2--5.6~kpc (Section~\ref{sec:halo_sims}).
We use the deblended host magnitude, taking the fainter of the catalog and fitted primary magnitudes for components inside $0.40''$.
A cataloged partner must have at least 0.20 times the host flux and a photometric redshift consistent with the host redshift within the uncertainties. This rule differs from the fixed threshold in Table~\ref{tab:systems}.

We average the recovery of injected point-like pairs over five flux ratios (0.20--1.00) and seven separations ($0.40''$--$1.00''$), weighting by host magnitude (Figure~\ref{fig:companion_tests}).
Multiplying the empty-sky recovery by the fraction retained near foreground sources gives $C_{\mathrm{comp,eff}}$.
From matched injections we estimate $r_{\mathrm{cat}}$, the probability of catalog recovery when the image fit misses a pair.
For COSMOS we adopt the pooled deep-field rates.

We estimate $p_{\mathrm{sep}\mid\mathrm{excess}}$ from JWST COSMOS-Web images \citep{Casey2023,ShuntovCOSMOS2025} degraded to each field's PSF and noise.
It is the fraction of excess fitted components matched to a COSMOS2025 galaxy at $z\ge4$ with a compatible redshift.
We assume unit purity for catalog recoveries.

Random fits $5''$--$10''$ from deep-field hosts and at random positions in COSMOS give the chance rate $c_{\mathrm{fit}}$ for components with at least 0.20 times the host flux.
Let $\lambda_{\mathrm{cat}}$ be the expected number of compatible cataloged partners by chance.
Assuming independent chance detections, we average $1-(1-c_{\mathrm{fit}})e^{-\lambda_{\mathrm{cat}}}$ over eligible hosts to obtain $c_{\mathrm{chance}}$.
For one field at fixed $c_{\mathrm{chance}}$,
\begin{equation} \label{eq:fsep_estimator}
\begin{aligned}
f_{\mathrm{det,excess}} &= \frac{k / N_{\mathrm{elig}} - c_{\mathrm{chance}}}{1 - c_{\mathrm{chance}}} , \\
f_{\mathrm{pair}} &= \frac{f_{\mathrm{det,excess}}}{C_{\mathrm{comp,eff}} / p_{\mathrm{sep}\mid\mathrm{excess}} + (1 - C_{\mathrm{comp,eff}})\,r_{\mathrm{cat}}} .
\end{aligned}
\end{equation}
For the joint fit we replace $k/N_{\mathrm{elig}}$ in Equation~(\ref{eq:fsep_estimator}) with the detection probability of each field and fit a common \fpair{} to all fields.
We maximize the product of the field binomial likelihoods, treating hosts as independent and profiling each chance rate with its Gaussian constraint.
The statistical error is the half-width of the interval with $\Delta(-2\ln\mathcal{L})\le1$.
We add uncertainties in purity, fit calibration, crowding, and catalog recovery in quadrature and include the shared chance covariance in the bin difference.
The significance of the bin difference is its absolute value divided by its total error.
Counting only the brighter member as a host gives $\fpair=(5.66 \pm 1.96)\%$.
The supplement gives the calibration and alternative host and completeness assumptions, under which the bin difference keeps its sign.

\subsection{Angular Clustering} \label{app:clustering}

For the bias fit we add the field-to-field covariance of lognormal mock fields at each trial bias to the jackknife covariance and the scatter across five weightings of the random catalog.
The one-sided 95\% upper limit occurs where the measured amplitude lies 1.645 standard errors below the trial $b_g^2$ (Figure~\ref{fig:clustering}).

\subsection{Cosmological Simulations} \label{app:simulations}

We compare UniverseMachine \citep{Behroozi2019} on Bolshoi-Planck (with and without orphans) and MultiDark Planck~2 \citep{Klypin2016}, three IllustrisTNG volumes \citep{Pillepich2018,Nelson2019,Pillepich2019TNG50}, EAGLE \citep{Schaye2015,Crain2015}, and FLAMINGO \citep{Schaye2023FLAMINGO}.
FLAMINGO and UniverseMachine on MultiDark Planck~2 cannot resolve companions at 2.2--5.6~kpc, so they enter only the comparison of galaxy biases.
We count companions per host with $q\ge0.20$ at 2.2--5.6~kpc in projection and within $\pm500$ proper kpc along the line of sight, subtracting the background.
We weight snapshots at $5.5\le z<7.5$ to approximate the Abell~3128 redshift distribution.

\subsection{Density Peaks and the Environment of Pairs} \label{app:environment}

We measure the excess above each field's selection map from injections in units of the standard deviation for unclustered galaxies.
The fraction of 2{,}000 unclustered realizations whose highest peak reaches the observed significance gives $p_{\mathrm{global}}$.
We repeat the calculation after removing the resident system (Table~\ref{tab:peaks}).
Of nine maxima above $3\sigma$, six pass the redshift criterion of Section~\ref{sec:environment}.

The slope of log separation versus log distance is $-0.31$$\pm0.11$ for redshift-compatible pairs and $-0.23 \pm 0.10$ after omitting the widest pair from the full sample.
The Spearman coefficient is $-0.05$ at 2.2--5.6~kpc and $-0.21$ for the 20 pairs identified by image fitting.
We use Firth logistic regression in Figure~\ref{fig:pair_frac_peak} because no faint pair lies within $2.5'$ of a peak.

For the environment test we extend the UniverseMachine selection to a projected separation of 11.4~kpc, requiring $\muv<-20.5$ for the primary and $q\ge0.20$ for the pair.
Injected pairs set the recovery probability at $0.2''$--$2''$.
For the crowding test we multiply the detection odds within $5'$ of a peak by 0.62, the odds ratio measured near real hosts.
We draw 26 detected pairs without replacement from each two-field mock survey with at least that many detections.

\subsection{Forecast for Roman Wide Surveys} \label{app:forecast}

For the Roman Core Community Surveys \citep{ROTAC2025} we scale host counts by area at fixed pair fraction.
We use either the observed deep-field density (526 galaxies~deg$^{-2}$ at $\muv<-20.5$) or the forecast counts in each bin (Figure~\ref{fig:fsep_threshold}).
For the bias comparison we adopt the $z=6$ predictions of \citet{Sun2025} and two HLWAS Deep fields totaling 19.2~deg$^2$.
For Figure~\ref{fig:pair_frac_peak} we scale the uncertainty in each difference by the inverse square root of the area ratio.

\FloatBarrier
\bibliography{references}
\bibliographystyle{aasjournal}

\end{document}